\documentclass[pra,a4paper,showpacs,superscriptaddress]{revtex4-2}
\usepackage{amsmath}
\usepackage{caption}
\usepackage{amsfonts}
\usepackage{amssymb}
\usepackage{subcaption}
\usepackage{array}
\usepackage[table]{xcolor}
\usepackage{quantikz}
\usepackage{tikz}
\usepackage[T1]{fontenc}
\usepackage{multirow}
\usepackage{makecell}
\usepackage{booktabs}
\usepackage[utf8]{inputenc}
\usepackage{graphicx}
\usepackage{float}
\newcommand{\ba}[1]{\left(\begin{array}{#1}}
\newcommand{\ea}{\end{array}\right)}
\usepackage[section]{placeins}

\begin{document}

\title{Steering ellipsoids of two-qubit marginals of pure three-qubit  W and $\mathbf{\rm{W}\overline{\rm W}}$ states}
\author{B. P. Govindaraja} 
\affiliation{Department of Physics, Kuvempu University, 
Shankaraghatta-577 451, Karnataka, India}
\author{T. Humera} 
\affiliation{Department of Physics, Bangalore University, Bangalore-560 056, 
India} 
\author{M. Taj} 
\affiliation{Department of Physics, Bangalore University, Bangalore-560 056, 
India} 
\author{B. G. Divyamani}
\affiliation{Department of Physics, Tunga Mahavidyalaya, Thirthahalli-577 432, India} 
\author{A. R. Usha Devi}
\affiliation{Inspire Institute Inc., Alexandria, Virginia, 22303, USA.}
\author{Sudha} 
\email{tthdrs@gmail.com} 
\affiliation{Department of Physics, Kuvempu University, 
Shankaraghatta-577 451, Karnataka, India}
\affiliation{Inspire Institute Inc., Alexandria, Virginia, 22303, USA.}
\date{\today}

\begin{abstract}
Quantum steering ellipsoids characterize the set of states to which one qubit can be steered by local projective measurements on the other, providing a faithful geometric representation of two-qubit states and a powerful framework for exploring their correlation properties, volume monogamy, and other geometric features.  A related, but distinct, construction is that of the canonical steering ellipsoid, the steering ellipsoid of a two-qubit state brought to its canonical form under invertible local operations (SLOCC). In this work, we present the steering ellipsoids and  canonical steering ellipsoids associated with the two-qubit subsystems of the three-qubit W state and the equal superposition of the W state and its obverse counterpart (${\rm{W}}\overline{\rm W}$). While the former captures the distinct correlation properties of these states, the latter furnishes SLOCC-invariant geometric representatives, enabling a comparison of their intrinsic geometric structures.  
As a proof of principle, the two states are prepared on an IBM quantum processor, and two of their two-qubit reduced states are experimentally obtained using seven-measurement quantum state tomography. The reduced states are reconstructed using linear inversion (LI) and maximum-likelihood estimation (MLE) with bootstrap resampling. The corresponding three-qubit pure states are then recovered from these two reduced states using a standard reconstruction protocol. The steering ellipsoids obtained from the reconstructed states show good agreement with their theoretical counterparts, demonstrating the potential of this framework for the geometric benchmarking of multipartite quantum states. This study thus establishes a proof of principle for combining reduced-state tomography, pure-state reconstruction and steering-ellipsoid-based geometric characterization on a noisy intermediate-scale quantum (NISQ) processor.

\end{abstract}
\maketitle

\section{Introduction} 
Understanding quantum states through their geometry has emerged as a powerful paradigm in quantum information theory~\cite{zyzcBook2006,avron2007,avron2009,jevtic2014,jevtic2015,shi,shi2011,shipra12,MilneNJP2014,MilnePRA2014,MilnePRA2016,verstraete2001,Ngu2016,NguEPL2016,Quan2016,gamel2016,supra,yang2026witnessing}. Beyond providing intuitive visualizations, geometric representations can reveal correlation properties, distinguish classes of states under local operations, and provide useful benchmarks for experimentally reconstructed quantum states~\cite{Zhang2019,zoo24}. 

 The quantum steering ellipsoid (QSE) of a two-qubit state is the region inside the Bloch sphere occupied by the conditional Bloch vectors of one qubit, generated by all possible local projective measurements on its partner qubit~\cite{jevtic2014}. It therefore provides a geometric representation of the set of states to which one party can steer the other.  Its geometrical features, including its position, orientation and volume, reveal important aspects of the state's quantum correlations and entanglement~\cite{jevtic2014,MilneNJP2014}. The framework has subsequently been employed to investigate entanglement properties, EPR steering and monogamy relations in bipartite and multipartite quantum systems~\cite{jevtic2015,Ngu2016}.

A related, but distinct, geometric representation is provided by the canonical steering ellipsoid (CSE)~\cite{supra,bgdpra,can}. It is the  steering ellipsoid of a two-qubit state that has been brought to its canonical form under suitable  local invertible transformations (LIT)  on the two qubits~\cite{bgdpra,can}. The canonical forms of two-qubit states can be classified into Bell-diagonal and non-diagonal forms~\cite{verstraete2001,supra,can}. Consequently, the CSEs corresponding to the two-qubit states can have only two distinct forms~\cite{supra,can} and provide a much simpler geometric picture representing the set of all two-qubit states that are equivalent under LITs.    

Quantum state tomography (QST) is a fundamental technique in quantum characterization, verification, and validation, enabling the reconstruction of the density matrix of a quantum state from experimentally acquired measurement data~\cite{qst1,qst1a,qst1b,qst1c}. It therefore provides an important means of characterizing quantum states prepared on quantum processors and assessing the quality of state preparation.  In conventional quantum state tomography, an informationally complete set of measurements is performed on multiple identically prepared copies of the state. The resulting measurement statistics are then used to reconstruct the independent parameters of its density matrix~\cite{qst1c}. Since the number of independent parameters required to specify a general $N$-qubit density matrix increases exponentially as $2^{2N}-1$~\cite{qst2}, full quantum state tomography becomes increasingly demanding with system size, motivating the development of more measurement-efficient and computationally efficient reconstruction schemes~\cite{eqst2,qstcnn,qstse}.  An alternative approach in QST exploits the information contained in the reduced density matrices of a multipartite state to reconstruct the global state~\cite{rsqt}.   In particular, almost all pure three-qubit states are uniquely determined by their two-qubit marginals~\cite{linden}, and any two of these marginals suffice for this purpose~\cite{diosi}. This result has been exploited in experimental demonstrations of reduced-state-based tomography using NMR and IBM quantum processors~\cite{dogra1,tal}.
In the present proof-of-principle study, this approach is employed to reconstruct three-qubit W and $\rm{W}\overline{\rm W}$ states from experimentally obtained two-qubit marginals. The reconstructed states are subsequently characterized in terms of their steering ellipsoids and the associated SLOCC-invariant features.

The three-qubit pure states under consideration in this work are the W-state 
 \begin{eqnarray}
\label{Wstate}
\vert {\rm W}\rangle_{ ABC}&=&\frac{\vert 1_A0_B0_C\rangle +\vert 0_A1_B0_C\rangle+\vert 
0_A0_B1_C\rangle}{\sqrt{3}} 
\end{eqnarray} 
and ${\rm{W}}\overline{\rm W}$, the equal superposition of W state and its obverse counterpart:
\begin{eqnarray}
\label{WWbar}
\vert {\rm {W\overline{W}}}\rangle_{ ABC}&=&\frac{\vert {\rm W}\rangle_{ ABC}+
\vert {\overline{\rm W}}\rangle_{ ABC}}{\sqrt{2}} \\
&=& \frac{\vert 1_A0_B0_C\rangle +\vert 0_A1_B0_C\rangle+\vert 
0_A0_B1_C\rangle+\vert 0_A1_B1_C\rangle +\vert 1_A0_B1_C\rangle+\vert 
1_A1_B0_C\rangle}{\sqrt{6}} \nonumber
\end{eqnarray}
where $\vert{\overline{\rm W}}\rangle_{ ABC}=\tfrac{\vert 0_A1_B1_C\rangle +\vert 1_A0_B1_C\rangle+\vert 
1_A1_B0_C\rangle}{\sqrt{3}}.$  
These states are important examples of permutation symmetric states belonging to distinct families that are not interconvertible through SLOCC transformations~\cite{dur,aruqip}.   
For the proof-of-principle analysis of their geometric characteristics, we  prepare $\vert {\rm W}\rangle_{ ABC}$ and $\vert {\rm {W\overline{W}}}\rangle_{ ABC}$ on the 156 qubit IBM processor \texttt{ibm\_kingston} and obtain two of their two-qubit subsystems using a seven-measurement tomography protocol~\cite{dogra}. The experimental two-qubit tomography data are used to reconstruct the reduced states using (i) linear inversion (LI)~\cite{james} and (ii) maximum-likelihood estimation (MLE)~\cite{mle}  with bootstrap resampling~\cite{boot}. Using the standard protocol of three-qubit pure state reconstruction~\cite{diosi}, we reconstruct $\vert {\rm W}\rangle_{ ABC}$ and $\vert {\rm {W\overline{W}}}\rangle_{ABC}$ from their two-qubit subsystems determined experimentally.  The CSEs and QSEs constructed from these reconstructed states are subsequently examined in conjunction with those of the corresponding theoretical states. The results are shown to agree well within the experimental errors.

The paper is organized as follows. Section II presents the geometric description of two-qubit states in terms of QSEs, and discusses their canonical forms and SLOCC-invariant properties. Section III investigates the geometric properties of the steering ellipsoids associated with the two-qubit reduced states of the three-qubit W and ${\rm{W}}\overline{\rm W}$ states. Section IV describes the experimental implementation of two-qubit QST on the 156-qubit IBM quantum processor \texttt{ibm\_Kingston}, the reconstruction of the tomographed states using LI and MLE, and the recovery of the corresponding three-qubit states from their two-qubit marginals. Section V presents the experimental results, compares the reconstructed steering-ellipsoid parameters with their theoretical counterparts, and examines the volume-monogamy relations of both the states under consideration.  Finally, Section VI summarizes the principal findings and presents the conclusions.

\section{Geometric Visualization of two-qubit states} 

A two-qubit state $\rho_{AB}$ expressed in the Hilbert-Schmidt basis $\left\{\sigma_\alpha\otimes\sigma_\beta,\ \alpha, \beta=0,\,1,\,2,\,3\right\}$ takes the form 
\begin{eqnarray}
\label{ds1}
\rho_{AB}&=&\tfrac{1}{4}\sum_{\alpha,\beta}\,\Lambda_{\alpha\beta}
(\sigma_\alpha\otimes\sigma_\beta),\qquad \alpha, \beta=0,\,1,\,2,\,3 
\end{eqnarray} 
where 
\begin{equation}
\label{realrep}
\Lambda_{AB}=\left(\Lambda_{\alpha\beta} \right); \ \ 
\Lambda_{\alpha\beta}=\mbox{Tr}[\rho_{AB}(\sigma_\alpha\otimes\sigma_\beta)],\qquad  \alpha,\,\beta=0,\,1,\,2,\,3.
\end{equation}
Here, $\sigma_0=I_2$, the $2\times 2$ identity matrix and  $\sigma_\alpha$, $\alpha=1,\,2,\,3$ are the Pauli spin matrices: 
\begin{equation}
\sigma_1=\ba{cc} 0 & 1 \\ 1 & 0 \ea, \ \ \ \sigma_2=\ba{cr} 0 & -i \\ i & 0 \ea, \ \ \ 
\sigma_3=\ba{cr} 1 & 0 \\ 0 & -1 \ea
\end{equation}
The $4\times 4$ real matrix $\Lambda_{AB}$ is the real matrix representation~\cite{verstraete2001,jevtic2014,supra} of the two-qubit density matrix $\rho_{AB}$. It is convenient to express $\Lambda_{AB}$ in the $2\times 2$ block form, 
\begin{eqnarray}
\label{lambda}
 \Lambda_{AB}&=&\left(\begin{array}{ll}1 & \mathbf{b}^{\mathsf T} \\ \mathbf{a} & T \end{array}\right)
 \end{eqnarray}
 where the superscript `$\mathsf T$' denotes transposition; $\mathbf{a}$, $\mathbf{b}$ are given by     
 \begin{eqnarray} \label{bloch}
 \mathbf{a}&=&(a_1,\,a_2,\,a_3), \qquad  a_i=\mbox{Tr}\left[  (\sigma_i\otimes I_2)\rho_{AB} \right], \nonumber \\  
 & & \nonumber \\
\mathbf{b}&=&(b_1,\,b_2,\,b_3), 
 \qquad b_i=\mbox{Tr}\left[  (I_2\otimes \sigma_i)\rho_{AB} \right], \ \ i=1,\,2,\,3,
 \end{eqnarray} 
 are the Bloch vectors of qubits $A$,  $B$ respectively; 
 $I_2$ denotes the $2\times 2$ identity matrix, and  
\begin{equation}  \label{T}
T=\left(t_{ij}\right), \qquad t_{ij}=\mbox{Tr}\left[  (\sigma_i\otimes \sigma_j)\rho_{AB} \right] \qquad i,\,j= 1,\,2,\,3, \end{equation}
denotes the $3\times 3$ correlation matrix.  
  The matrix $\Lambda_{AB}$ of a two-qubit state $\rho_{AB}$ provides a natural connection between the algebraic
description of a two-qubit state and its geometric characterization in terms of steering ellipsoids~\cite{verstraete2001,jevtic2014,supra}.

\subsection{Quantum steering ellipsoid (QSE)}
The QSE of a qubit, belonging to a two-qubit state, is the locus of its
Bloch vector when all possible measurements are performed on the other
qubit  \cite{jevtic2014}. Thus, for a two-qubit
state $\rho_{AB}$, measurements performed on qubit $B$ results in a family
of conditional states of qubit $A$, whose Bloch vectors constitute the
steering ellipsoid $\mathcal{E}_A$ and vice versa. The construction and properties of these ellipsoids, as well as their significance in characterizing quantum correlations, were systematically developed by Jevtic {\it{et al}}~\cite{jevtic2014}. 

The construction of steering ellipsoids requires the local Bloch vectors (see Eq. (\ref{bloch})) and the correlation matrix (see Eq. (\ref{T})).  These characterize the centers, shapes, and orientations of the corresponding QSEs~\cite{jevtic2014}.  While the center of $\mathcal{E}_{A}$ is at~\cite{jevtic2014} 
\begin{equation}
\label{cA}
\mathbf{c}_A =\frac{\mathbf{a}-T\mathbf{b}}{1-\mathbf{b}^{2}},
\end{equation} 
its semiaxis lengths and orientation are determined by the eigenvalues and eigenvectors of the real symmetric $3\times 3$ matrix
\begin{equation}
\label{QA}
Q_A = \frac{1}{1-\mathbf{b}^{2}}\left(T-\mathbf{a}\mathbf{b}^{\mathsf T}\right)\left(I+\frac{\mathbf{b}\mathbf{b}^{\mathsf T}}
{1-\mathbf{b}^{2}}\right)\left(T^{\mathsf T}-\mathbf{b}\mathbf{a}^{\mathsf T}\right).
\end{equation}
Similarly, measurements on qubit
$A$ result in the QSE $\mathcal{E}_B$ of the qubit B.  Its center $\mathbf{c}_B$ and $3\times 3$ real matrix $Q_B$, which determine its geometric characteristics, are obtained from the corresponding expressions for $\mathbf{c}_A$ and  $Q_A$ (see Eqs. (\ref{cA}) and (\ref{QA})) by interchanging the Bloch vectors $\mathbf a$ and $\mathbf b$ and replacing $T$ with its transpose $T^{\mathsf T}$.
Explicitly, we have
 \begin{equation}
\label{cB}
\mathbf{c}_B =\frac{\mathbf{b}-T^{\mathsf T}\mathbf{a}}{1-\mathbf{a}^{2}}
\end{equation} 
and 
\begin{equation}
\label{QB}
Q_B = \frac{1}{1-\mathbf{a}^{2}}\left(T^{\mathsf T}-\mathbf{b}\mathbf{a}^{\mathsf T}\right)\left(I+\frac{\mathbf{a}\mathbf{a}^{\mathsf T}}
{1-\mathbf{a}^{2}}\right)\left(T-\mathbf{a}\mathbf{b}^{\mathsf T}\right). 
\end{equation}
The semiaxis lengths of the steering ellipsoids $\mathcal{E}_A (\mathcal{E}_B)$ are the square roots of the eigenvalues of the matrices $Q_A (Q_B)$.  The rotation matrices ${\mathbf R}_A({\mathbf R}_B)$ formed by the normalized eigenvectors of $Q_A (Q_B)$ determine the orientation of the ellipsoids $\mathcal{E}_A\  (\mathcal{E}_B)$.   Both the ellipsoids $\mathcal{E}_A$, $\mathcal{E}_B$ lie within the Bloch sphere and provide a geometric representation of the correlations between the two qubits. The  volumes of the  steering ellipsoids ${\mathcal{E}}_{A}$, ${\mathcal{E}}_{B}$,  in terms of the real representative $\Lambda_{AB}$ of the two-qubit state $\rho_{AB}$ are  given by~\cite{jevtic2014}
\begin{equation} 
	\label{vAB}
v_{A|B}=\frac{4\pi}{3}\frac{\vert\det \Lambda_{AB}\vert}{(1-b^2)^2}, \qquad  v_{B|A}=\frac{4\pi}{3}\frac{\vert\det \Lambda_{AB}\vert}{(1-a^2)^2} 
\end{equation} 
where $a=\sqrt{a_1^2+a_2^2+a_3^2}$,  $b=\sqrt{b_1^2+b_2^2+b_3^2}$ are the norms of the Bloch vectors $\mathbf{a}$, $\mathbf{b}$ (see Eq. (\ref{bloch})) respectively.

\subsection{Canonical Steering Ellipsoid (CSE)} 

While the QSE provides a direct geometric representation of the conditional states of a two-qubit state $\rho_{AB}$, the CSE provides a geometric representation of the corresponding state under LITs~\cite{supra}. Such transformations are closely related to stochastic local operations and classical communication (SLOCC), since invertible local transformations can be implemented through local filtering operations with nonzero probability of success~\cite{dur,bgdpra}. These transformations can be represented by elements of the group SL(2,C), consisting of $2\times 2$ complex matrices with unit determinant, acting locally on the two individual qubits. The CSE thus provides a geometric representation associated with the local filtering equivalence class of the two-qubit state.

Under local transformations  $A,\, B\in {\rm SL(2,C)}$, the two-qubit state $\rho_{AB}$ transforms as
     \begin{eqnarray}
 		\label{sl2c}
		\rho_{AB}\longrightarrow\overline{\rho}_{AB}&=&\frac{(A\otimes B)\, \rho_{AB} \, (A^\dag\otimes B^\dag)}{{\rm Tr}\left[\rho_{AB}\, (A^\dag\, A\otimes B^\dag\, B)\right]}
		\end{eqnarray}
		thus leading to the transformation
		\begin{eqnarray}
 		\Lambda_{AB}\longrightarrow \overline{\Lambda}_{AB}&=&\frac{L_A\,\Lambda_{AB}\, L_B^{\mathsf T}}{\left(L_A\,\Lambda_{AB}\, L_B^{\mathsf T}\right)_{00}}.
 	\end{eqnarray} 
 	Here $L_A,\, L_B \in $ SO$^{+}$(3,1) are the real $4\times 4$  proper orthochronous Lorentz transformation matrices~\cite{kns1998} corresponding respectively to $A$, $B \in {\rm SL(2,C)}$.  
It can be seen that the $4\times 4$ real matrix constructed using the two-qubit real parametrization $\Lambda_{AB}$ as~\cite{supra} 
\begin{equation}
\label{gamma}
\Gamma_{AB}=G\,\Lambda^{\mathsf T}_{AB}\, G\, \Lambda_{AB}
\end{equation}
with  $G={\rm diag}\,(1,-1,-1,-1)$ being the Minkowski metric~\cite{kns1998}, undergoes a similarity transformation (upto an overall  factor)~\cite{supra}  
\begin{eqnarray}
 		\label{oa} 
 		\Gamma_{AB}\rightarrow \overline{\Gamma}_{AB}&=& \left(L_{B}^{\mathsf T}\right)^{-1}\, \Gamma_{AB}\, L_{B}^{\mathsf T}  
\end{eqnarray}
and thus possesses a Lorentz invariant eigenstructure:
\begin{itemize}
 \item[(i)] Eigenvalues $\mu_\alpha$, $\alpha=0,\,1,\,2,\,3$ of $\Gamma_{AB}$ are non-negative, with  $\mu_0\geq \mu_1 \geq \mu_2 \geq \mu_3 \geq 0$
 \item [(ii)]   The eigenvector $X$ associated with the highest eigenvalue $\mu_0$ of $\Gamma_{AB}$   satisfies one of the following Lorentz invariant properties. Either 
 		\begin{equation}
 			\label{positive}
 	X^{\mathsf T}\, G\, X>0   \\
 		\end{equation}
 		or
 		\begin{equation}
 			\label{neutral} 
 			X^{\mathsf T}\, G\, X =0.  
 		\end{equation} 
\item[(iii)]	Whenever the condition  $X^{\mathsf T}\, G\, X =0$ is satisfied, $\Gamma_{AB}$ possesses  doubly degenerate eigenvalues $\mu_0$, $\mu_2$ with $\mu_0\geq \mu_2$. 
 \item [(iv)] When the condition $X^{\mathsf T}\, G\, X >0$  is satisfied, it is possible to identify Lorentz transformations $L_{A_{1c}},\,L_{B_{1c}}$ such that $\Gamma_{AB}$ attains the diagonal canonical form:
 		\begin{eqnarray} 
 			\label{o1c}
 			\overline{\Gamma}^{(1c)}_{AB}&=& \left(L^{\mathsf T}_{B_{1c}}\right)^{-1}\, \Gamma_{AB}\, L^{\mathsf T}_{B_{1c}}  ={\rm diag}  \,  \left(\mu_0,\, \mu_1,\, \mu_2,\, \mu_3\right). 
 		\end{eqnarray}
 	 \item [(v)] Whenever the eigenvector  $X$ obeys the condition $X^{\mathsf T}\, G\, X=0$, it is possible to identify suitable Lorentz transformations $L_{A_{2c}},\,L_{B_{2c}}$ which take the corresponding matrix $\Gamma_{AB}$ to the following non-diagonal canonical form:  
 	\begin{eqnarray}
 		\label{o2c}
 		\overline{\Gamma}^{(2c)}_{AB}&=& \left(L^{\mathsf T}_{B_{2c}}\right)^{-1}\, \Gamma_{AB}\, L^{\mathsf T}_{B_{2c}}  =      
 		\begin{pmatrix}
 			\phi_0 & 0  & 0 & \phi_0-\mu_0 \\ 
 			0 & \mu_2 & 0 & 0 \\ 
 			0 & 0 &   \mu_2 & 0 \\
 			\mu_0-\phi_0 & 0 & 0 &  2\,\mu_0-\phi_0 \end{pmatrix}, \ \ \ \phi_0=\left(L_{B_{2c}}\,\Gamma_{AB}\,L_{B_{2c}}^{\mathsf T}\right)_{00}.
\end{eqnarray} 
\end{itemize} 
The two-qubit states for which the corresponding matrix $\Gamma_{AB}$ can be brought to the diagonal canonical form in Eq. (\ref{o1c}) or the non-diagonal canonical form in 
Eq. (\ref{o2c}) belong to distinct SLOCC inequivalent families~\cite{supra} denoted by $\{\rho_{AB}^{\mathrm{I}}\}$ and $\{\rho_{AB}^{\mathrm{II}}\}$, respectively. 
The canonical representative of the state $\rho_{AB}$ in either family is obtained using suitable local $\mathrm{SL}(2,\mathbb C)$ operations $A_{ic}$ and $B_{ic}$, $i=1,\,2$; 
\begin{eqnarray}
 		\label{rho1c}
		\rho^{1c}_{AB}&=&\frac{(A_{1c}\otimes B_{1c})\, \rho_{AB} \, (A_{1c}^\dag\otimes B_{1c}^\dag)}{{\rm Tr}\left[\rho_{AB}\, (A_{1c}^\dag\, A_{1c}\otimes B_{1c}^\dag\, B_{1c})\right]}
\end{eqnarray}
\begin{eqnarray}
 		\label{rho2c}
		\rho^{2c}_{AB}&=&\frac{(A_{2c}\otimes B_{2c})\, \rho_{AB} \, (A_{2c}^\dag\otimes B_{2c}^\dag)}{{\rm Tr}\left[\rho_{AB}\, (A_{2c}^\dag\, A_{2c}\otimes B_{2c}^\dag\, B_{2c})\right]}
\end{eqnarray}
The operators $A_{ic}$ and $B_{ic}$, $i=1,\,2$  correspond to Lorentz transformations $L_{A_{i c}}$ and $L_{B_{i c}}$, that bring the respective $\Gamma_{AB}$ to their canonical forms $\overline{\Gamma}^{(i c)}_{AB}$, $i=1,\,2$ in Eq. (\ref{o1c}) or  Eq. (\ref{o2c}). 

The canonical form $\overline{\Gamma}^{(1c)}_{AB}$ (see Eq. (\ref{o1c})), admits an elegant visualization in terms of an ellipsoid~\cite{supra}
 \begin{equation}
	\label{e1c}
	\left(\frac{\mu_0}{\mu_1}\right)\, x^2+ \left(\frac{\mu_0}{\mu_2}\right)\, 
	y^2+ \left(\frac{\mu_0}{\mu_3}\right)\, z^2=1.  
	\end{equation} 
This ellipsoid is inscribed in the Bloch sphere with its center coinciding with that of the Bloch sphere and has semiaxis lengths $\sqrt{\tfrac{\mu_1}{\mu_0}}$, $\sqrt{\tfrac{\mu_2}{\mu_0}}$ and $\sqrt{\tfrac{\mu_3}{\mu_0}}$. It represents the family $\{\rho^{\mathrm {I}}_{AB}\}$ of two-qubit states related to the canonical state $\rho^{1c}_{AB}$ (see Eq. (\ref{rho1c})) through LITs $A_{1c},\, B_{1c}\in$ SL(2,C). 

The non-diagonal canonical form $\overline{\Gamma}^{(2c)}_{AB}$ is associated with a shifted spheroid inscribed in the Bloch sphere. Its semiaxis lengths are $~\gamma_1=\sqrt{\tfrac{\mu_2}{\phi_0}}, \ \gamma_0=\tfrac{\mu_0}{\phi_0}~$ (see Eq. (\ref{o2c})) 
and its center is located at $(0,\,0,\, 1-\gamma_0)$. The spheroid is described by
\begin{equation}
	\label{e2c}
	\frac{(x^2+y^2)}{\gamma_1^2}+\frac{\left(z- (1-\gamma_0)\right)^2}{\gamma_0^2}=1.  
\end{equation} 
It represents the SLOCC equivalence class $\{\rho^{\mathrm {II}}_{AB}\}$ of two-qubit states having the canonical form $\rho^{2c}_{AB}$ (see Eq. (\ref{rho2c}).

The ellipsoids described by Eqs (\ref{e1c}), (\ref{e2c}) represent, respectively, the loci of the Bloch vectors of one qubit of the states $\rho^{1c}_{AB}$ (see Eq. (\ref{rho1c})) and $\rho^{2c}_{AB}$ (see Eq. (\ref{rho2c})) when all possible local projective measurements are performed on the other qubit~\cite{jevtic2014,shi2011,shi,shipra12}. Thus, the CSEs are the QSEs of the two-qubit states  brought to their canonical forms $\rho_{AB}^{1c}$ or $\rho_{AB}^{2c}$ through LITs  on both the qubits~\cite{supra}.

\section{Steering ellipsoids corresponding to two-qubit reductions of  three-qubit pure states} 

Consider a three-qubit pure  state $\rho_{ABC}$ shared by three parties, Alice, Bob, and Charlie. The corresponding two-qubit reduced density matrices are $\rho_{AB}=\mathrm{Tr}_{C}(\rho_{ABC})$, $\rho_{BC}=\mathrm{Tr}_{A}(\rho_{ABC})$, and $\rho_{AC}=\mathrm{Tr}_{B}(\rho_{ABC})$. Each reduced state of two qubits gives rise to a pair of steering ellipsoids, representing the sets of conditional states of either qubit generated by measurements performed on its partner. We denote by $\mathcal{E}_A$, $\mathcal{E}_B$, and $\mathcal{E}_C$ the steering ellipsoids associated with qubits $A$, $B$, and $C$, respectively. Thus, $\mathcal{E}_A$ can be obtained from measurements performed on qubit $B$ in $\rho_{AB}$ or on qubit $C$ in $\rho_{AC}$, while $\mathcal{E}_B$ can be obtained from measurements performed on qubit $A$ in $\rho_{AB}$ or on qubit $C$ in $\rho_{BC}$. Similarly, measurements performed on qubit $A$ in $\rho_{AC}$ or on qubit $B$ in $\rho_{BC}$ yield the ellipsoid $\mathcal{E}_C$.

\subsection{Volume monogamy features of three-qubit pure states}

A geometrically intuitive monogamy relation, expressed in terms of the volumes of the steering ellipsoids associated with the two-qubit reduced states of a three-qubit pure state \(\lvert\Psi_{ABC}\rangle\), was proposed in~\cite{MilneNJP2014}.

 \begin{equation}
\label{vm1}
\sqrt{v_{j|i}}+\sqrt{v_{k|i}}\leq \sqrt{\frac{4\pi}{3}},\ \ \  i,\,j,\,k= A, B, C, 
\end{equation}
with the three indices $i,\,j,\,k$ are pairwise distinct. Here $v_{j|i}$, $v_{k|i}$ are respectively the volumes of the steering ellipsoids of  qubits $j$, $k$, steered by the qubit $i$ with $i,\,j,\,k= A, B, C$ being distinct. 
In terms of the normalized volume $V=\tfrac{v}{4\pi/3}$, the relation  in Eq. (\ref{vm1}) becomes
\begin{equation}
\label{vm2}
\sqrt{V_{j|i}}+\sqrt{V_{k|i}}\leq 1, \ \   i,\,j,\,k= A, B, C,\ \ \ i\neq j,\ j\neq k, \ i\neq k 
\end{equation} 
Volume-monogamy relations provide a geometric description of the distribution of bipartite quantum correlations among the subsystems of a pure three-qubit state, thereby constraining the shareability of these correlations. The volume-monogamy inequality for pure three-qubit states, given in Eq.~(\ref{vm2}), is stronger than the well-known Coffman–Kundu–Wootters (CKW) monogamy inequality~\cite{MilneNJP2014,ckw}. The CKW monogamy inequality for a pure three-qubit state $\vert\Psi_{ABC}\rangle$ is given by~\cite{ckw}
\begin{equation}
\label{ckw}
C^2_{ij}+C^2_{ik}\leq C^2_{i(jk)} \ \ \   ij,\,ik= AB,\,BC,  AC.   \end{equation}
where $C_{ij}$, $C_{ik}$ denote the concurrences~\cite{prlcon} of the two-qubit reduced states $\rho_{ij}$, $\rho_{ik}$ respectively.   The index $i$ denotes the focus qubit while $j$ and $k$ denote the other two qubits.  The concurrence between qubit $i$ and the pair $jk$ is given by  $C_{i(jk)}=2\sqrt{\det \rho_i}$ where $\rho_i$ is the single qubit reduced density matrix of the qubit $i$.  The three-tangle defined as~\cite{ckw}
\begin{equation}
\label{tau}
\tau=4 \det \rho_i-\left(C^2_{ij}+C^2_{ik}\right) \ \ \      
\end{equation}
is a measure of genuine three party entanglement, that is not accounted for by the pairwise entanglement. For pure three-qubit states, $\tau$ is independent of the choice of the focus qubit. 

The QSE framework provides a geometric approach to characterize monogamy relations in three-qubit pure states~\cite{MilneNJP2014}. 
A weaker volume monogamy relation, 
\begin{equation}
\label{vmweak}
V^\frac{3}{2}_{j|i}+V^\frac{3}{2}_{k|i}\leq 1, \ \   i,\,j,\,k= A, B, C,\ \ \ i\neq j,\ j\neq k, \ i\neq k 
\end{equation} 
applicable to three-qubit mixed states, was subsequently proposed~\cite{MilnePRA2016}. 
Both volume monogamy relations (see Eqs. (\ref{vm2}), (\ref{vmweak})) have been experimentally verified using photonic qubits encoded in polarization and path degrees of freedom~\cite{Zhang2019}. 

\subsection{Extracting concurrence, three-tangle, and CSE from the spectrum of $\Gamma_{ij}$}

As shown in Ref.~\cite{lvusha24}, the entanglement properties of three-qubit pure states can be characterized in terms of  the associated $4\times 4$ real matrices $\Gamma_{ij}$, where $ij= {AB,BC,AC}$ (see Eq. (\ref{gamma})). In particular, the concurrence $C_{ij}$ of a two-qubit reduced state $\rho_{ij}$  and the three-tangle $\tau$, which quantifies genuine tripartite entanglement in the pure state $|\Psi_{ABC}\rangle$, can be expressed in terms of the eigenvalues of $\Gamma_{ij}$. We list some characteristic properties of the matrices $\Gamma_{ij}$ of two-qubit reductions of a pure three-qubit state~\cite{lvusha24}:

\begin{itemize}
\item Each matrix $\Gamma_{ij},\ ij= AB,\ BC,\ AC$ has at most two distinct eigenvalues, $\mu^{ij}_0=\mu^{ij}_1$ and $\mu^{ij}_2=\mu^{ij}_3$, with $\mu^{ij}_0\geq \mu^{ij}_2$
\item The difference between the two distinct eigenvalues is independent of the choice of the two-qubit subsystem and is equal to the three-tangle: 
\begin{equation}
\label{tau2}
    \tau=\mu^{ij}_0-\mu^{ij}_2, \ \  ij= AB,\ BC,\ AC
\end{equation}
\item The smallest eigenvalue of $\Gamma_{ij}$ is equal to the squared concurrence of the corresponding two-qubit reduced state:
\begin{equation}
\label{con}
C_{ij}^{2}=\mu^{ij}_2,\qquad ij= AB,\,BC,\,AC.
\end{equation}
\end{itemize} 
 
Furthermore, the parameters of the  CSEs associated with the two-qubit reduced states of a three-qubit pure state can be expressed~\cite{lvusha24} in terms of the non-zero pairwise concurrences $C_{ij}$ and the three-tangle $\tau$ :
\begin{itemize}
\item Case (i) $\tau\neq 0,\ C_{ij}\neq 0$:  The  semiaxes lengths of the CSE associated with the reduced state  $\rho_{ij}, \ ij= AB,\ BC,\ AC$ are given by~\cite{lvusha24}
\begin{equation}
\label{saxesww}
s_1=1, \ s_2=s_3=\frac{C_{ij}}{\sqrt{C^2_{ij}+\tau}}. \end{equation}
\item Case (ii) $\tau=0,\ C_{ij}\neq 0$: The semiaxis lengths and the center of the CSEs associated with $\rho_{ij}, \ ij,\,jk= AB,\ BC,\ AC$, $ij\neq jk$ are specified by
\begin{equation}
\label{saxesw}
s_1=s_2=\sqrt{s_3},\ \ s_3=\frac{C^2_{ij}}{C^2_{ij}+C^2_{jk}}, \ \ \ \ \ 
\mbox{Center}: \mathbf{c}=\left(0,0,1-s_3 \right).
\end{equation}
\end{itemize}

\subsection{QSEs associated with three-qubit W and ${\rm{W}}\overline{\rm W}$ states}
Owing to their symmetry under permutations of the three qubits, the states $\vert {\rm W}\rangle_{ ABC}$ and $\vert {\rm W}{\rm \overline{W}}\rangle_{ ABC}$ (see Eqs.~(\ref{Wstate}, (\ref{WWbar})) have identical two-qubit reduced density matrices. The reduced density matrices for $\vert {\rm W}\rangle_{ ABC}$ and   $\vert {\rm W}{\rm \overline{W}}\rangle_{ ABC}$ are, respectively
\begin{equation}
\rho^{W}=\rho_{ij}^{W}, \qquad \ \rho^{W\overline W}=\rho^{W\overline W}_{ij}, \qquad    \ ij= AB,\  BC, \ AC
\end{equation}
where 
\begin{eqnarray}
\label{rho2w}
\rho^{W}
&=&
\frac{1}{3}
\left(
\vert 00\rangle\langle 00\vert
+\vert 01\rangle\langle 01\vert
+\vert 10\rangle\langle 10\vert
+\vert 10\rangle\langle 01\vert
+\vert 01\rangle\langle 10\vert
\right),  \nonumber \\
&=& \frac{1}{3}
\begin{pmatrix}
1&0&0&0\\
0&1&1&0\\
0&1&1&0\\
0&0&0&0
\end{pmatrix}.
\end{eqnarray}
and
\begin{eqnarray}
\rho^{W\overline{W}}
\label{rho2ww}
&=& \frac{1}{6}
\left(
\vert 00\rangle\langle 00\vert+\vert 00\rangle\langle 01\vert+\vert 00\rangle\langle 10\vert+\vert 01\rangle\langle 00\vert
+2\vert 01\rangle\langle 01\vert
+2\vert 01\rangle\langle 10\vert+\vert 01\rangle\langle 11\vert \right. \nonumber \\ 
&+&\left.\vert 10\rangle\langle 00\vert+2\vert 10\rangle\langle 01\vert+2\vert 10\rangle\langle 10\vert+\vert 10\rangle\langle 11\vert
+\vert 11\rangle\langle 01\vert
+\vert 11\rangle\langle 10\vert+\vert 11\rangle\langle 11\vert
\right)\ \   \nonumber \\
&=&\frac{1}{6}
\begin{pmatrix}
1&1&1&0\\
1&2&2&1\\
1&2&2&1\\
0&1&1&1
\end{pmatrix}, \ \ 
\end{eqnarray} 
As the subsystems are unaltered under interchange of qubits, the steering ellipsoids representing them are identical: 
\begin{eqnarray*}
& & \mathcal{E}^{W}_A=\mathcal{E}^{W}_B=\mathcal{E}^{W}_C \ \ \ \ \ \ \ \ \ \ \mbox{and} \\ 
& & \\
& & \mathcal{E}^{W\overline W}_A=\mathcal{E}^{W\overline W}_B=\mathcal{E}^{W\overline W}_C
\end{eqnarray*} 

\begin{figure}[H]
	\begin{subfigure}[t]{0.3\textwidth}
		\includegraphics[width=0.85\linewidth]{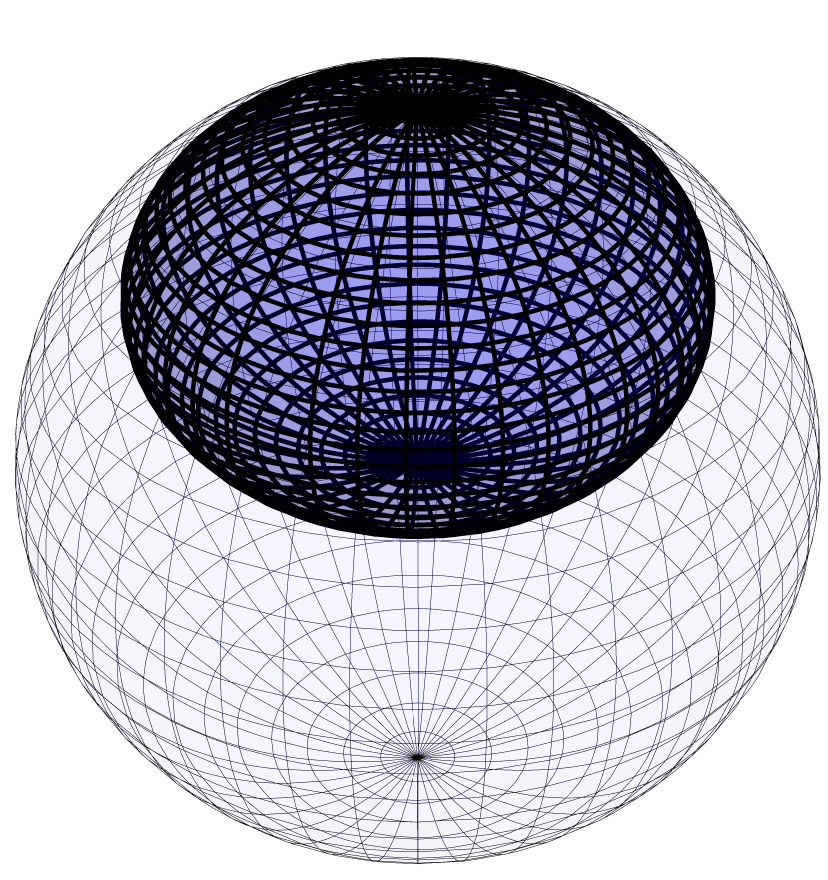}
        {\small
		\[
		\begin{gathered}
			\mathbf{s}^{W}=(0.707,\,0.707,\,0.5)\\
			\mathbf{c}^{W}=(0,\,0,\,0.5)\\
			V^{W}=0.25
		\end{gathered}
		\]
        }
		\caption{}
		\label{QSEWTh}
		\end{subfigure} 
		\hfill
		\begin{subfigure}[t]{0.3\textwidth}
		\includegraphics[width=0.85\linewidth]{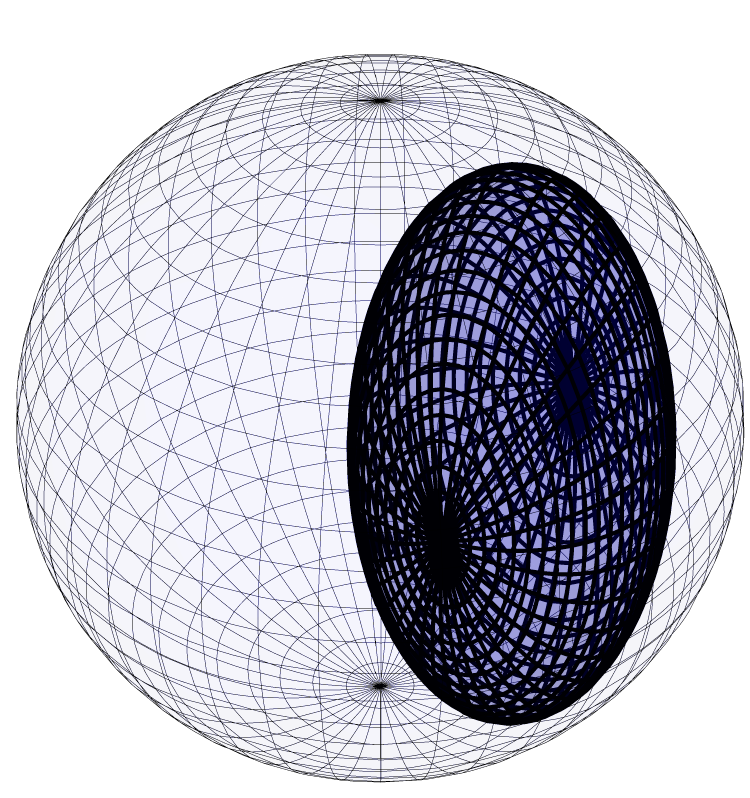}
		{\small
        \[
		\begin{gathered}
			\mathbf{s}^{W\overline W}=(0.894,\,0.447,\,0.4)\\
			\mathbf{c}^{W\overline W}=(0.4,\,0,\,0)\\
			V^{W\overline W}=0.16
		\end{gathered}
		\]
        }
        \caption{}
		\label{QSEWWbTh}
		\end{subfigure}
	\caption{QSEs (theoretical) corresponding to the two-qubit subsystems of 
	(a) $\vert W \rangle_{ABC}$ \ \  (b) $\vert W\overline{W}\rangle_{ABC}$   }
	\label{fig:QSEWWSupTh}
\end{figure}

Using the correlation matrix~(see Eq. (\ref{T}))  $T^{W}=T^{W}_{ij}=\mbox{diag} \left(\tfrac{2}{3},\,\tfrac{2}{3},\,-\,\tfrac{1}{3}  \right)$,   $ij= AB,\, BC, \, AC$ and  Bloch vector $\left(0,\,0,\,\frac{1}{3} \right)$ of individual qubits,  we determine the center  of the ellipsoid  $\mathcal{E}^{W}$,  using Eq. (\ref{cA}):
\begin{equation}
\mathbf{c}^{\rm W}=\left(0,\,0,\,\frac{1}{2}\right)
\end{equation} 
The eigenvalues and eigenvectors of the matrix $Q^W$ (see Eq. (\ref{QA})) then determine the semiaxis lengths and principal directions of  $\mathcal{E}^{W}$.
The eigenvalues $\chi_r$, $r=1,\,2,\,3$ of the $3\times 3$ real symmetric matrix $Q^{W}$  (see Eq. (\ref{QA}))  are seen to be 
\begin{equation}
\label{chis}
\chi_1=\chi_2=\tfrac{1}{2}, \ \ \ \chi_3=\tfrac{1}{4} 
\end{equation} 
with the corresponding eigenvectors 
$X^W_{1}=(1,0,0)$, $X^W_{2}=(0,1,0)$, $X^W_{3}=(0,0,1)$. The orientation matrix is thus a $3\times 3$ identity matrix $\mathbf{I}_3$,  indicating that the principal axes of the QSE   $\mathcal{E}^{W}$ are aligned with the axes of the Bloch sphere. 
The semiaxis lengths of $\mathcal{E}^{W}$ are given by $\mathbf{s}^{W}=\left( \sqrt{\chi}_1,\,\sqrt{\chi}_2,\, \sqrt{\chi}_3\right)$,  yielding (see Eq. (\ref{chis}))
\begin{equation}
\mathbf{s}^{W}=\left(\frac{1}{\sqrt{2}},\,\frac{1}{\sqrt{2}},\, \frac{1}{2}\right)
\end{equation}
The QSEs of the reduced two-qubit subsystems of the three-qubit W-state  are thus shifted spheroids touching the surface of the Bloch sphere (see Fig. (\ref{QSEWTh})) with volume $V^{W}=
\sqrt{\chi_1\chi_2\chi_3}=\tfrac{1}{4}$ (see Eq. (\ref{chis})). 
 
 In an exactly similar manner, using the correlation matrix $T^{W\overline W}=\mbox{diag} \left(\tfrac{2}{3},\,\tfrac{2}{3},\,-\,\tfrac{1}{3}  \right)$,   $ij= AB,\, BC, \, AC$  and the  Bloch vector $\left(\tfrac{2}{3},\,0,\,0  \right)$ of the individual qubits of the ${\rm{W}}\overline{\rm W}$ state, we determine the center (see Eq. (\ref{cA})) $\mathbf{c}^{W\overline W}$ of the steering ellipsoid  $\mathcal{E}^{W\overline W}$:
 \begin{equation}
\mathbf{c}^{W\overline W}=\left(\frac{2}{5},\,0,\,0\right)
\end{equation}
The eigenvalues $\xi_r$, $r=1,\,2,\,3$ of $Q^{W\overline W}$ (see Eq. (\ref{QA}))  are seen to be 
\begin{equation}
\label{xis}
\xi_1=\frac{4}{5},\  \ \xi_2=\frac{1}{5}, \ \ \xi_3=\frac{4}{25} 
\end{equation}
and the associated eigenvectors lead to the orientation matrix 
\[ 
\mathbf{R}^{W\overline W}=\begin{pmatrix} 0 & 1 & 0 \\ 0 & 0 & 1 \\ 1 & 0 & 0
\end{pmatrix}.
\]
The principal axes of the steering ellipsoid $\mathcal{E}^{W\overline W}$ are therefore rotated relative to those of the Bloch sphere by an angle $\tfrac{2\pi}{3}$ about the axis $\left(\tfrac{1}{\sqrt{3}},\,\tfrac{1}{\sqrt{3}},\,\tfrac{1}{\sqrt{3}}\right)$ (see Fig. (\ref{QSEWWbTh})). The values of $\xi_i$ given in Eq. (\ref{xis}) yield the semiaxis lengths $\sqrt{\xi_i}$, $i=1,\,2,\,3$ and volume  $V^{W\overline W}=\sqrt{\xi_1\xi_2 \xi_3}$ of $\mathcal{E}^{W\overline W}$:  
\begin{equation}
\mathbf{s}^{W\overline W}=\left(\frac{2}{\sqrt{5}},\,\frac{1}{\sqrt{5}},\, \frac{2}{5}\right), \qquad V^{W\overline W}=\frac{4}{25}. 
\end{equation} 
An interesting feature of the two-qubit reduced states of the three-qubit $W$ and $W\overline{W}$ states is that they possess an identical correlation matrix,
$T^{W}=T^{W\overline W}=\operatorname{diag}\left(\tfrac{2}{3},\tfrac{2}{3},-\tfrac{1}{3}\right),$
but have distinctly different local Bloch vectors, given by $\mathbf{a}^{W}=
\left(0,0,\tfrac{1}{3}\right),  \mathbf{a}^{W\overline W}=\left(\frac{2}{3},0,0\right).$
Consequently, despite having identical correlation matrices, the two-qubit reduced states of three-qubit W and ${\rm{W}}\overline{\rm W}$ states exhibit distinct steering ellipsoids, highlighting the crucial role of the local Bloch vectors in determining the geometrical characteristics of two-qubit states.

\subsection{CSEs associated with three-qubit W and ${\rm{W}}\overline{\rm W}$ states} 
 We now construct the CSEs associated with the two-qubit marginals of three-qubit W and ${\rm{W}}\overline{\rm W}$ states. As discussed in
Refs.~\cite{bgdpra,jqis}, the states $\vert {\rm {W}}\rangle_{ ABC}$ and $\vert {\rm {W\overline{W}}}\rangle_{ ABC}$ belong respectively, to the
two- and three-distinct-Majorana-spinor classes~\cite{maj,aruqip}
and are therefore inequivalent under SLOCC~\cite{bgdpra,jqis}.
This distinction motivates a comparative study of the CSEs
associated with their two-qubit reductions, as a proof of principle.

\begin{figure}[H]  
	\begin{subfigure}[t]{0.3\textwidth}
		\includegraphics[width=0.85\linewidth]{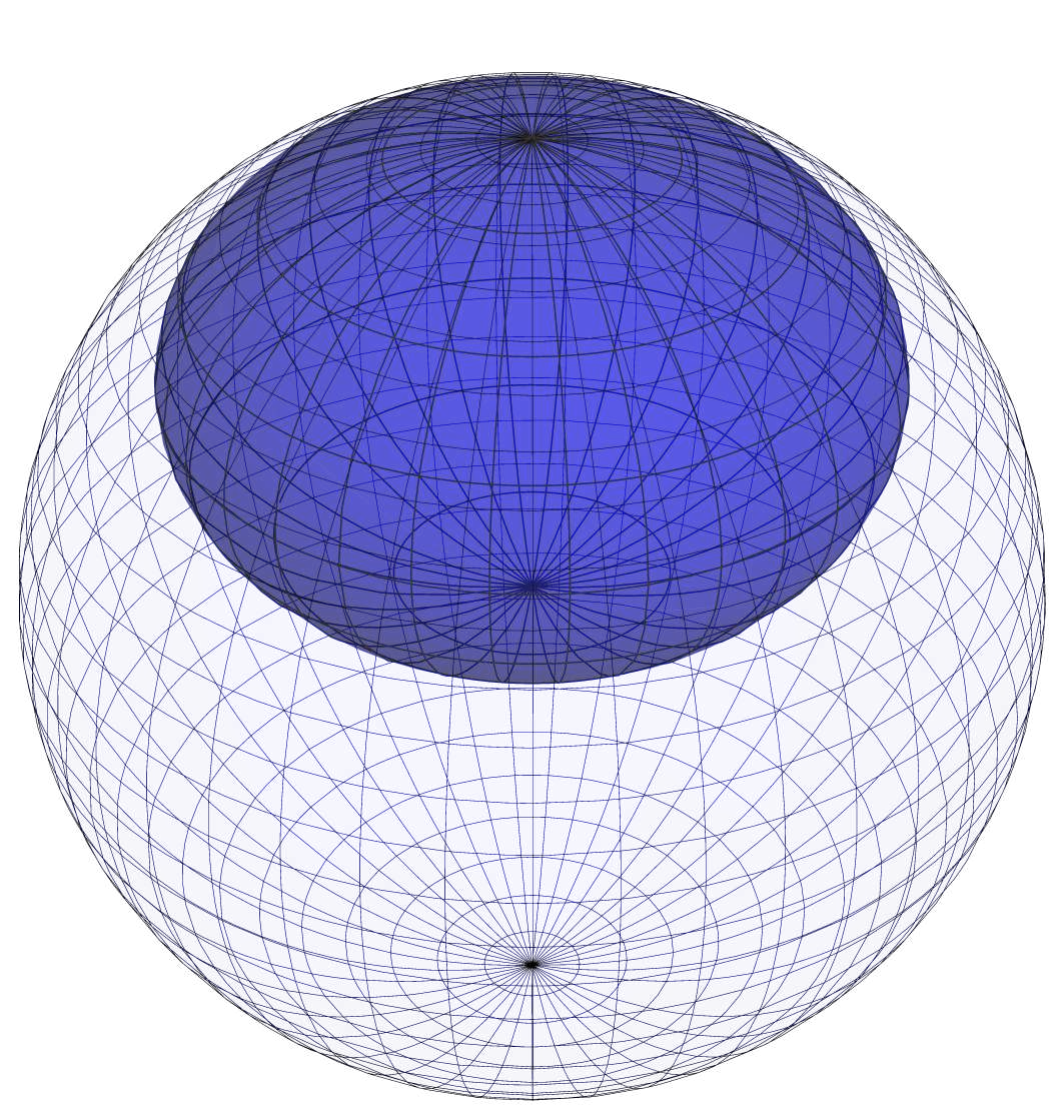}
        {\small
		\[
		\begin{gathered}
			\mathbf{s}^W_{\rm can}=(0.707,\,0.707,\,0.5)\\
			\mathbf{c}^W_{\rm can}=(0,\,0,\,0.5)\\
			V^{W}_{\rm can}=0.25
		\end{gathered}
		\]
        }
		\caption{}
        \label{CSEWTh}
		\end{subfigure}
		\hfill
		\begin{subfigure}[t]{0.3\textwidth}
		\includegraphics[width=0.85\linewidth]{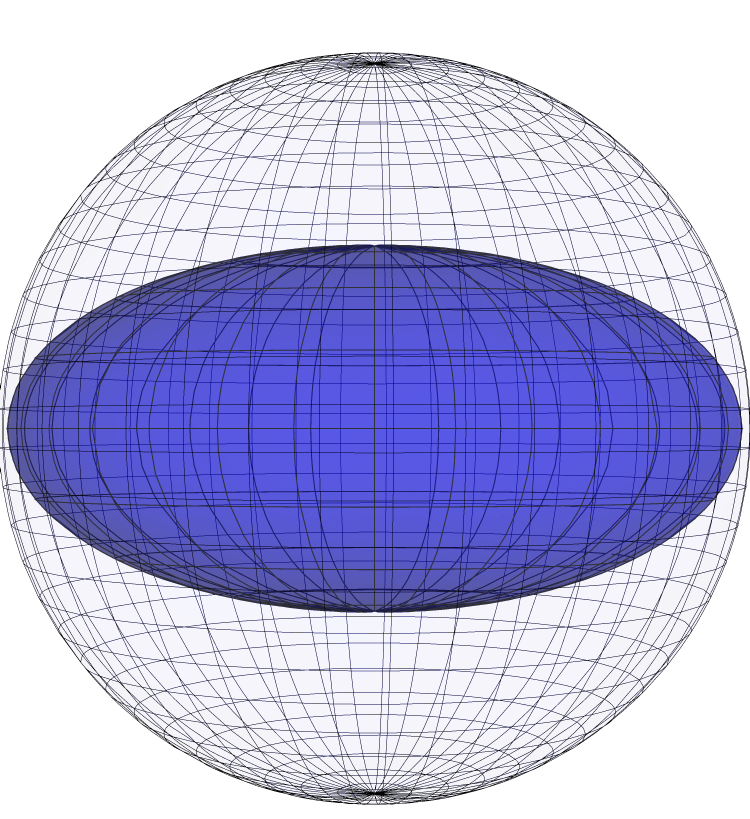}
		{\small
        \[
		\begin{gathered}
			\mathbf{s}^{W\overline W}_{\rm can}=(1,\,0.5,\,0.5)\\
			\mathbf{c}^{W\overline W}_{\rm can}=(0,\,0,\,0)\\
			V^{W\overline W}_{\rm can}=0.25
		\end{gathered}
		\]
		}
        \caption{}
        \label{CSEWsupTh}
		\end{subfigure}
	\caption{ CSEs corresponding to the two-qubit subsystems of (a) $\vert W \rangle_{ABC}$ \ \   (b) $\vert W\overline{W}\rangle_{ABC}$  }
	\label{fig:CSEWWsupTh}
\end{figure}

To characterize these ellipsoids, we first construct the $4\times 4$ real matrix $\Gamma=G \Lambda^{\mathsf T}G \Lambda$ (see Eq. (\ref{gamma})) associated with their two-qubit subsystems.
For the W-state,  
\begin{equation}
\label{gammaw}
\Gamma^{W}=\frac{1}{9}
\ba{rccc}
8&0&0&4\\
0&4&0&0\\
0&0&4&0\\
-4 &0&0&0
\ea.
\end{equation}
 One of the eigenvectors of the four-fold degenerate eigenvalue  $\mu=\tfrac{4}{9}$ of  $\Gamma^{W}$ is  $X=(1,0,0,-1)$ that satisfies the relation $X^{\mathsf T}\,G\,X=0$ (see Eq. (\ref{neutral})). On comparison of Eq. (\ref{gammaw}) with Eq. (\ref{o2c}), it follows that    
$\Gamma^{W}$ is in the canonical form $\Gamma^{(2c)}_{AB}$ (see Eq. (\ref{o2c})) with $\phi_0=\tfrac{8}{9}$. The CSE is thus seen to be 
a shifted spheroid (see Fig, (\ref{CSEWTh})) with semiaxis lengths $\mathbf{s}_{\rm can}^W$ and $\mathbf{c}_{\rm can}^W$:
\begin{equation}
\label{scw}
\mathbf{s}_{\rm can}^W=\left(\frac{1}{\sqrt{2}},\,\frac{1}{\sqrt{2}},\,\frac{1}{2}\right),  \qquad  \mathbf{c}_{\rm can}^W=(0,\,0,\,\tfrac{1}{2}).
\end{equation}  
More generally, the CSEs of the entire W-class of states, the family of three-qubit pure states that are SLOCC equivalent to 
 $\vert W\rangle_{ABC}$, are shifted spheroids~\cite{bgdpra,can} centered at $\left(0,\,0,\,\tfrac{1}{2}\right)$ with semiaxis lengths~$\left(\tfrac{1}{\sqrt{2}},\,\tfrac{1}{\sqrt{2}},\,\tfrac{1}{2}\right)$. 
 It is interesting to observe that the QSE corresponding to two-qubit reduced states of  $\vert W\rangle_{ABC}$ matches exactly with that of its canonical counterpart (see Figs.~(\ref{QSEWTh}), (\ref{CSEWTh})). 
 
 For the two-qubit subsystems of $\vert W\overline{W}\rangle_{ABC}$, the real $4\times 4$ matrix $\Gamma^{W\overline{W}}=G\Lambda^{\mathsf T}\,G\,\Lambda$ has two-fold degenerate eigenvalues $\mu_{0}=\mu_{1}=\tfrac{4}{9}$ and $\mu_{2}=\mu_{3}=\tfrac{1}{9}$. The eigenvector $X=(2,\,-1,\,0,\,0)$ corresponding to the largest eigenvalue 
$\mu_{0,1}=\tfrac{4}{9}$ satisfies  $X^{\mathsf T}\,G\,X>0$ (see Eq. (\ref{positive})). The CSEs  of the two-qubit subsystems  of  $\vert W\overline{W}\rangle_{ABC}$ is thus a spheroid (see Fig. (\ref{CSEWsupTh})) centered at the 
origin with semiaxis lengths 
\begin{equation}
\label{sww}
\mathbf{s}_{\rm can}^{W\overline W}=\left(1,\,\tfrac{1}{2},\,\tfrac{1}{2}\right)     
\end{equation}
For the three-qubit W state, the three two-qubit reduced states are identical, with pairwise concurrence $C^W=\tfrac{2}{3}$ and the three-tangle $\tau^{\rm W}=0$. These values are consistent with Eqs. (\ref{tau2}), (\ref{con}) since the Lorentz-invariant eigenvalues of each \(\Gamma_{ij}^{W}\) are four-fold degenerate, with $\mu^{ij}=\frac{4}{9}$. For the three-qubit $\rm{W}\overline{\rm W}$ state, the pairwise concurrence and three-tangle are $C^{W\overline W}=\tfrac{1}{3}$ and $\tau^{W\overline W}=\tfrac{1}{3}$, respectively.  Here too, Eqs. (\ref{tau2}), (\ref{con}) are satisfied by the doubly degenerate eigenvalues $\mu_{\rm max}=\tfrac{4}{9}$, $\mu_{\rm min}=\frac{1}{9}$ of  $\Gamma^{W\overline W}$. Furthermore, the semiaxis lengths of the CSEs for both states (see Eqs. (\ref{scw}), (\ref{sww}))  agree with those calculated directly from the corresponding concurrence and three-tangle values (see Eqs. (\ref{saxesww}), (\ref{saxesw})).   
\section{Experimental implementation on the quantum processor \texttt{ibm\_kingston}}
\begin{figure}[H]
    \centering
    \includegraphics[width=0.82\textwidth]{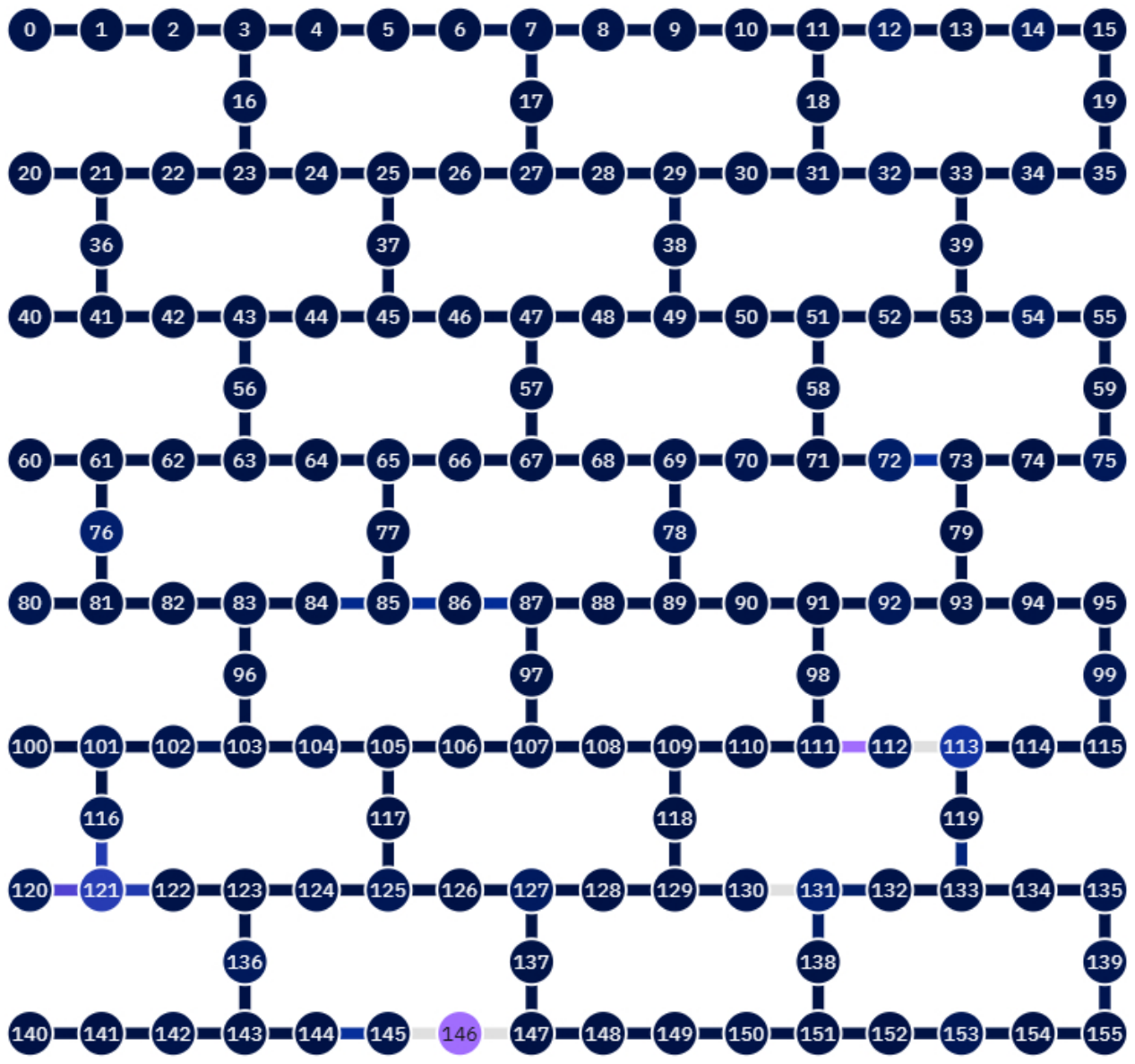}
    \caption{Physical-qubit connectivity of the 156-qubit IBM \texttt{ibm\_kingston} processor. }
    \label{fig:ibm-kingston-architecture}
\end{figure}

We implement the seven-measurement quantum state tomography protocol~\cite{tal,dogra} experimentally on the 156-qubit superconducting
quantum processor \texttt{ibm\_kingston} to reconstruct the two-qubit reduced density matrices of the three-qubit ${\rm W}$ and ${\rm W}\overline{\rm W}$ states. The processor is accessed through the IBM Quantum cloud platform~\cite{url}. Its physical-qubit connectivity and the selected qubits used in our experiments are shown in Fig.~\ref{fig:ibm-kingston-architecture}. 
To assess the consistency of the reconstructed states under temporal variations in processor calibration, we performed four independent sets of experiments, two for each of the states $\vert {\rm {W}}\rangle_{ ABC}$ and 
$\vert {\rm {W\overline{W}}}\rangle_{ ABC}$, on different dates between 10 August 2026 and 12 September 2026. Among the 156 qubits in the quantum processor \texttt{ibm\_kingston}, we selected the qubits exhibiting the best performance and lowest noise levels.  The selected physical-qubit triplets were $(q_{15},q_{19},q_{35})$ for the first two trials, $(q_{13},q_{14},q_{15})$ for the third trial, and
$(q_{80},q_{81},q_{82})$ for the fourth trial. 
The relevant single-qubit calibration parameters, namely the relaxation time $T_1$, dephasing time $T_2$, and readout errors, are listed in Tables~\ref{tab:kingston_calibration_15_19_35} -- \ref{tab:kingston_calibration_80_81_82}.  
The corresponding controlled-Z (CZ) gate errors for the physical-qubit connections used in the experiments are also reported. The calibration timestamps refer to the backend calibration data available for the respective experimental trials.
\begin{table}[H]
	\centering
	\caption{Single-qubit calibration data for physical qubits  $q_{15}$, $q_{19}$ and $q_{35}$ of the IBM
    \texttt{ibm\_kingston} processor. Backend calibration timestamp: 12 August 2026,
    23:21:16 IST.}
\label{tab:kingston_calibration_15_19_35}
	\renewcommand{\arraystretch}{1.25}
	\setlength{\tabcolsep}{8pt}
	\begin{tabular}{c c c c c c c}
		\hline
		\textbf{Qubit} 
		& \textbf{$T_1$ ($\mu$s)}
		& \textbf{$T_2$ ($\mu$s)}
		& \textbf{$p(0|1)$ error}
		& \textbf{$p(1|0)$ error}
		& \textbf{Readout error}
		& \textbf{CZ error} \\
		\hline
		15 & 370.95 & 318.26 & 0.012 & 0.002 & 0.007 & 15\_19:0.001766 \\
		19 & 331.92 & 263.15 & 0.016 & 0.013 & 0.014 & 19\_35:0.000860 \\
		35 & 334.63 & 384.97 & 0.023 & 0.024 & 0.023 & 35\_19:0.000860 \\
		\hline
	\end{tabular}
\end{table}
\begin{table}[H]
	\centering
	\caption{Single-qubit calibration data for physical qubits
    $q_{15}$, $q_{19}$ and $q_{35}$ of the IBM
    \texttt{ibm\_kingston} processor.
    Backend calibration timestamp: 14 August 2026,
    15:16:07 IST.}
\label{tab:kingston_calibration_15_19_35_aug14}
	\renewcommand{\arraystretch}{1.25}
	\setlength{\tabcolsep}{8pt}
	\begin{tabular}{c c c c c c c}
		\hline
		\textbf{Qubit}
		& \textbf{$T_1$ ($\mu$s)}
		& \textbf{$T_2$ ($\mu$s)}
		& \textbf{$p(0|1)$ error}
		& \textbf{$p(1|0)$ error}
		& \textbf{Readout error}
		& \textbf{CZ error} \\
		\hline
		15 & 205.09 & 237.26 & 0.007 & 0.003 & 0.005 & 15\_19:0.002733 \\
		19 & 256.70 & 217.70 & 0.011 & 0.015 & 0.013 & 19\_35:0.002066 \\
		35 & 254.08 & 363.64 & 0.029 & 0.049 & 0.039 & 35\_19:0.002066 \\
		\hline
	\end{tabular}
\end{table}
\begin{table}[H]
	\centering
	\caption{Single-qubit calibration data for physical qubits $q_{13}$, $q_{14}$ and $q_{15}$ of the IBM \texttt{ibm\_kingston} processor.  Backend calibration timestamp: 10 September 2026, 23:05:12 IST.}
	\label{tab:kingston_calibration_13_14_15}
	\renewcommand{\arraystretch}{1.25}
	\setlength{\tabcolsep}{8pt}
	\begin{tabular}{c c c c c c c}
		\hline
		\textbf{Qubit}
		& \textbf{$T_1$ ($\mu$s)}
		& \textbf{$T_2$ ($\mu$s)}
		& \textbf{$p(0|1)$ error}
		& \textbf{$p(1|0)$ error}
		& \textbf{Readout error}
		& \textbf{CZ error} \\
		\hline
		13 & 264.84 & 357.50 & 0.006 & 0.003 & 0.005 & 13\_14:0.001883 \\
		14 & 338.60 & 518.27 & 0.021 & 0.011 & 0.016 & 14\_15:0.005483 \\
		15 & 285.84 & 292.79 & 0.007 & 0.003 & 0.005 & 15\_14:0.005483 \\
		\hline
	\end{tabular}
\end{table}
\begin{table}[H]
	\centering
	\caption{Single-qubit calibration data for physical qubits
    $q_{80}$, $q_{81}$ and $q_{82}$ of the IBM
    \texttt{ibm\_kingston} processor.
    Backend calibration timestamp: 12 September 2026,
    23:17:59 IST.}
	\label{tab:kingston_calibration_80_81_82}	
	\renewcommand{\arraystretch}{1.25}
	\setlength{\tabcolsep}{8pt}	
	\begin{tabular}{c c c c c c c}
		\hline
		\textbf{Qubit}
		& \textbf{$T_1$ ($\mu$s)}
		& \textbf{$T_2$ ($\mu$s)}
		& \textbf{$p(0|1)$ error}
		& \textbf{$p(1|0)$ error}
		& \textbf{Readout error}
		& \textbf{CZ error} \\
		\hline
		80 & 291.60 & 361.58 & 0.025 & 0.017 & 0.021 & 80\_81:0.001583 \\
		81 & 357.52 & 314.94 & 0.013 & 0.005 & 0.009 & 81\_82:0.003672 \\
		82 & 243.83 & 316.98 & 0.011 & 0.003 & 0.007 & 82\_81:0.003672 \\
		\hline
	\end{tabular}
\end{table}  
All experiments were conducted using Qiskit Runtime. The circuits were transpiled onto the corresponding selected physical-qubit triplets, and each measurement circuit was executed with 10,000 shots.  
\subsection{Two-qubit tomography}
The two-qubit tomography scheme adopted in this work employs seven measurement settings~\cite{dogra,tal}, listed in Table~\ref{tab:tomography}. We briefly describe how the 15 independent real parameters of an arbitrary two-qubit density matrix are determined from the probabilities of the measurement outcomes associated with these settings.

\begin{figure}[H]
    \centering
    \includegraphics[width=0.3\textwidth]{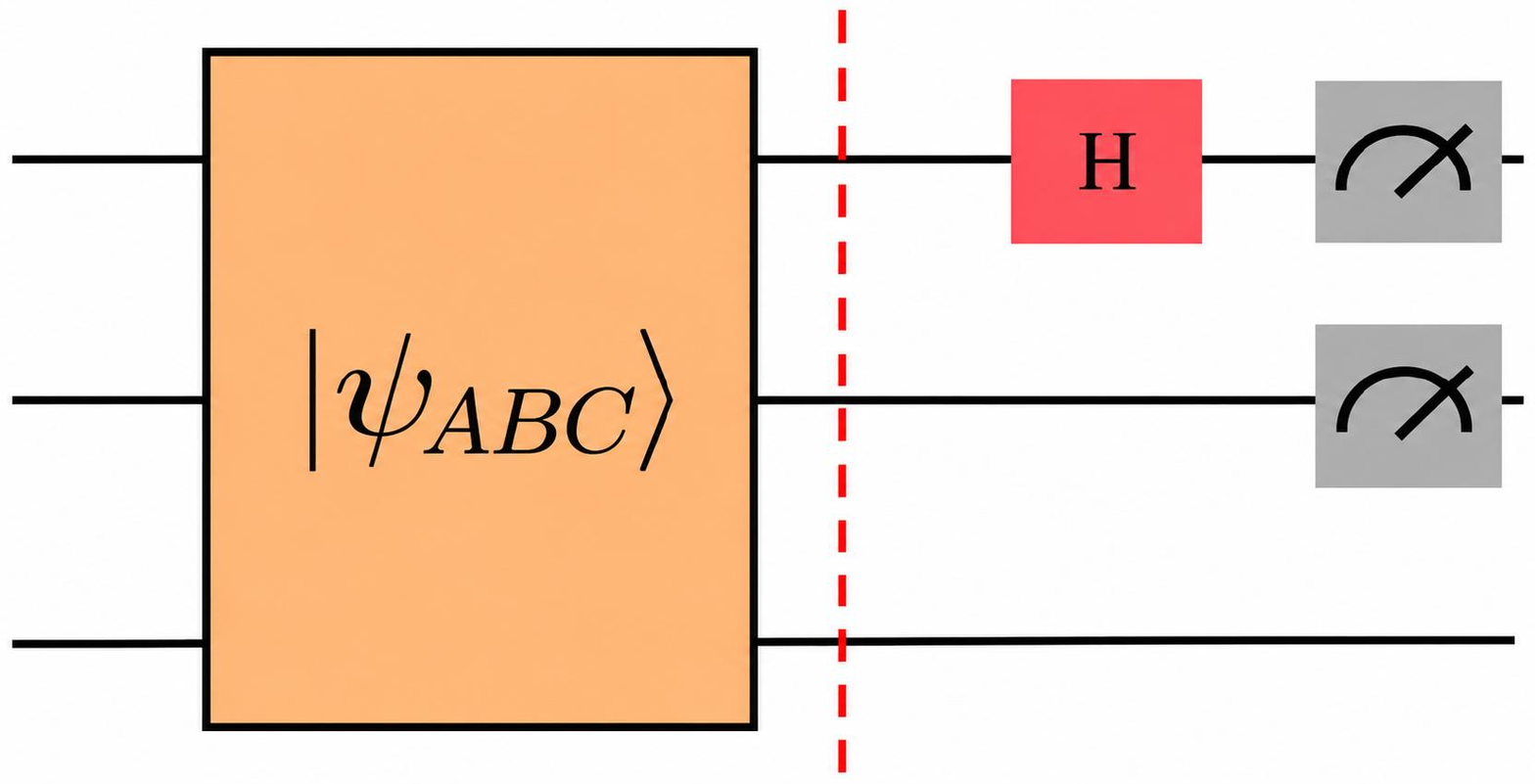}
		\hspace{0.08\textwidth}
		\includegraphics[width=0.3\textwidth]{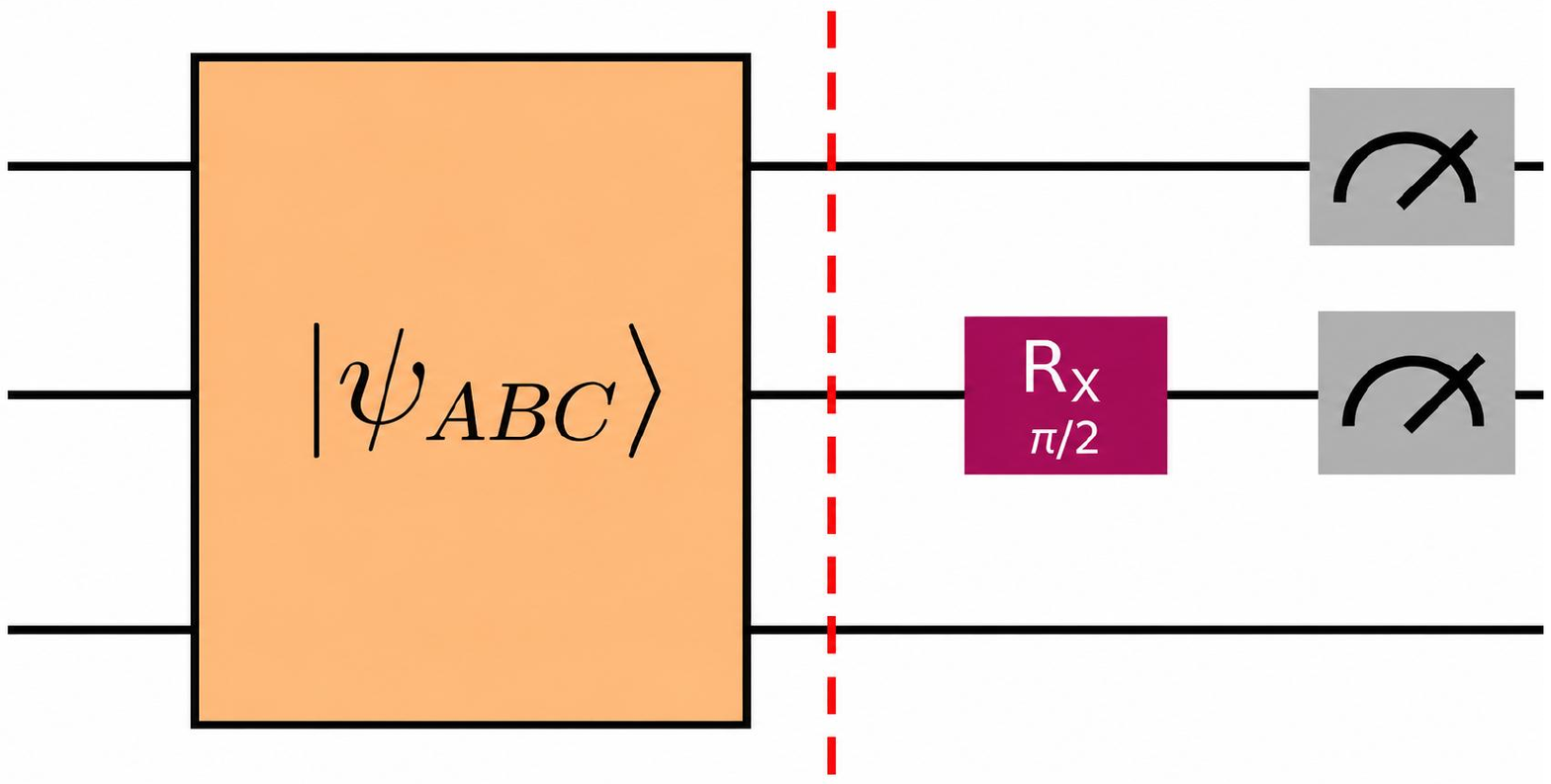}
		\hspace{0.08\textwidth}
		\includegraphics[width=0.3\textwidth]{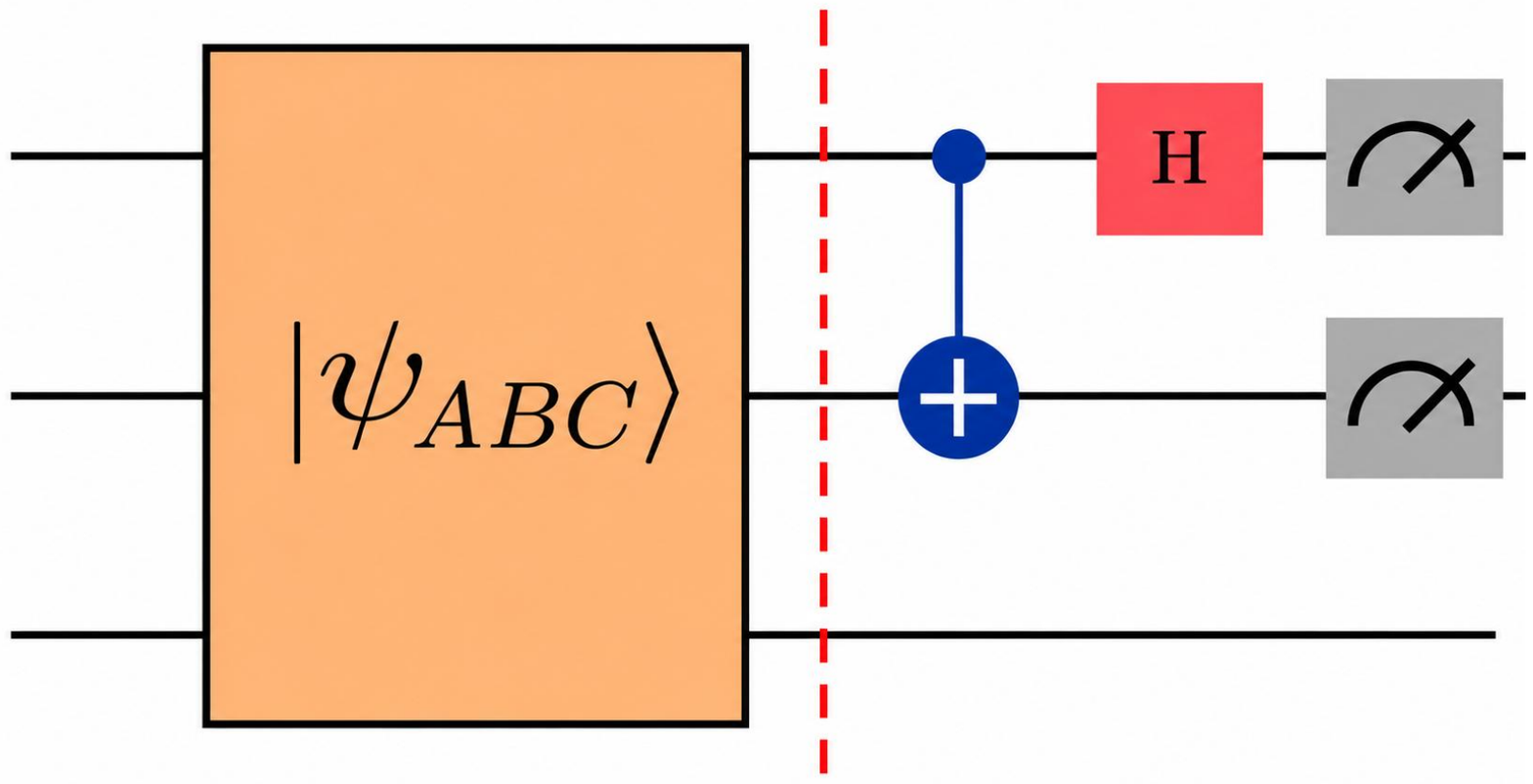}
    \caption{Circuits for the measurement settings $(H\otimes I)$, $(I\otimes R_x(\pi/2))$ and  $(H\otimes I)\,\mathrm{CNOT}$}
    \label{fig:measurement}
    \end{figure}

\begin{figure}[htbp]
    \centering
    \includegraphics[width=0.8\textwidth]{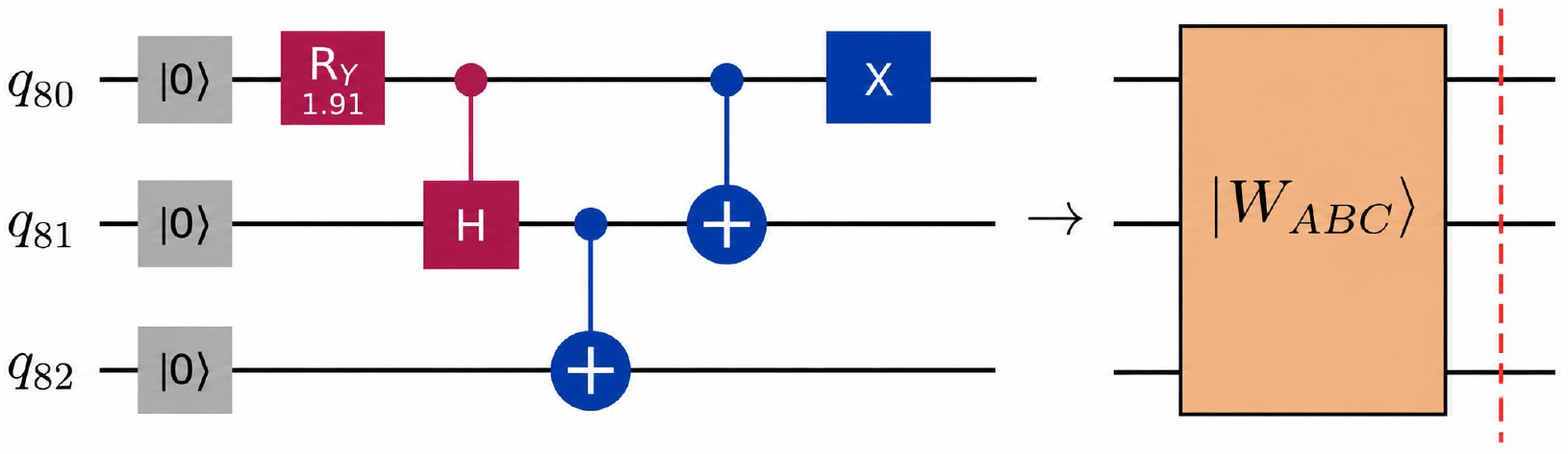}
    \caption{Quantum circuit for the preparation of the three-qubit W-state on \texttt{ibm\_kingston}}
    \label{fig:wstatecircuit}
    \end{figure}

\begin{figure}[htbp]
    \centering
    \includegraphics[width=0.85\textwidth]{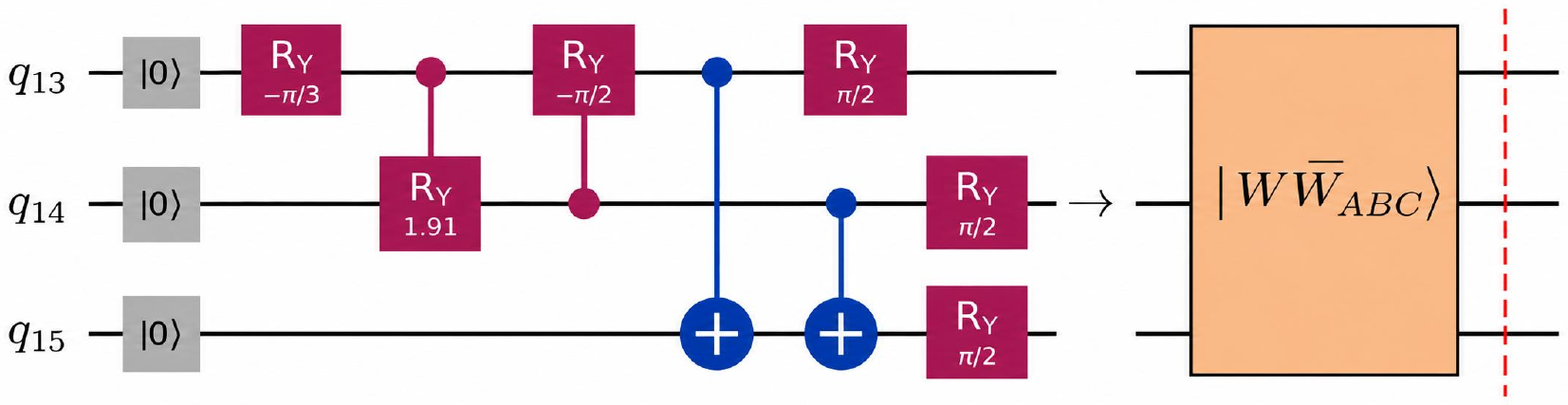}
    \caption{Quantum circuit for the preparation of the three-qubit $\rm{W}\overline{\rm W}$ state on \texttt{ibm\_kingston}}
    \label{fig:wsupcircuit}
    \end{figure}

\begin{table}[H]
	\centering
	\caption{Two-qubit tomography scheme.}
	{%
		\begin{tabular}{|l|l|l|}
			\hline
			Tomographic  &
			Probabilities of   &
			  $\rho_{\alpha\beta}$
			\\
			unitary operations &
			computational basis measurements
			&
			\\
             & & \\
			\hline
			$I_2\otimes I_2$
			&
			
			$P_{\rm zz}(i,j)
			=
			\mathrm{Tr}\left[\rho\,(\Pi_i\otimes\Pi_j)\right]
			$
			&
			$\rho_{11},\rho_{22},\rho_{33},\rho_{44}$
			\\
            & & \\
			\hline
			 			$H\otimes I_2$
			&
			$P_{\rm Hzz}(i,j)
			=
			\mathrm{Tr}\left[\rho\,(H\,\Pi_i\,H\otimes\Pi_j)\right]
			$
			&
			$\mathrm{Re}\,(\rho_{13}),\mathrm{Re}\,(\rho_{24})$
			\\
             & & \\
			\hline 
$R_x(\pi/2)\otimes I_2$
			&
			$
			P_{Rzz}(i,j)
			=
			\mathrm{Tr}
			\!\left[
			\rho\,
			\left(R_x(\pi/2)\,
			\Pi_i\,
			R_x^{\dagger}(\pi/2)
			\otimes
			\Pi_j \right)
			\right]
			$
			&
			$\mathrm{Im}\,(\rho_{13}),\mathrm{Im}\,(\rho_{24})$
			\\
            & & \\ \hline 
            $I_2\otimes H$
			&
			$P_{\rm zHz}(i,j)
			=
			\mathrm{Tr}
			\!\left[\rho\,(\Pi_i\otimes H\,\Pi_j\,H)\right]
			$
			&
			$\mathrm{Re}\,(\rho_{12}),\mathrm{Re}\,(\rho_{34})$
			\\
            & & \\
			\hline
			$I_2\otimes R_x(\pi/2)$
			&
			$P_{\rm zRz}(i,j)
			=
			\mathrm{Tr}
			\left[
			\rho\,
			(\Pi_i\otimes
			R_x(\pi/2)\,
			\Pi_j\,
			R_x^{\dagger}(\pi/2))
			\right]$
			&
			$\mathrm{Im}\,(\rho_{12}),\mathrm{Im}\,(\rho_{34})$
			\\
             & & \\
			\hline
			$(H\otimes I_2)\,\mathrm{CNOT}$
			&
			$
			P_{\rm CHzz}(i,j)
			=
			\mathrm{Tr}
			\!\left[\rho\,\mathrm{CNOT}\!\left(H\,\Pi_i\,H\otimes\Pi_j\right)\!\mathrm{CNOT}\right]
			$
			&
			$\mathrm{Re}\,(\rho_{14}),\mathrm{Re}\,(\rho_{23})$
			\\
            & & \\
			\hline
						$\left(R_x(\pi/2)\otimes I_2\right)\,\mathrm{CNOT}$
			&
			$
			P_{\rm CRzz}(i,j)=\mathrm{Tr}
			\!\left[\rho\,\mathrm{CNOT}\!\left(R_x(\pi/2)\,\Pi_i\,R_x^{\dagger}(\pi/2)\otimes\Pi_j\right)\!\mathrm{CNOT}\right]
			$
			&
			$\mathrm{Im}\,\rho_{14},\mathrm{Im}\,\rho_{23}$
			\\
            & & \\
			\hline
		\end{tabular}
	}
    \label{tab:tomography}
	\end{table}
We express the density matrix in the computational basis $\{|00\rangle,|01\rangle,|10\rangle,|11\rangle\}$ in the form $\rho=\sum_{\alpha,\beta}\, \rho_{\alpha\beta}\,\vert \alpha\rangle\langle \beta\vert$, where $\alpha,\beta=1,2,3,4$. Here, $\rho_{\alpha\beta}$ denotes the matrix element $\langle \alpha|\rho_{AB}|\beta\rangle$, where
$|\alpha\rangle$, $|\beta\rangle$ correspond to the elements of the ordered computational basis 
$\{|00\rangle,|01\rangle,|10\rangle,|11\rangle\}$, with $\alpha,\beta=1,2,3,4$, respectively.   Let
$\Pi_i=|i\rangle\langle i|$, $i=0,1$, denote the projectors onto the computational-basis states of a
single qubit. For a measurement setting represented by the unitary operation $U$, the probability of obtaining
the outcome $(i,j)$ upon measurement in the computational basis is 
\begin{equation}
P_U(i,j)=
\operatorname{Tr}\left[
\rho\,U^\dagger(\Pi_i\otimes\Pi_j)U
\right].
\end{equation}
Here, $U$ denotes unitary operation applied prior to  
the computational-basis measurement. The seven settings
and the corresponding density-matrix elements determined
from the outcome probabilities are listed in
Table~\ref{tab:tomography}.
\begin{itemize}
\item The setting $I_2\otimes I_2$ corresponds to direct measurement in the computational (Pauli $Z$) basis. The resulting
probabilities correspond  to the diagonal elements of $\rho$:
\begin{equation}
\begin{aligned}
P_{\rm zz}(0,0)&=\rho_{11},&
P_{\rm zz}(0,1)&=\rho_{22},\\
P_{\rm zz}(1,0)&=\rho_{33},&
P_{\rm zz}(1,1)&=\rho_{44}.
\end{aligned}
\end{equation}
Since $\operatorname{Tr}\rho=1$, only three of these
diagonal elements are independent.
\item  The remaining six measurement settings determine the
real and imaginary parts of the six off-diagonal
elements of $\rho$. In particular, the required
relations between the probability differences and the
off-diagonal elements are given by  
\begin{eqnarray} 
    \label{detail}
    P_{\rm Hzz}(0,0)-P_{\rm Hzz}(1,0) &=& 2\,\mathrm{Re}\,(\rho_{13}), \ \ \ \ \ P_{\rm Hzz}(0,1)-P_{\rm Hzz}(1,1)=2\,\mathrm{Re}\,(\rho_{24}) \nonumber  \\ 
    P_{\rm Rzz}(0,0)-P_{\rm Rzz}(1,0) &=& 2\,\mathrm{Im}\,(\rho_{13}), \ \ \ \ \ P_{\rm Rzz}(0,1)-P_{\rm Rzz}(1,1) =2\,\mathrm{Im}\,(\rho_{24}) \nonumber \\
	 P_{\rm zHz}(0,0)-P_{\rm zHz}(1,0) &=& 2\,\mathrm{Re}\,(\rho_{12}), \ \ \ \ \ P_{\rm zHz}(0,1)-P_{\rm zHz}(1,1) = 2\,\mathrm{Re}\,(\rho_{34}) \nonumber\\ 
	P_{\rm zRz}(0,0)-P_{\rm zRz}(1,0)& =& 2\,\mathrm{Im}\,(\rho_{12}),\ \ \ \ \ P_{\rm zRz}(0,1)-P_{\rm zRz}(1,1)  = 2\,\mathrm{Im}\,(\rho_{34}) \\
	  P_{\rm CHzz}(0,0)-P_{CHzz}(1,0) &=& 2\,\mathrm{Re}\,(\rho_{14}),\ \ \ \ \ P_{\rm CHzz}(0,1)-P_{\rm CHzz}(1,1) =2\,\mathrm{Re}\,(\rho_{23})  \nonumber \\ 
	P_{\rm CRzz}(0,0)-P_{\rm CRzz}(1,0) &=& 2\,\mathrm{Im}\,(\rho_{14}), \ \ \ \ \ P_{\rm CRzz}(0,1)-P_{\rm CRzz}(1,1) =2\,\mathrm{Im}\,(\rho_{23}) \nonumber
    \end{eqnarray} 
\end{itemize} 
Quantum circuits corresponding to selected measurement settings from the two-qubit 
tomography scheme (see Table~\ref{tab:tomography}) are shown in Fig.~\ref{fig:measurement}. The circuits for preparing the three-qubit W and $\rm{W}\overline{\rm W}$ states on \texttt{ibm\_kingston} are shown in Figs.~\ref{fig:wstatecircuit} and \ref{fig:wsupcircuit}, respectively. 
\subsection{Error Mitigation} 
IBM quantum processors, operating in the Noisy Intermediate-Scale Quantum (NISQ) era~\cite{Preskill_2018} are subject to various errors arising from hardware imperfections and environmental interactions. Among the principal sources of error are state-preparation and measurement (SPAM) errors, the latter also being referred to as readout errors. The readout errors of a single qubit are characterized by the $2\times 2$ calibration matrix $\mathcal{F}$,
\begin{equation}
\label{eq:single_qubit_error}
{\mathcal{F}} = \begin{pmatrix}
p(0\vert 0) & p(0\vert 1) \\
p(1\vert 0) & p(1\vert 1)
\end{pmatrix}
\end{equation} 
where $p(i|j)$ denotes the conditional probability of obtaining the measurement outcome $i$ when the qubit is prepared in the computational-basis state $|j\rangle$, with $i,j={0,1}$. Readout-error mitigation for a two-qubit measurement setting $M_A M_B$  is then performed according to
\begin{eqnarray*}
{\rm P}_{M_AM_B}^{\rm mitigated} &=& \left( {\mathcal{F}}_A \otimes {\mathcal{F}}_B \right)^{-1} {\rm P}_{M_AM_B}^{\rm expt}
\end{eqnarray*} 
where $\mathcal{F}_A$ and $\mathcal{F}_B$ are the calibration matrices for qubits $A$ and $B$, respectively and 
$\mathbf{P}^{\mathrm{expt}}_{M_A M_B}$ denote the column vector of experimentally observed joint-outcome probabilities $P(i,j)$, $i,j={0,1}$. We have experimentally determined the calibration matrices for all the three qubits $A$, $B$, and $C$ chosen to implement the two-qubit tomography protocol, in all the four independent trials. 
\subsection{Reconstruction of two-qubit subsystems}
\begin{figure}[H]
\begin{subfigure}[t]{0.5\textwidth}
    \includegraphics[width=1\linewidth]{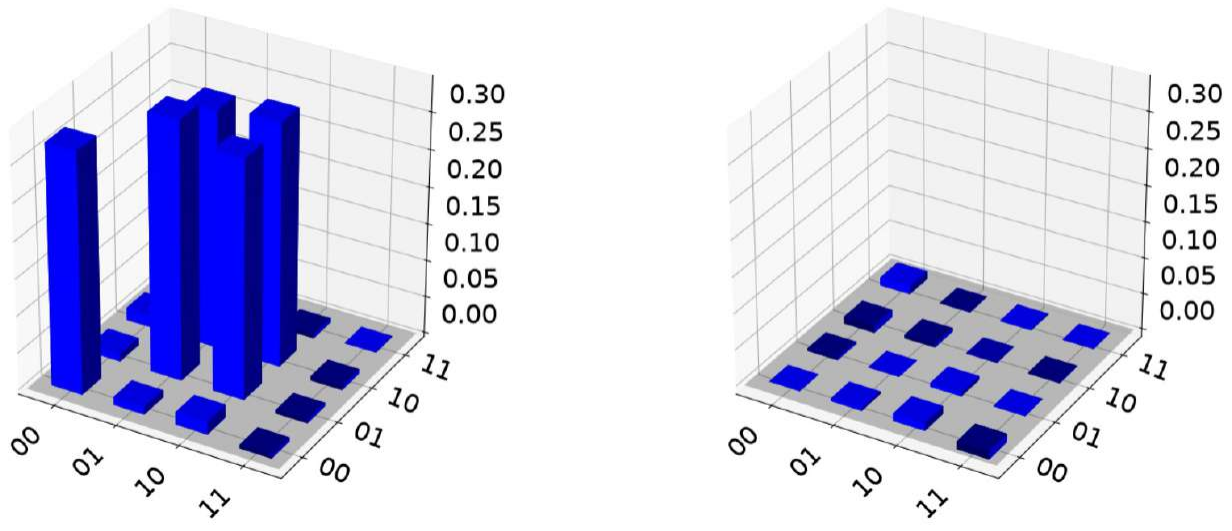}
    \caption{}
    \label{fig:a1li2w}
\end{subfigure}
\hfill
\begin{subfigure}[t]{0.5\textwidth}
    \includegraphics[width=1\linewidth]{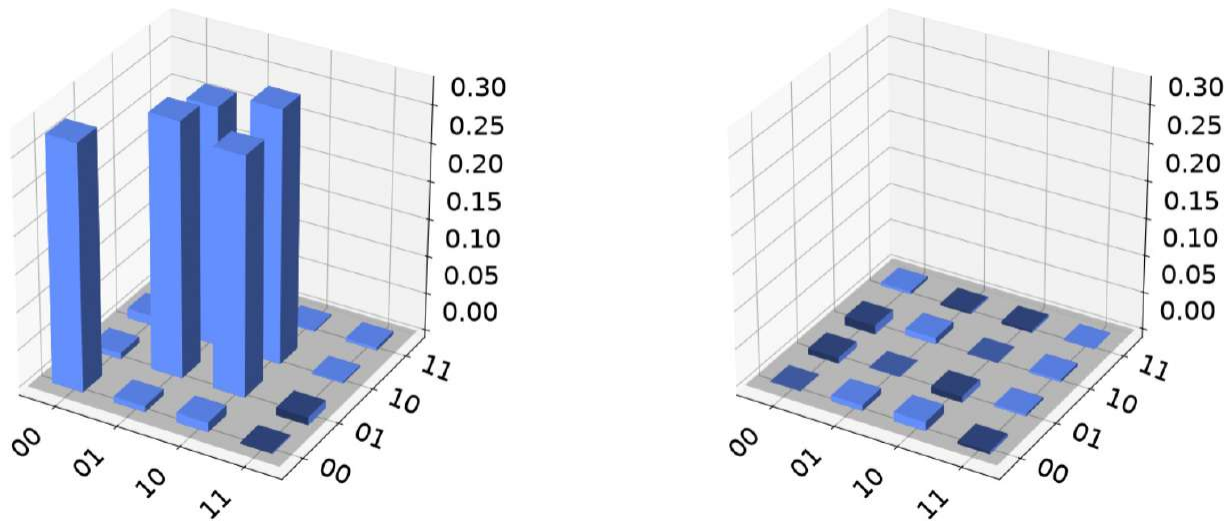}
    \caption{}
    \label{fig:a2li2w}
\end{subfigure}
 \caption{Real (left) and imaginary (right) parts of the matrix elements of the experimentally reconstructed two-qubit reduced density matrices (a) $\rho_{AB}^{\mathrm{expt}}$ and (b) $\rho_{BC}^{\mathrm{expt}}$ of the three-qubit W state. The density matrices were reconstructed by performing LI on the two-qubit tomographic data collected on 14 August 2026 (Trial 1).} 
    \label{fig:W2LI}
\end{figure}

\begin{figure}[H]
\begin{subfigure}[t]{0.5\textwidth}
    \includegraphics[width=1\linewidth]{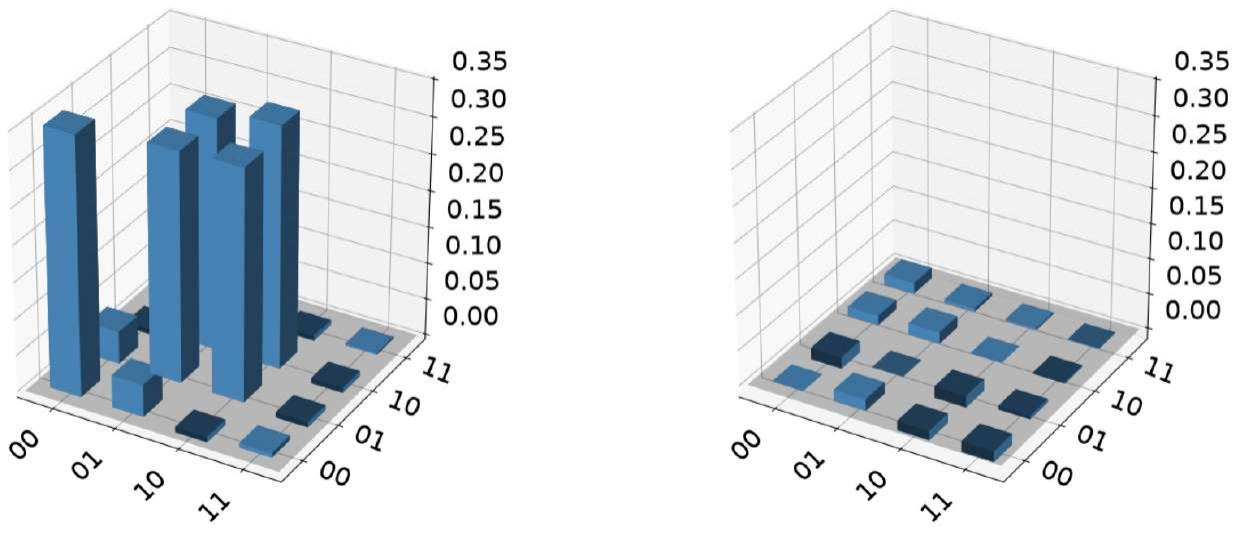}
    \caption{}
    \label{fig:a1mle2w}
\end{subfigure}
\hfill
\begin{subfigure}[t]{0.5\textwidth}
    \includegraphics[width=1\linewidth]{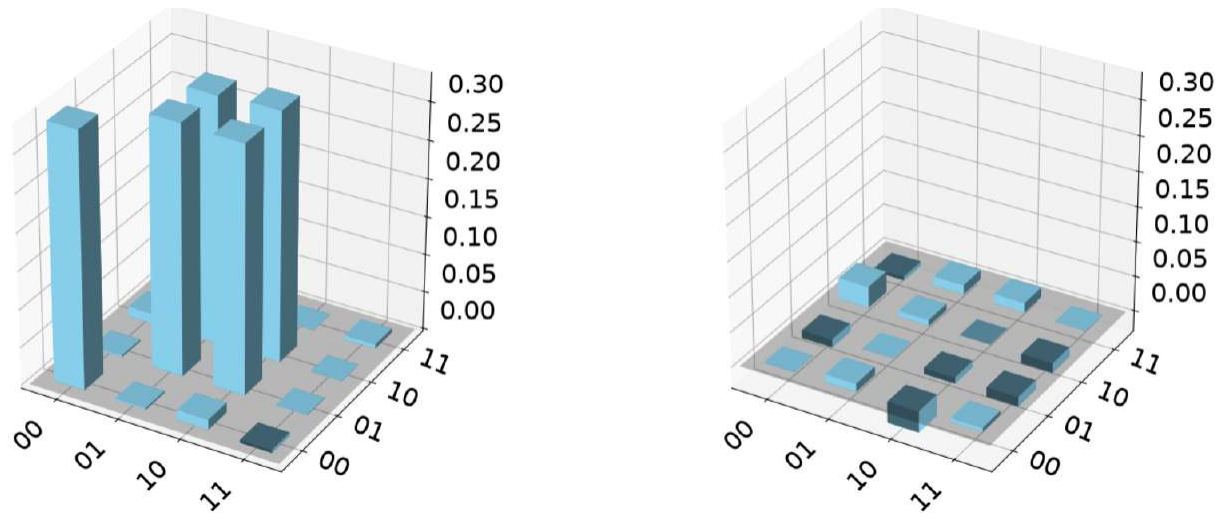}
    \caption{}
    \label{fig:a2mle2w}
\end{subfigure}
 \caption{Real (left) and imaginary (right) parts of the matrix elements of the experimentally reconstructed two-qubit reduced density matrices (a) $\rho_{AB}^{\mathrm{expt}}$ and (b) $\rho_{BC}^{\mathrm{expt}}$ of the three-qubit W-state. The density matrices were reconstructed by performing MLE on the two-qubit tomographic data collected on 12 September 2026 (Trial 2).} 
    \label{fig:W2MLE}
\end{figure}

\begin{figure}[H]
\begin{subfigure}[t]{0.5\textwidth}
    \includegraphics[width=1\linewidth]{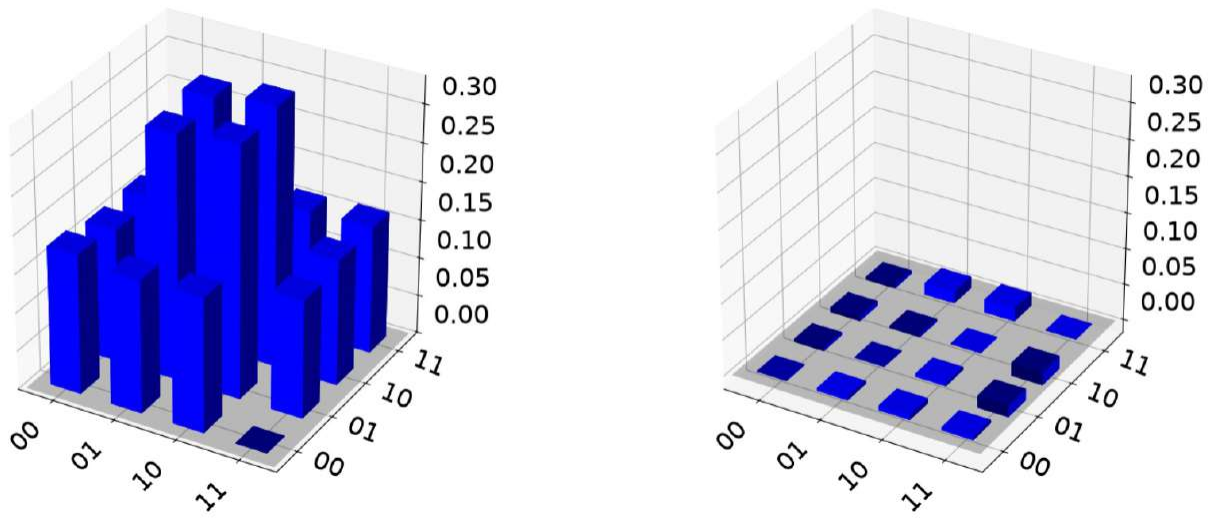}
    \caption{}
    \label{fig:a1li2wwb}
\end{subfigure}
\begin{subfigure}[t]{0.5\textwidth}
    \includegraphics[width=1\linewidth]{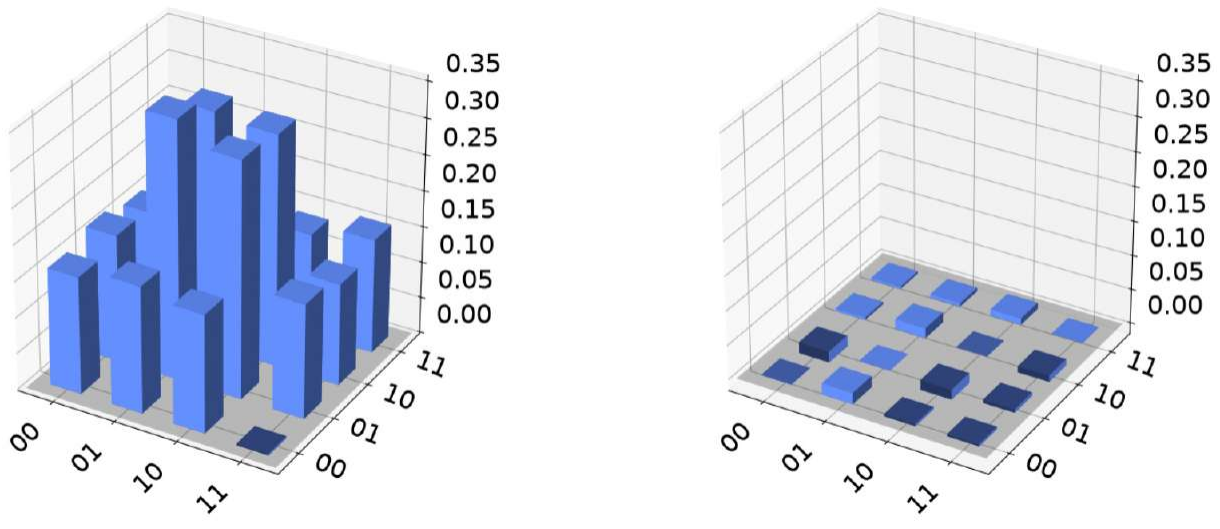}
    \caption{}
    \label{fig:a2li2wwb}
\end{subfigure}
 \caption{Real (left) and imaginary (right) parts of the elements of the experimentally reconstructed two-qubit reduced density matrices (a) $\rho_{AB}^{\mathrm{expt}}$ and (b) $\rho_{BC}^{\mathrm{expt}}$ of the three-qubit $\rm{W}\overline{\rm W}$ state. The density matrices were reconstructed by performing LI on the two-qubit tomographic data collected on 12 August 2026 (Trial 1).} 
    \label{fig:WWb2LI}
\end{figure}

\begin{figure}[H]
\begin{subfigure}[t]{0.5\textwidth}
    \includegraphics[width=1\linewidth]{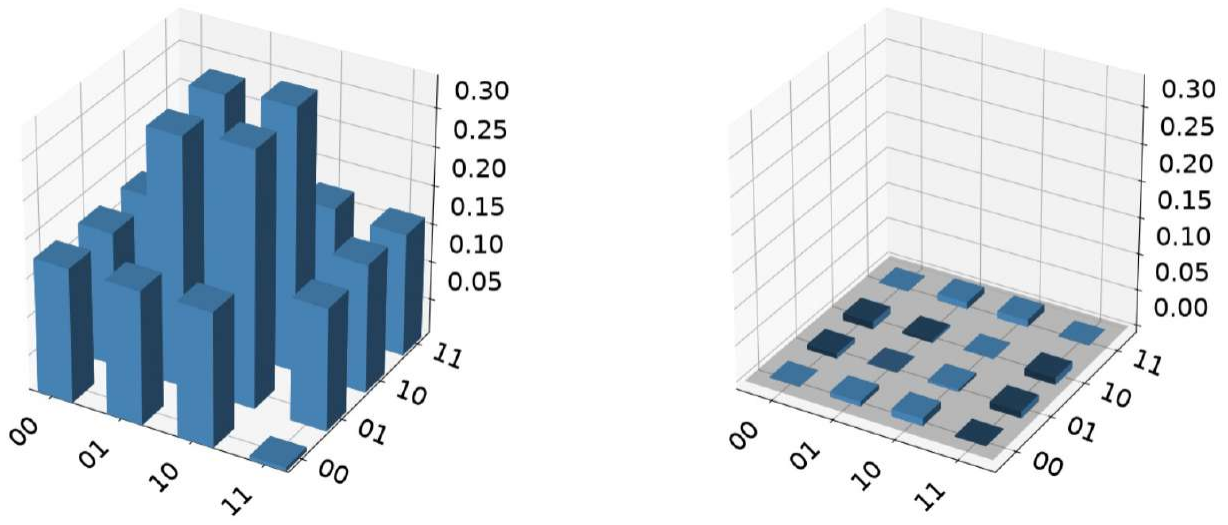}
    \caption{}
    \label{fig:a1mle2wwb}
\end{subfigure}
\hfill
\begin{subfigure}[t]{0.5\textwidth}
    \includegraphics[width=1\linewidth]{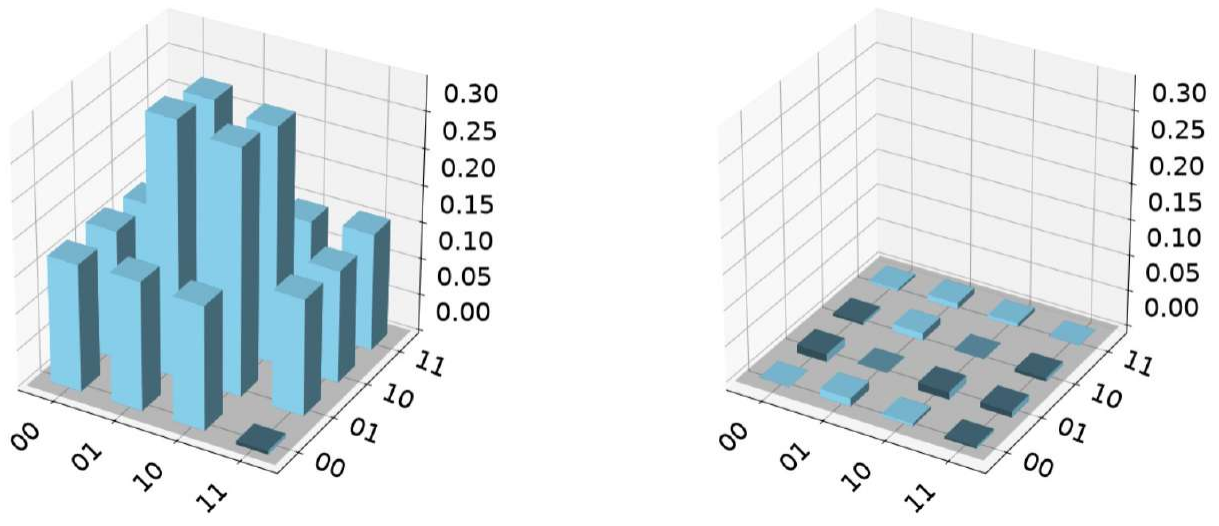}
    \caption{}
    \label{fig:a2mle2wwb}
\end{subfigure}
\caption{Real (left) and imaginary (right) parts of the elements of the experimentally reconstructed two-qubit reduced density matrices (a) $\rho_{AB}^{\mathrm{expt}}$ and (b) $\rho_{BC}^{\mathrm{expt}}$ of the three-qubit $\rm{W}\overline{\rm W}$ state. The density matrices were reconstructed by performing MLE on the two-qubit tomographic data collected on 10 September 2026 (Trial 2).} 
    \label{fig:WWb2MLE}
\end{figure}

\begin{figure}[H]
\begin{subfigure}[t]{0.5\textwidth}
    \includegraphics[width=1\linewidth]{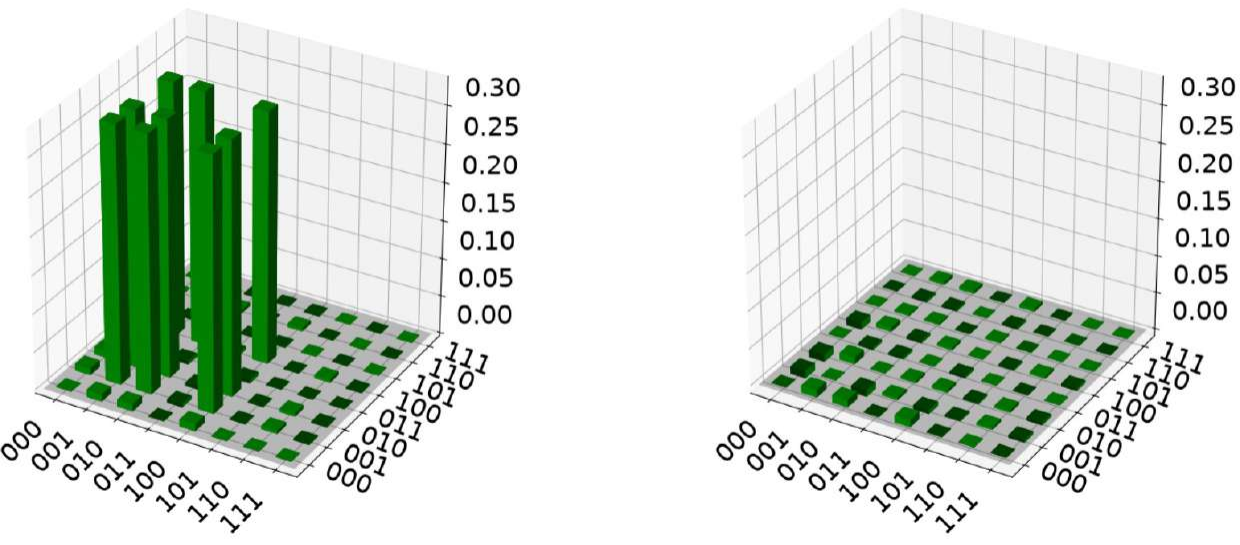}
    \caption{}
    \label{fig:barwli}
\end{subfigure}
\hfill
\begin{subfigure}[t]{0.5\textwidth}
    \includegraphics[width=1\linewidth]{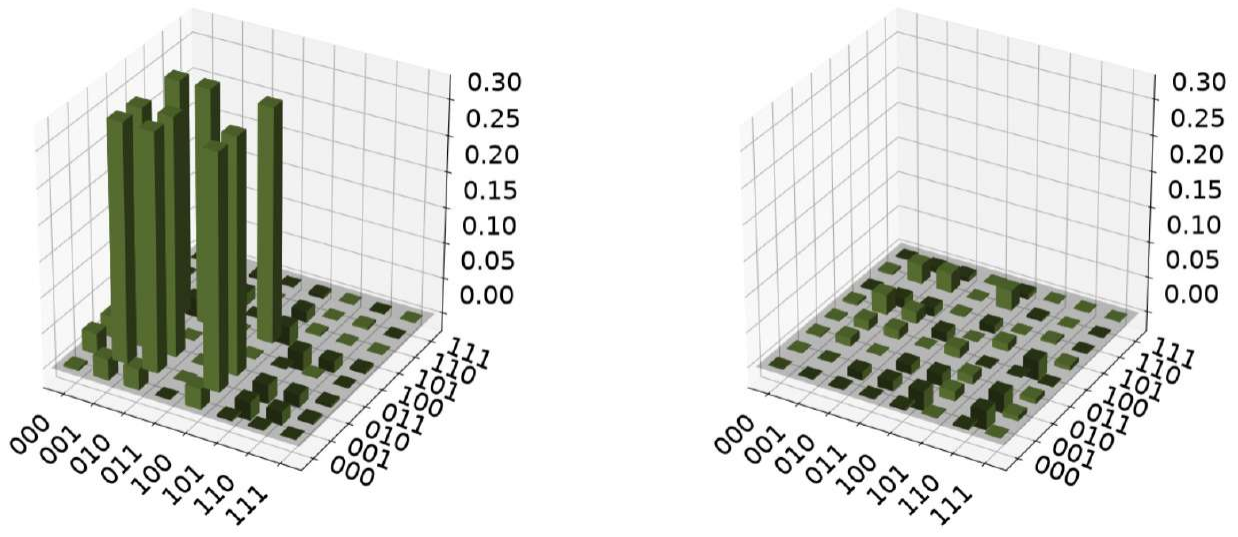}
    \caption{}
    \label{fig:barwmle}
\end{subfigure}
    \caption{Real (right) and imaginary (left) parts of the elements of the density matrix of the three qubit W-state reconstructed by the experimentally tomographed two-qubit subsystems  obtained by performing  (a)  LI   (b) MLE   on the two-qubit tomography data collected on 14 August 2026 (Trial 1). } 
    \label{fig:w3}
\end{figure}

\begin{figure}[H]
\begin{subfigure}[t]{0.5\textwidth}
    \includegraphics[width=1\linewidth]{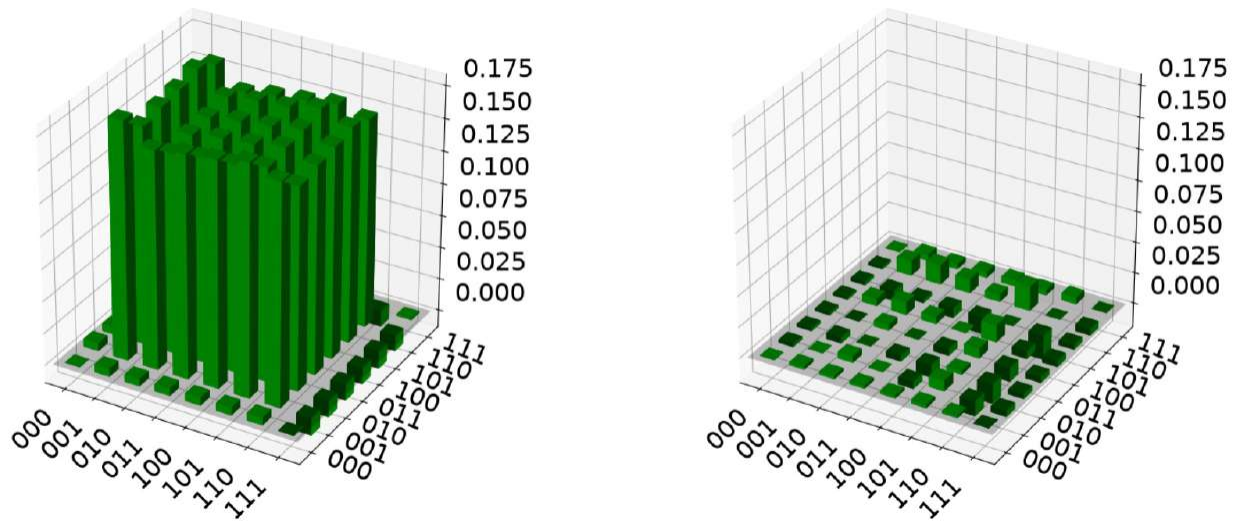}
    \caption{}
    \label{fig:a2wwbli}
\end{subfigure}
\hfill
\begin{subfigure}[t]{0.5\textwidth}
    \includegraphics[width=1\linewidth]{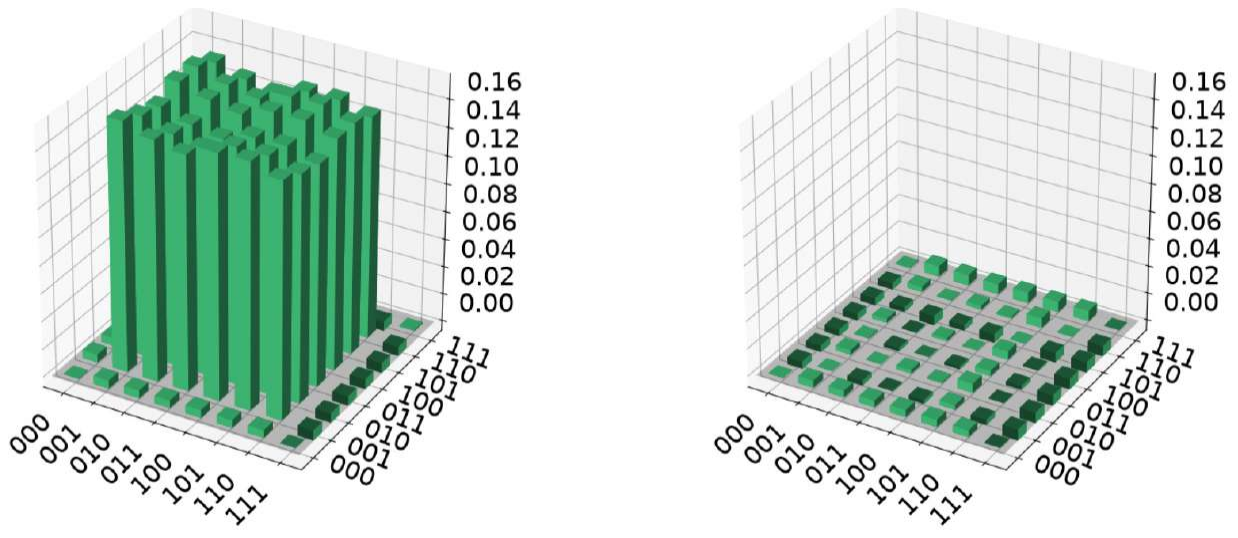}
    \caption{}
    \label{fig:a2wwbmle}
\end{subfigure}
    \caption{Real (right) and imaginary (left) parts of the elements of the density matrix of the three qubit $\rm{W}\overline{\rm W}$ state reconstructed by the experimentally tomographed two-qubit subsystems  obtained by performing  (a)  LI   (b) MLE   on the two-qubit tomography data collected on 10 September 2026 (Trial 2). } 
    \label{fig:wwb3}
\end{figure}

\begin{itemize}
\item We make use of two different approaches (i) linear Inversion (LI) (ii) maximum-likelihood estimation (MLE) to reconstruct the two-qubit reduced density matrices from the error-mitigated experimental data.
LI  provides a direct reconstruction from the measured expectation values; however, statistical and experimental errors can result in a reconstructed density matrix that is not, in general, positive semidefinite~\cite{james,kaznady,arvindqip,arvindpla}.  MLE, on the other hand, incorporates the physical constraints on the density matrix during reconstruction~\cite{mle}. Both approaches have been studied and experimentally compared in quantum state tomography~~\cite{james,kaznady,arvindqip,arvindpla}.  
\item To ensure that the density matrix obtained using LI is positive semidefinite, we employed the spectral correction procedure described in Ref.~\cite{kaznady}. Specifically, (i) all negative eigenvalues of the reconstructed density matrix were set to zero, (ii) the remaining non-negative eigenvalues were renormalized to satisfy the unit-trace condition, and (iii) the physical density matrix was reconstructed via spectral decomposition using the renormalized eigenvalues and their corresponding eigenvectors. In the MLE approach, we performed bootstrap resampling using 500 different random seeds and selected the reconstructed state with the highest fidelity. 
 \item Following the standard protocol \cite{diosi,tal} of determining the whole pure three-qubit state from two of its bipartite marginals, we reconstruct the pure states 
     $\left\vert W\right\rangle^{\rm expt}_{ABC}$ and
     $\left\vert W\overline{W}\right\rangle^{\rm expt}_{ABC}$ from the corresponding subsystem density matrices $\rho^{\rm expt}_{AB}$ and $\rho^{\rm expt}_{BC}$.    
\item 
The quantum fidelities~\cite{Nie:Chua} of the experimentally reconstructed two-qubit reduced density matrices $\rho_{AB}^{\rm expt}$ and $\rho_{BC}^{\rm expt}$ are evaluated with respect to the theoretical reduced states of the W and $\rm{W}\rm{\overline{W}}$  given in Eqs.~(\ref{rho2w}) and (\ref{rho2ww}) respectively, using the root-fidelity convention:
\begin{eqnarray}
\label{qf}
F(\rho_{AB}^{\rm expt})&=&\mbox{Tr}\,\sqrt{\left(\rho_{AB}^{\rm expt}\right)^{1/2}\,\rho_{\rm th}\,
\left(\rho_{AB}^{\rm expt}\right)^{1/2}}  \nonumber \\
F(\rho_{BC}^{\rm expt})&=&\mbox{Tr}\,\sqrt{\left(\rho_{BC}^{\rm expt}\right)^{1/2}\,\rho_{\rm th}\,
\left(\rho_{BC}^{\rm expt}\right)^{1/2}} 
\end{eqnarray}   
where $\rho_{\rm th}$ denotes the theoretical reduced state of the W or $\rm{W}\rm{\overline{W}}$  state, as appropriate.
The fidelities of the reconstructed three-qubit pure states are correspondingly given by
\begin{eqnarray}
\label{qfpure}
F\left(\left\vert W\right\rangle^{\rm expt}_{ABC}\right)&=&
\left\vert \left \langle W_{ABC}^{\rm expt}{\bigg\vert}  W_{ABC}\right\rangle \right\vert \nonumber \\
F\left(\left\vert W\overline{W}\right\rangle^{\rm expt}_{ABC}\right)&=&
\left\vert \left \langle W\overline{W}_{ABC}^{\rm expt}{\bigg\vert} W\overline{W}_{ABC}\right\rangle      \right\vert 
\end{eqnarray}     
The subsystem fidelities alongwith the  fidelities of the `whole' pure states reconstructed using them are tabulated in Tables~\ref{tab:fidelityW} and \ref{tab:fidelitywsup}.
\end{itemize}
\begin{table}[H]
		\centering
				\caption{Quantum Fidelities of two-qubit subsystems and the reconstructed
			three-qubit W-states}
		\label{tab:fidelityW}
		\renewcommand{\arraystretch}{1.25}
	\setlength{\tabcolsep}{8pt}
	\begin{tabular}{|c  | c  c  c | c  c  c|}
			\hline
			\multirow{2}{*}{\makecell{Trial\\No.}}
			&
			\multicolumn{3}{c|}{LI}
			&
			\multicolumn{3}{c|}{MLE}
			\\
			\cline{2-7}
			&
			$F(\rho^{\rm expt}_{AB})$
			&
			$F(\rho^{\rm expt}_{BC})$
			&
			$F\left(\left\vert W\right\rangle^{\rm expt}_{ABC}\right)$
			&
			$F(\rho^{\rm expt}_{AB})$
			&
			$F(\rho^{\rm expt}_{BC})$
			&
			$F\left(\left\vert W\right\rangle^{\rm expt}_{ABC}\right)$
			\\
			\hline
			01
			&
			0.9907
			&
			0.9877
			&
			0.9995
			&
			0.9954
			&
			0.9957
			&
			0.9948
			\\
			02
			&
			0.9905
			&
			0.9928
			&
			0.9983
			&
			0.9948
			&
			0.9945
			&
			0.9945
			\\
			\hline
			\end{tabular}
		\end{table}
	\begin{table}[H]
		\centering
			\caption{Quantum Fidelities of two-qubit subsystems and the reconstructed
			three-qubit $\rm{W}\overline{\rm W}$ states}
	\label{tab:fidelitywsup}
		\renewcommand{\arraystretch}{1.25}
	   \setlength{\tabcolsep}{8pt}
			\begin{tabular}{|c  | c  c  c | c  c  c|}
			\hline
			\multirow{2}{*}{\makecell{Trial\\No.}}
					& 
                    \multicolumn{3}{c|}{LI}
			&
			\multicolumn{3}{c|}{MLE}
			\\
			\cline{2-7}
			&
			$F(\rho^{\rm expt}_{AB})$
			&
			$F(\rho^{\rm expt}_{BC})$
			&
			$F\left(\left\vert W\overline{W}\right\rangle^{\rm expt}_{ABC}\right)$
			&
			$F(\rho^{\rm expt}_{AB})$
			&
			$F(\rho^{\rm expt}_{BC})$
			&
			$F\left(\left\vert W\overline{W}\right\rangle\right)^{\rm expt}_{ABC}$
			\\
			\hline
			01
			&
			0.9935
			&
			0.9924
			&
			0.9975
			&
			0.9965
			&
			0.9979
			&
			0.9962
			\\
			02
			&
			0.9977
			&
			0.9921
			&
			0.9981
			&
			0.9995
			&
			0.9994
			&
			0.9991
			\\
			\hline
			\end{tabular}
		\end{table}
Tables VI and VII show that both LI and MLE approaches yield high-fidelity reconstructions of the two-qubit reduced states and the corresponding three-qubit states. Comparative bar plots of the elements of experimentally reconstructed two-qubit density matrices of the W state, obtained using LI and MLE, are presented in Figs.~\ref{fig:W2LI} and \ref{fig:W2MLE}, respectively. The corresponding plots for the $\rm{W}\overline{\rm W}$ state are shown in Figs.~\ref{fig:WWb2LI} and \ref{fig:WWb2MLE}, respectively.   
Comparative bar plots of the three-qubit density matrices of the W-state reconstructed from its experimentally tomographed subsystems reconstructed using LI and MLE are presented in Fig. \ref{fig:w3}. Corresponding plots for the three-qubit $\rm{W}\overline{\rm W}$ state are shown in Fig. \ref{fig:wwb3}. 
For the W state, the three-qubit states reconstructed from the two-qubit marginals using LI exhibit higher fidelities than those reconstructed using MLE in both trials. For the $\rm{W}\overline{\rm W}$ state, however, the relative performance of the two reconstruction methods varies between the trials. Overall, the results presented in Tables VI and VII demonstrate that the three-qubit pure states can be successfully reconstructed from their two-qubit reduced density matrices, with some variation in fidelity across trials and reconstruction methods.  
\section{Proof-of-Principle Analysis} 
Starting from the experimentally reconstructed three-qubit states $\vert W\rangle_{ABC}^{\mathrm{expt}}$ and $\vert W\overline{W}\rangle_{ABC}^{\mathrm{expt}}$, we characterize their associated steering ellipsoids and investigate the geometric and entanglement properties they reveal.

The two-qubit reduced density matrices obtained from the reconstructed three-qubit pure states are given by
\begin{eqnarray}
\label{Rw}
\rho_{ij}^{W_{\rm expt}}
&=&\operatorname{Tr}_{k}\left[
\lvert W\rangle_{ABC}^{\mathrm{expt}}
\langle W\rvert_{ABC}^{\mathrm{expt}}
\right],\\   
\label{Rww}
\rho_{ij}^{W\overline W_{\rm expt}} 
&=&\operatorname{Tr}_{k}\left[
\lvert W\overline W\rangle_{ABC}^{\mathrm{expt}}
\langle W\overline W\rvert_{ABC}^{\mathrm{expt}}
\right],
\end{eqnarray}
where $i,j,k={A,B,C}$  are mutually distinct. From these reduced states, the correlation matrices $T_{ij}^{\mathrm{expt}}$ (see Eq.~(\ref{T})) and the local Bloch vectors of the constituent qubits (see Eq.~(\ref{bloch})) are evaluated. These quantities are then used to construct the real symmetric matrices $Q_{ij}^{\mathrm{expt}}$ using Eqs.~(\ref{QA}) and (\ref{QB}). The eigenvalues and normalized eigenvectors of these matrices determine the semiaxis lengths $\mathbf{s}^{\mathrm{expt}}$ and the orientation matrices $R_{ij}^{\mathrm{expt}}$ of the corresponding steering ellipsoids. Their centers are obtained using Eqs.~(\ref{cA}) and (\ref{cB}). The resulting experimental steering ellipsoids, shown in Figs.~13--20, exhibit good agreement with their theoretical counterparts shown in Figs.~\ref{QSEWTh}, \ref{QSEWWbTh}.  
\begin{figure}[htbp]
\begin{subfigure}[t]{0.3\textwidth}
        \includegraphics[width=0.85\linewidth]{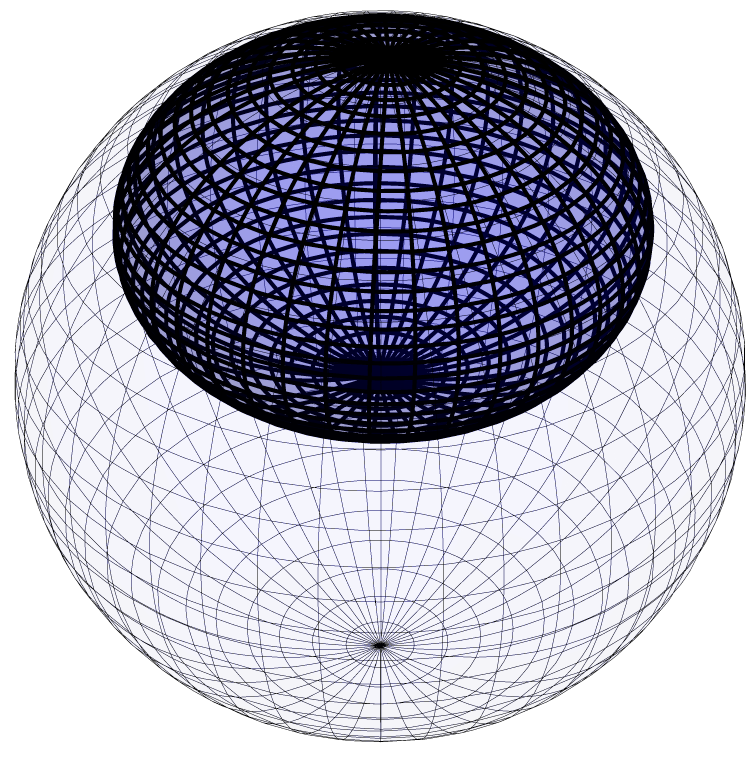}
       {\small
        \[
        \begin{gathered}
        \mathbf{s}_A=(0.711,\,0.694,\,0.493)\\
        \mathbf{c}_A=(0.012,\,-0.002,\,0.506)\\
        V_A=0.243
        \end{gathered}
        \]
        }
        \caption{}
        \label{fig:W_T1_LI_A}
    \end{subfigure}
    \hfill
    \begin{subfigure}[t]{0.3\textwidth}
        \centering
        \includegraphics[width=0.85\linewidth]{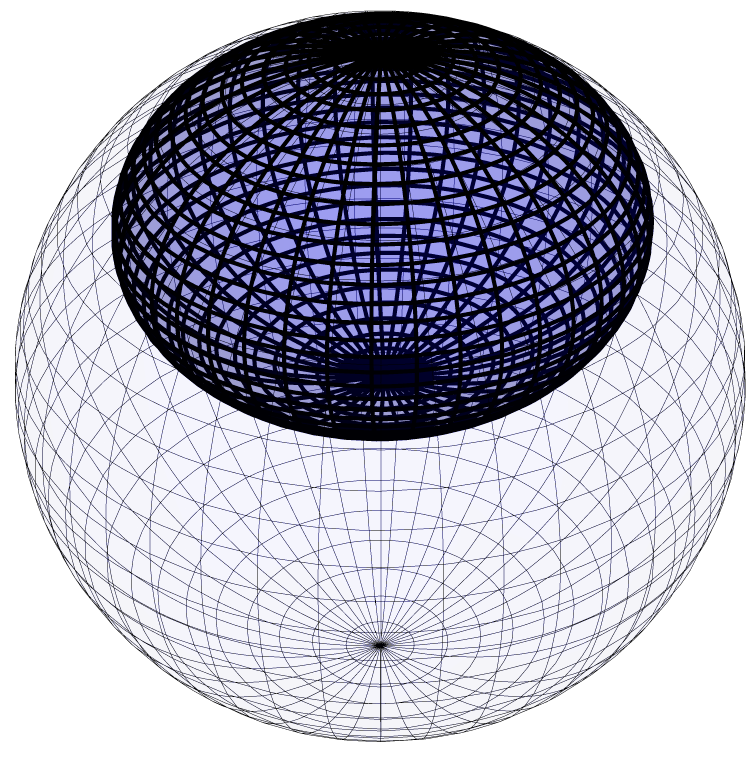}
        {\small
        \[
        \begin{gathered}
        \mathbf{s}_B=(0.714,\,0.697,\,0.498)\\
        \mathbf{c}_B=(0.001,\,0.012,\,0.502)\\
        V_B=0.248
        \end{gathered}
        \]
        }
        \caption{}
        \label{fig:W_T1_LI_B}
    \end{subfigure}
    \hfill
    \begin{subfigure}[t]{0.3\textwidth}
        \centering
        \includegraphics[width=0.85\linewidth]{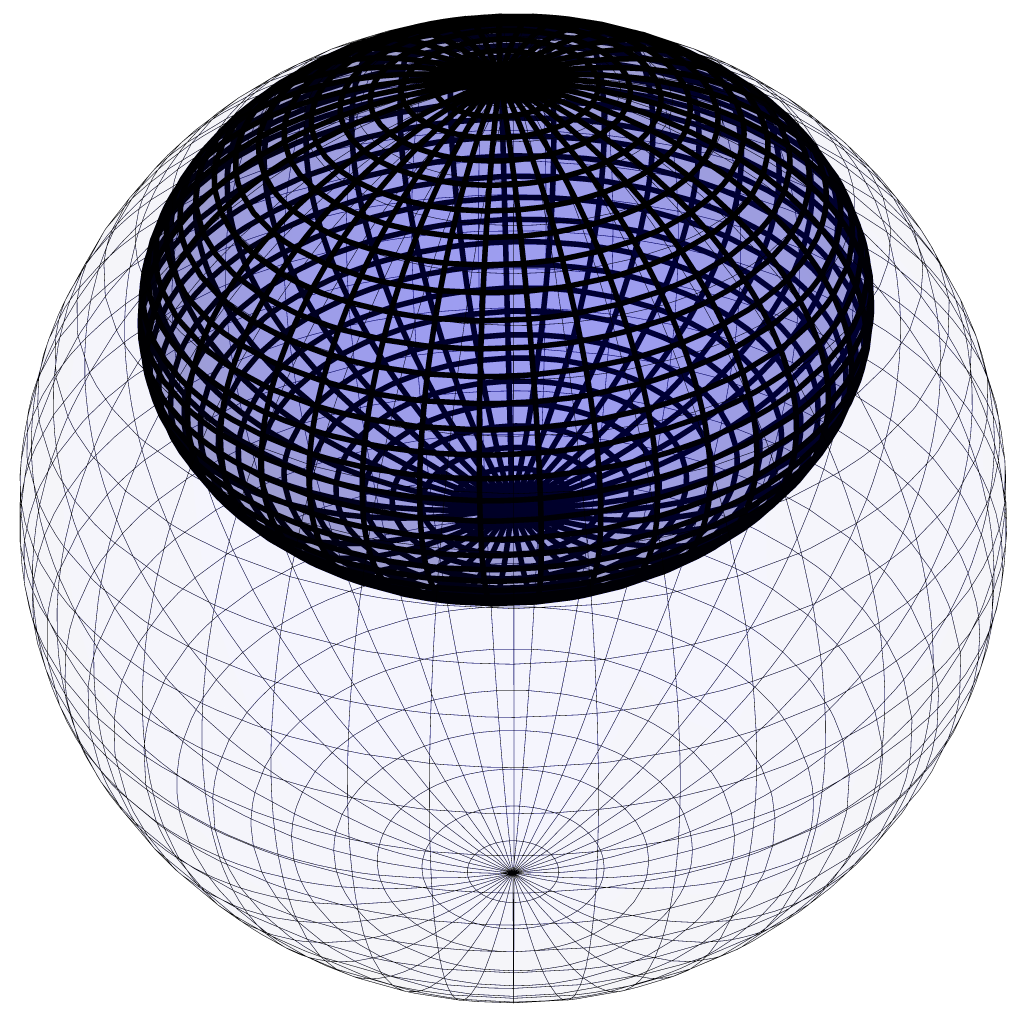}
        {\small
        \[
        \begin{gathered}
        \mathbf{s}_C=(0.716,\,0.7,\,0.501)\\ 
        \mathbf{c}_C=(-0.013,\,-0.003,\,0.498) \\
				V_C=0.251 
        \end{gathered}
        \]
        }
        \caption{ 
       }
        \label{fig:W_T1_LI_C}
    \end{subfigure}
\caption{QSEs $\mathcal{E}_A$, $\mathcal{E}_B$, and $\mathcal{E}_C$ of the two-qubit reduced states of the reconstructed three-qubit W-state obtained for Trial 1 (14 August 2026) using linear inversion. The reconstructed-state fidelity is $F_{\mathrm{1,\,LI}}^{|W\rangle}=0.9995$. Semiaxis lengths, center coordinates, and volumes are given below the respective ellipsoids.}
    \label{fig:W_T1_LI_QSE}
\end{figure}
\begin{figure}[htbp]
		\begin{subfigure}[t]{0.3\textwidth}
			\includegraphics[width=0.85\linewidth]{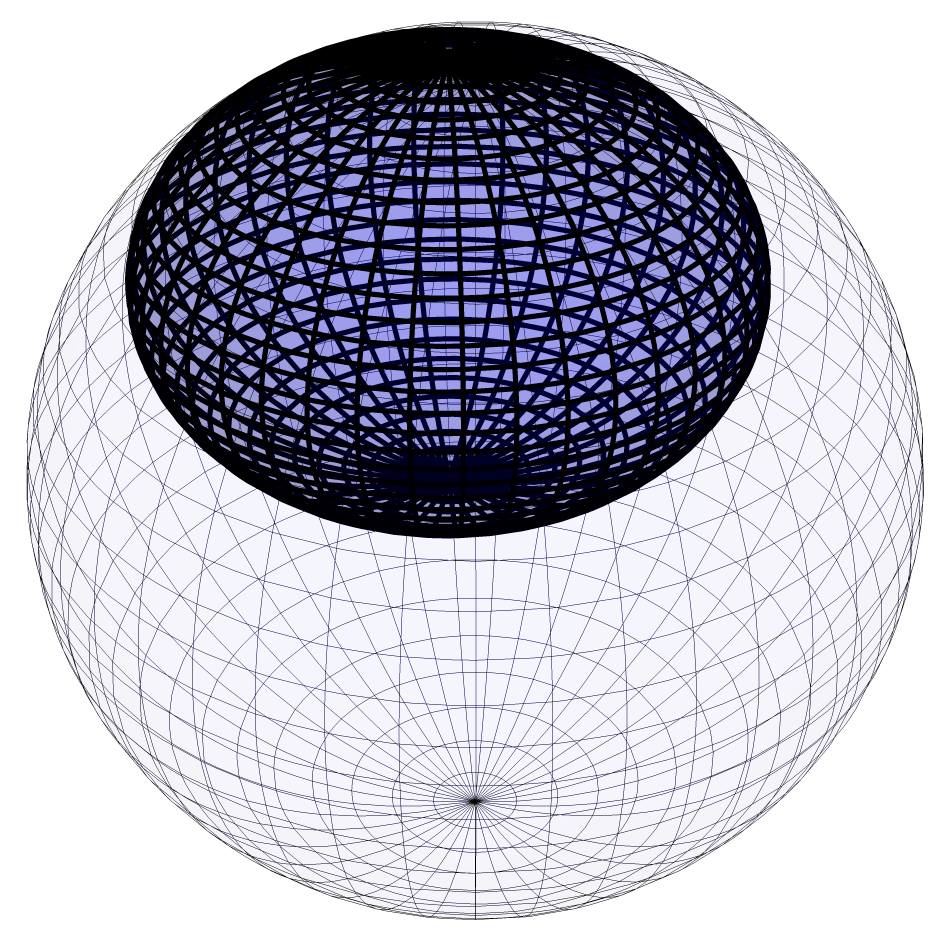}
            {\small
		\[
		\begin{gathered}
			\mathbf{s}_A=(0.719,\,0.689,\,0.496)\\
			\mathbf{c}_A=(-0.064,\,-0.001,\,0.499)\\
			V_A=0.246
		\end{gathered}
		\]
        }
		\caption{}
		\label{fig:W_T1_MLE_A}
	\end{subfigure}
	\hfill
	\begin{subfigure}[t]{0.3\textwidth}
		\centering
		\includegraphics[width=0.85\linewidth]{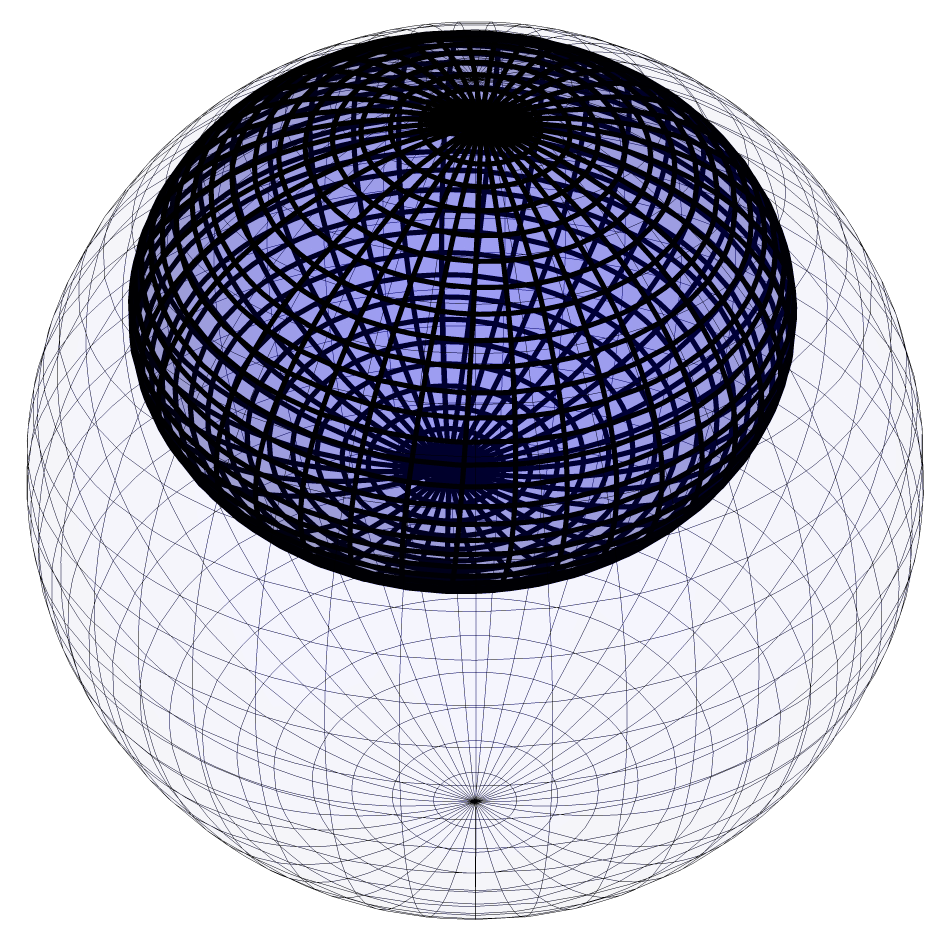}
		{\small
        \[
		\begin{gathered}
			\mathbf{s}_B=(0.717,\,0.688,\,0.494)\\
			\mathbf{c}_B=(0.018,\,-0.081,\,0.498)\\
			V_B=0.244
		\end{gathered}
		\]
        }
		\caption{}
		\label{fig:W_T1_MLE_B}
	\end{subfigure}
	\hfill
	\begin{subfigure}[t]{0.3\textwidth}
		\centering
		\includegraphics[width=0.85\linewidth]{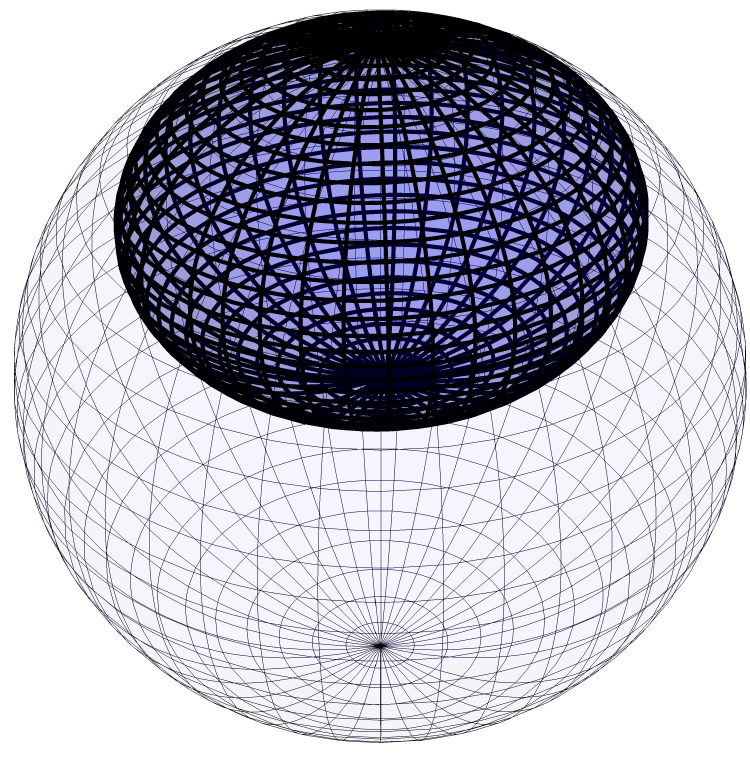}
        {\small
		\[
		\begin{gathered}
			\mathbf{s}_C=(0.707,\,0.694,\,0.503)\\ 
			\mathbf{c}_C=(-0.016,\,0.039,\,0.494) \\
			V_C=0.253 
		\end{gathered}
		\]
        }
		\caption{ 
		}
		\label{fig:W_T1_MLE_C}
	\end{subfigure}
	\caption{QSEs $\mathcal{E}_A$, $\mathcal{E}_B$, and $\mathcal{E}_C$ of the two-qubit reduced states of the reconstructed three-qubit (W) state for Trial 1 (14 August 2026), obtained by MLE with $500$ bootstrap resamples. The reconstructed-state fidelity is $F_{\mathrm{1,\,MLE}}^{|W\rangle}=0.9948$. Semiaxis lengths, center coordinates, and volumes are given below the respective ellipsoids.}
	\label{fig:W_T1_MLE_QSE}
\end{figure} 
\begin{figure}[htbp]
    \begin{subfigure}[t]{0.3\textwidth}
         \includegraphics[width=0.85\linewidth]{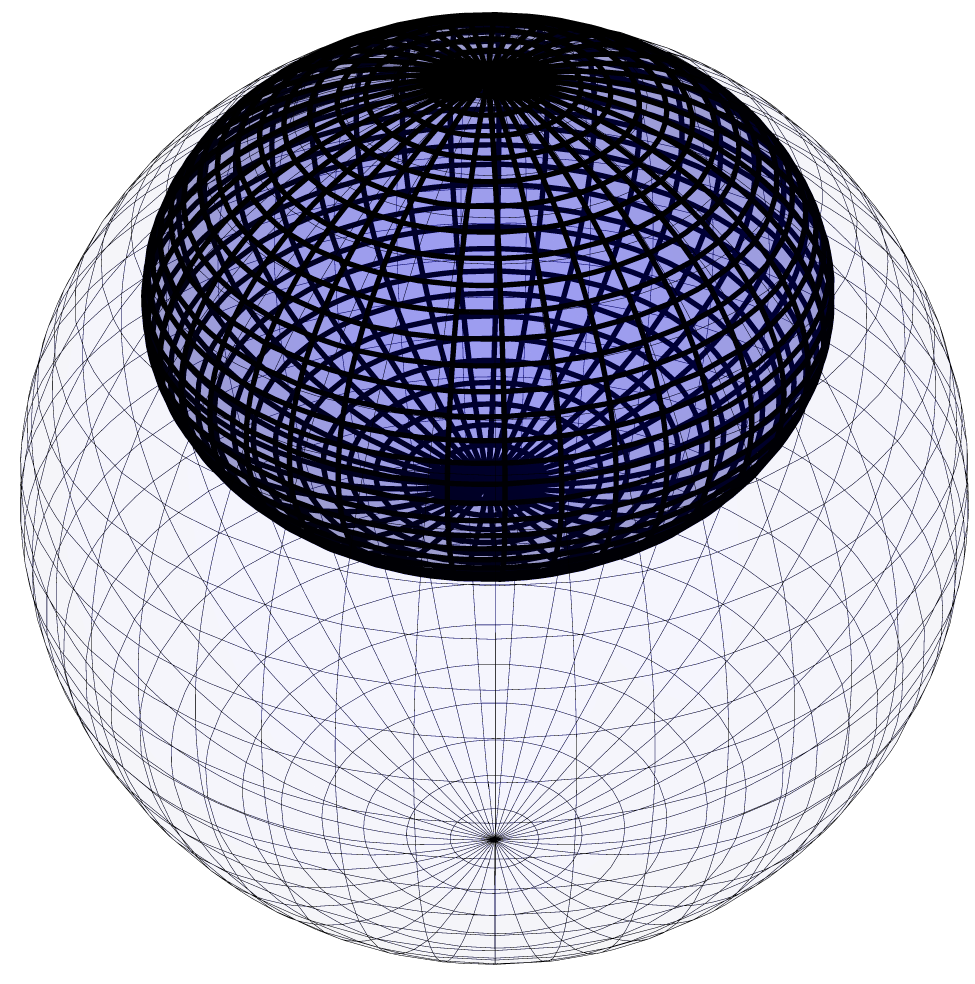}
         {\small
        \[
        \begin{gathered}
        \mathbf{s}_A=(0.71,\,0.697,\,0.495)\\
        \mathbf{c}_A=(-0.012,\,-0.003,\,0.504)\\
        V_A=0.245
        \end{gathered}
        \]
        }
        \caption{}
        \label{fig:W_T3_LI_A}
    \end{subfigure}
    \hfill
    \begin{subfigure}[t]{0.3\textwidth}
        \centering
        \includegraphics[width=0.85\linewidth]{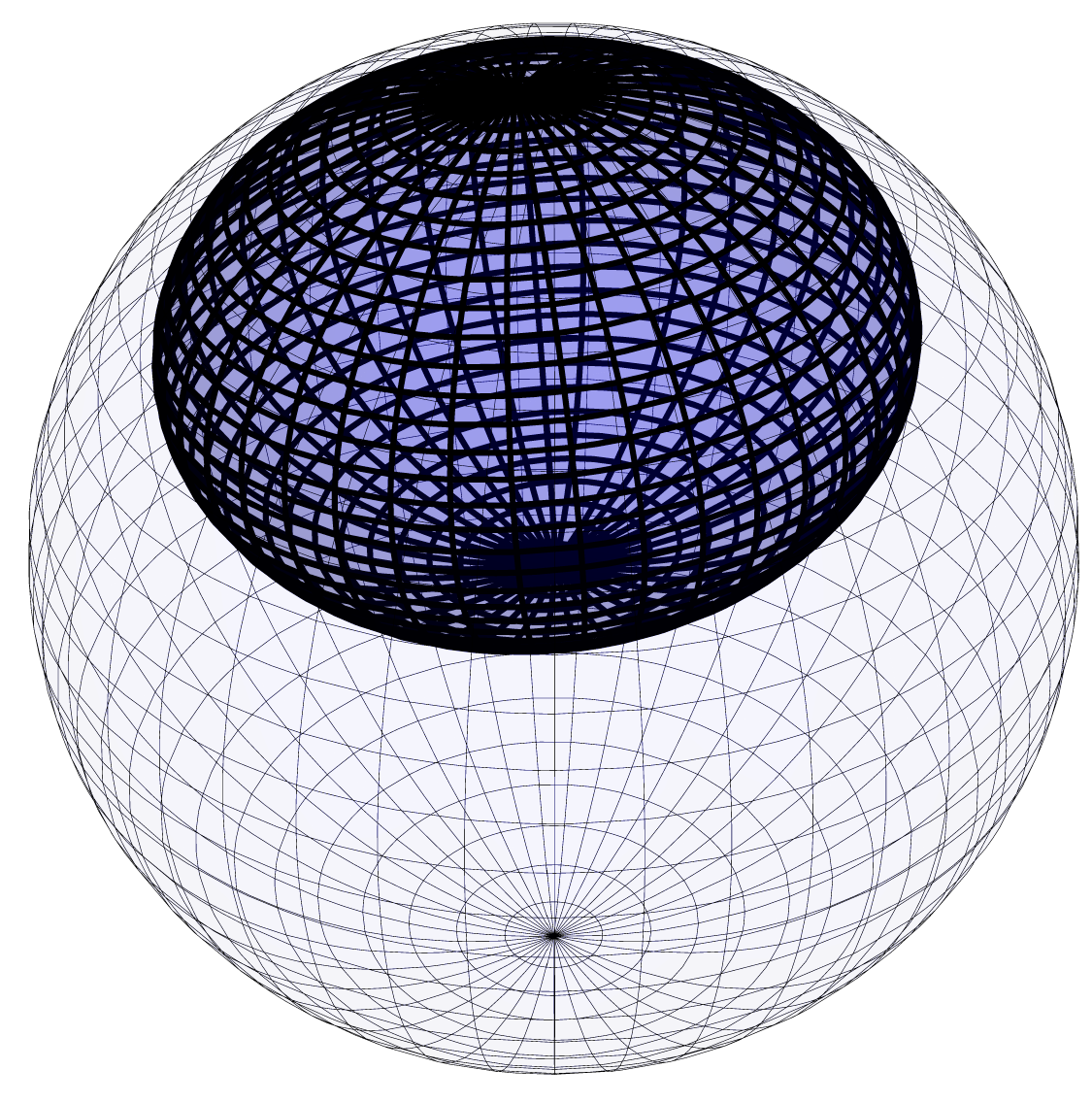}
        {\small
        \[
        \begin{gathered}
        \mathbf{s}_B=(0.71,\,0.698,\,0.496)\\
        \mathbf{c}_B=(-0.014,\,-0.04,\,0.501)\\
        V_B=0.246
        \end{gathered}
        \]
        }
        \caption{}
        \label{fig:W_T3_LI_B}
    \end{subfigure}
    \hfill
    \begin{subfigure}[t]{0.3\textwidth}
        \centering
        \includegraphics[width=0.85\linewidth]{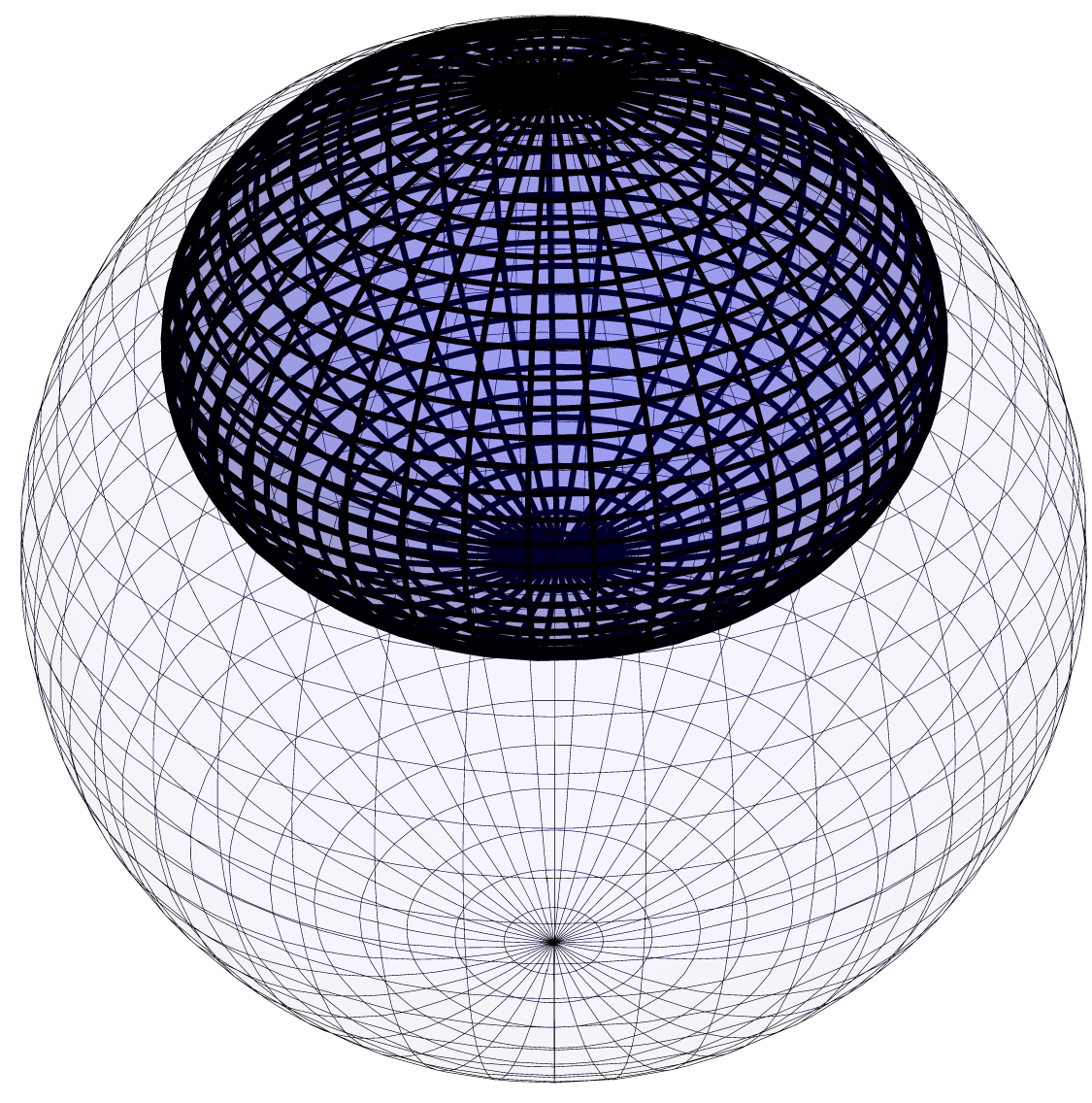}
         {\small
         \[
        \begin{gathered}
        \mathbf{s}_C=(0.716,\,0.703,\,0.504)\\ 
        \mathbf{c}_C=(0.004,\,-0.004,\,0.495) \\
				V_C=0.254 
        \end{gathered}
        \]
        }
        \caption{ 
       }
        \label{fig:W_T3_LI_C}
    \end{subfigure}
\caption{QSEs $\mathcal{E}_A$, $\mathcal{E}_B$, and $\mathcal{E}_C$ of the two-qubit reduced states of the reconstructed three-qubit W-state for Trial 2 (12 September 2026), obtained by linear inversion. The reconstructed-state fidelity is $F_{\mathrm{2,\,LI}}^{|W\rangle}=0.9983$. Semiaxis lengths, center coordinates, and volumes are given below the respective ellipsoids.}
    \label{fig:W_T3_LI_QSE}
\end{figure}
\begin{figure}[H]
		\begin{subfigure}[t]{0.3\textwidth}
			\includegraphics[width=0.85\linewidth]{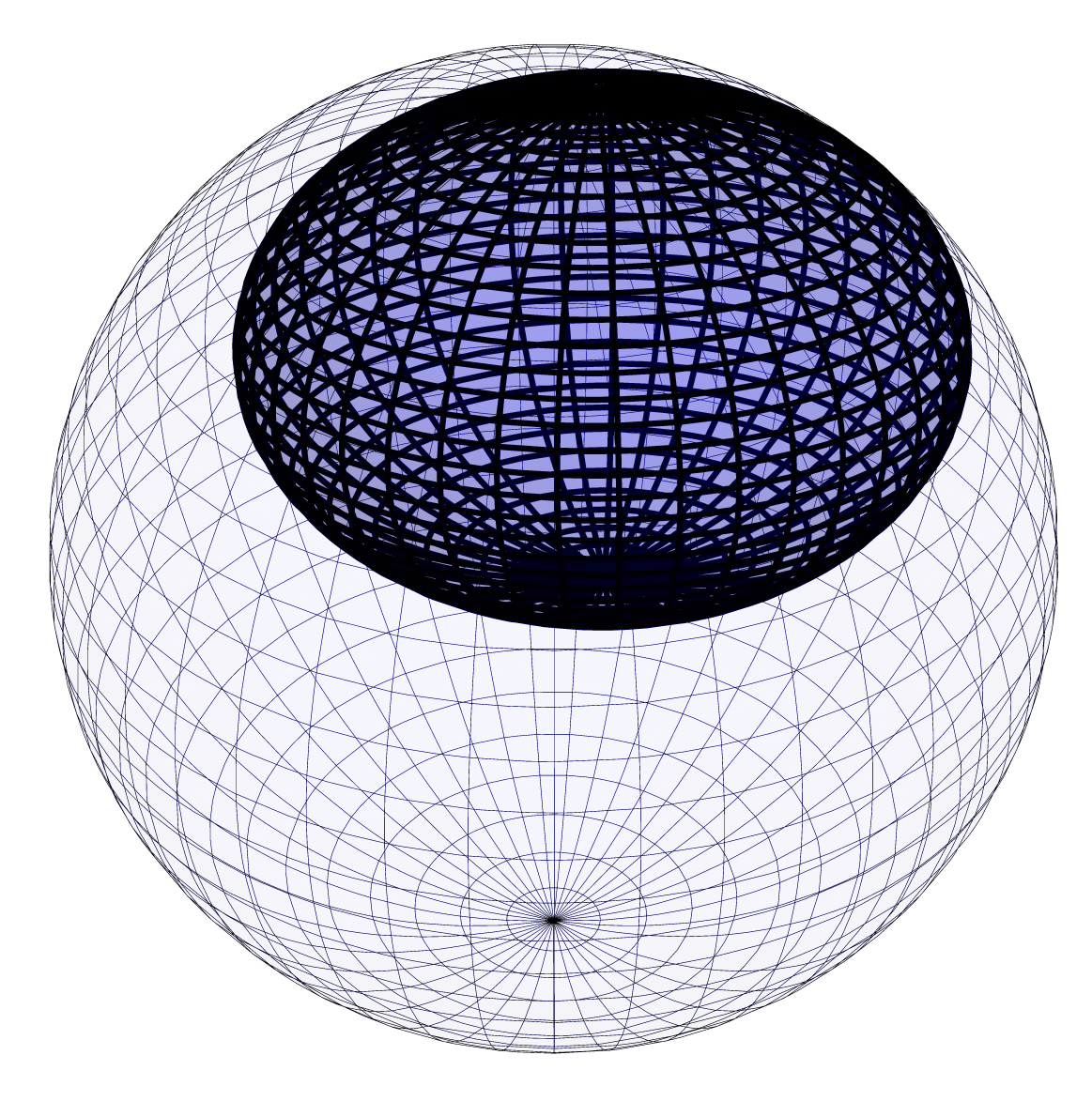}
            {\small
\[
		\begin{gathered}
			\mathbf{s}_A=(0.706,\,0.697,\,0.492)\\
			\mathbf{c}_A=(0.088,\,0.028,\,0.499)\\
			V_A=0.242
		\end{gathered}
		\]
        }
		\caption{}
		\label{fig:W_T3_MLE_A}
	\end{subfigure}
	\hfill
	\begin{subfigure}[t]{0.3\textwidth}
		\centering
		\includegraphics[width=0.85\linewidth]{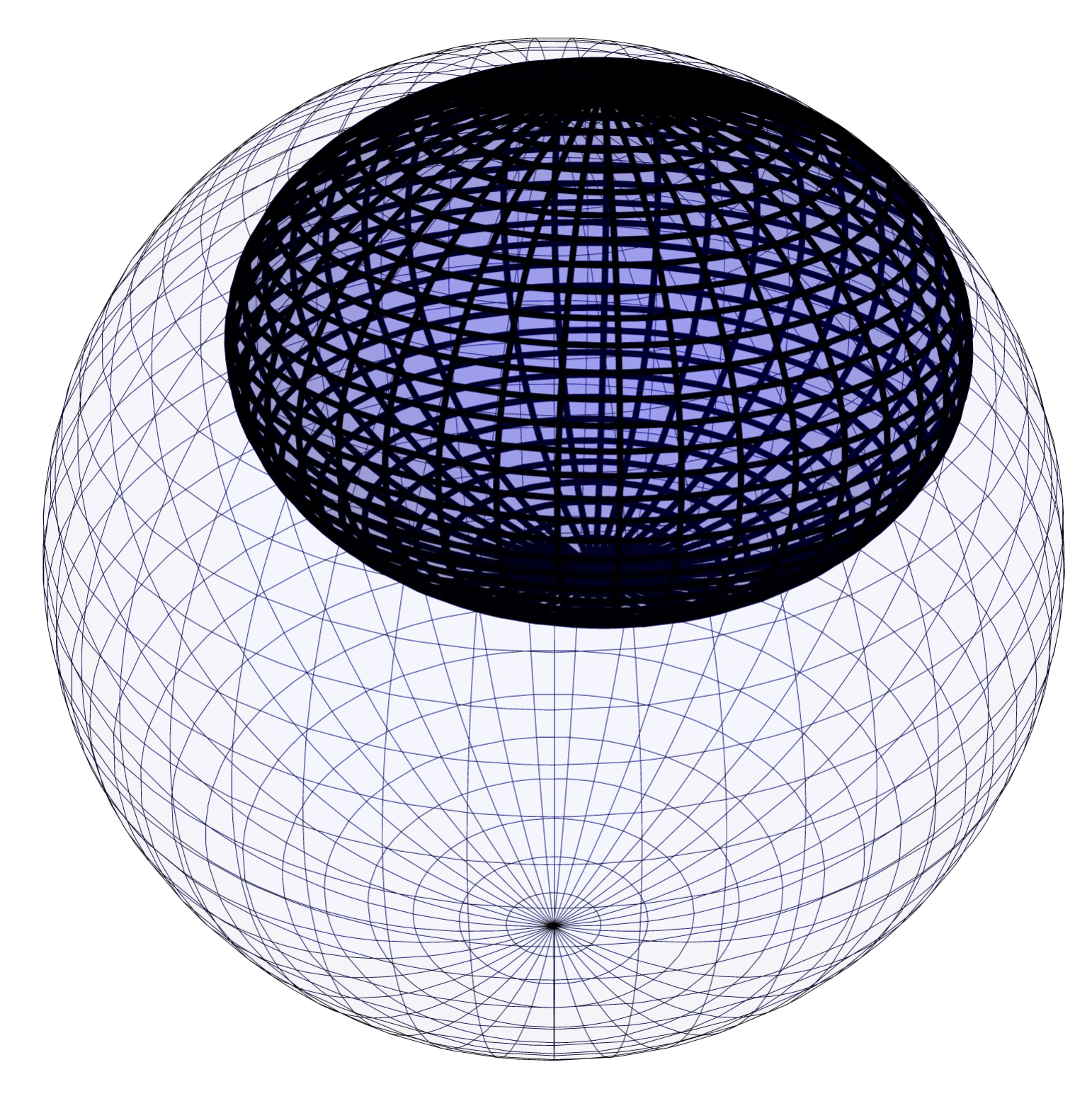}
        {\small
				\[
		\begin{gathered}
			\mathbf{s}_B=(0.706,\,0.697,\,0.492)\\
			\mathbf{c}_B=(0.076,\,0.036,\,0.5)\\
			V_B=0.242
		\end{gathered}
		\]
        }
		\caption{}
		\label{fig:W_T3_MLE_B}
	\end{subfigure}
	\hfill
	\begin{subfigure}[t]{0.3\textwidth}
		\centering
		\includegraphics[width=0.85\linewidth]{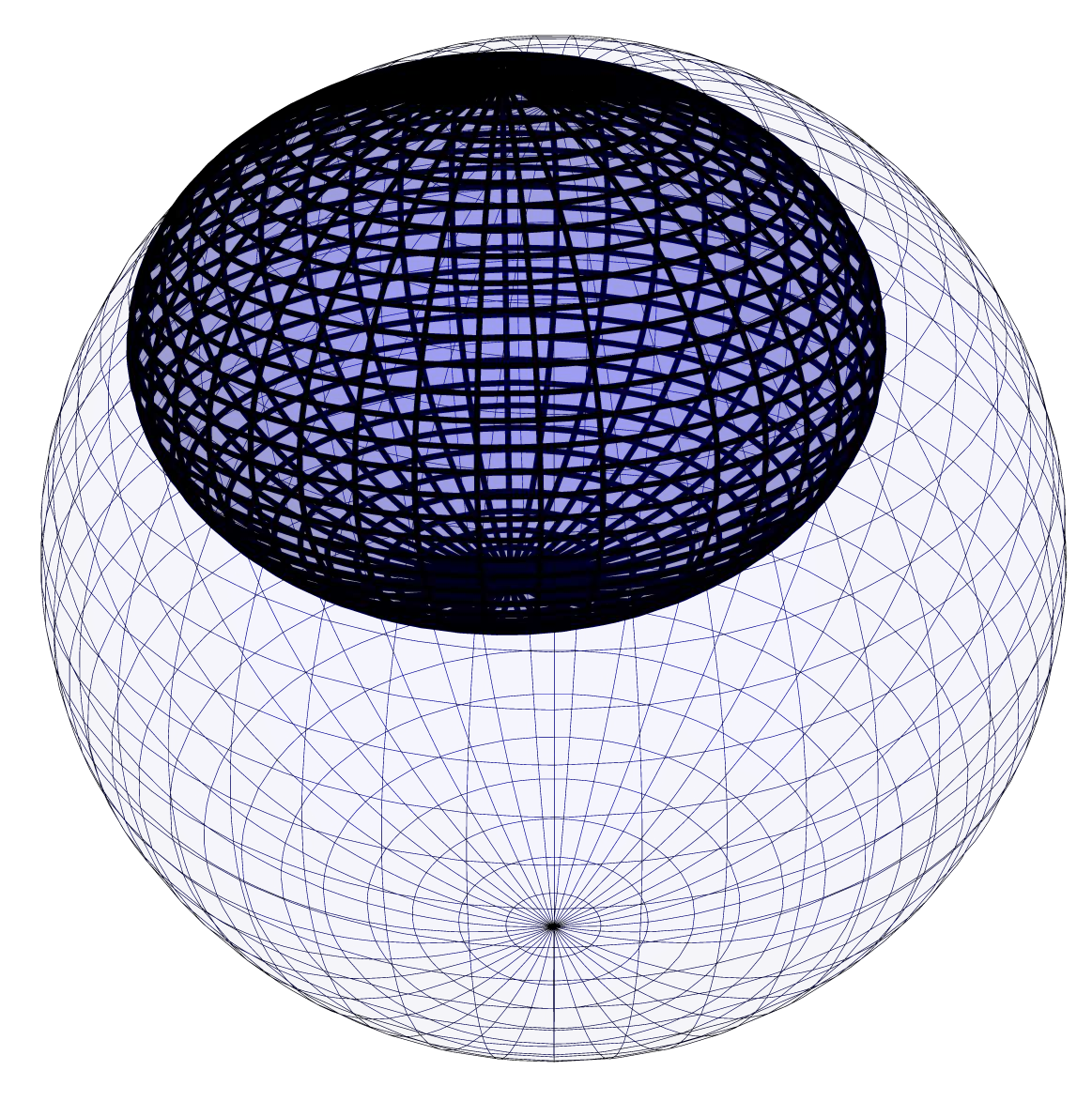}
        {\small
		\[
		\begin{gathered}
			\mathbf{s}_C=(0.716,\,0.708,\,0.507)\\ 
			\mathbf{c}_C=(-0.084,\,-0.03,\,0.484) \\
			V_C=0.257 
		\end{gathered}
		\]
        }
		\caption{ 
		}
		\label{fig:W_T3_MLE_C}
	\end{subfigure}
	\caption{QSEs $\mathcal{E}_A$, $\mathcal{E}_B$, and $\mathcal{E}_C$ of the two-qubit reduced states of the reconstructed three-qubit W-state for Trial 2 (12 September 2026), obtained using MLE with $500$ bootstrap resamples. The reconstructed-state fidelity is $F_{\mathrm{2,\,MLE}}^{|W\rangle}=0.9945$. Semiaxis lengths, center coordinates, and volumes are given below the respective ellipsoids.}
	\label{fig:W_T3_MLE_QSE}
\end{figure}
\begin{figure}[H]
		\begin{subfigure}[t]{0.3\textwidth}
				\includegraphics[width=0.85\linewidth]{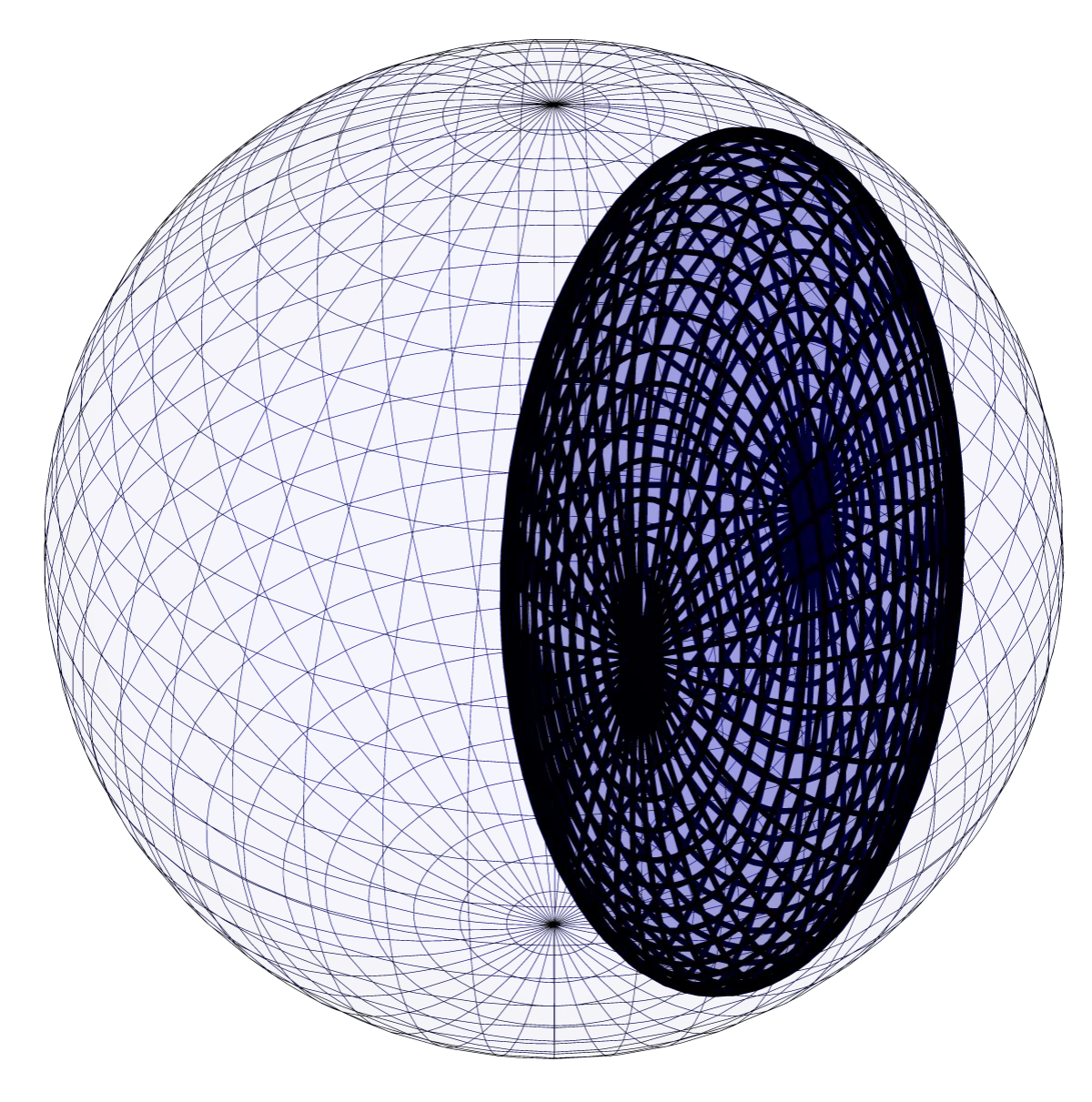}
       {\small
       \[
		\begin{gathered}
			\mathbf{s}_A=(0.891,\,0.444,\,0.396)\\
			\mathbf{c}_A=(0.397,\,-0.025,\,0.082)\\
			V_A=0.157
		\end{gathered}
		\]
        }
		\caption{}
		\label{fig:WWb_T1_LI_A}
	\end{subfigure}
	\hfill
	\begin{subfigure}[t]{0.3\textwidth}
		\centering
		\includegraphics[width=0.85\linewidth]{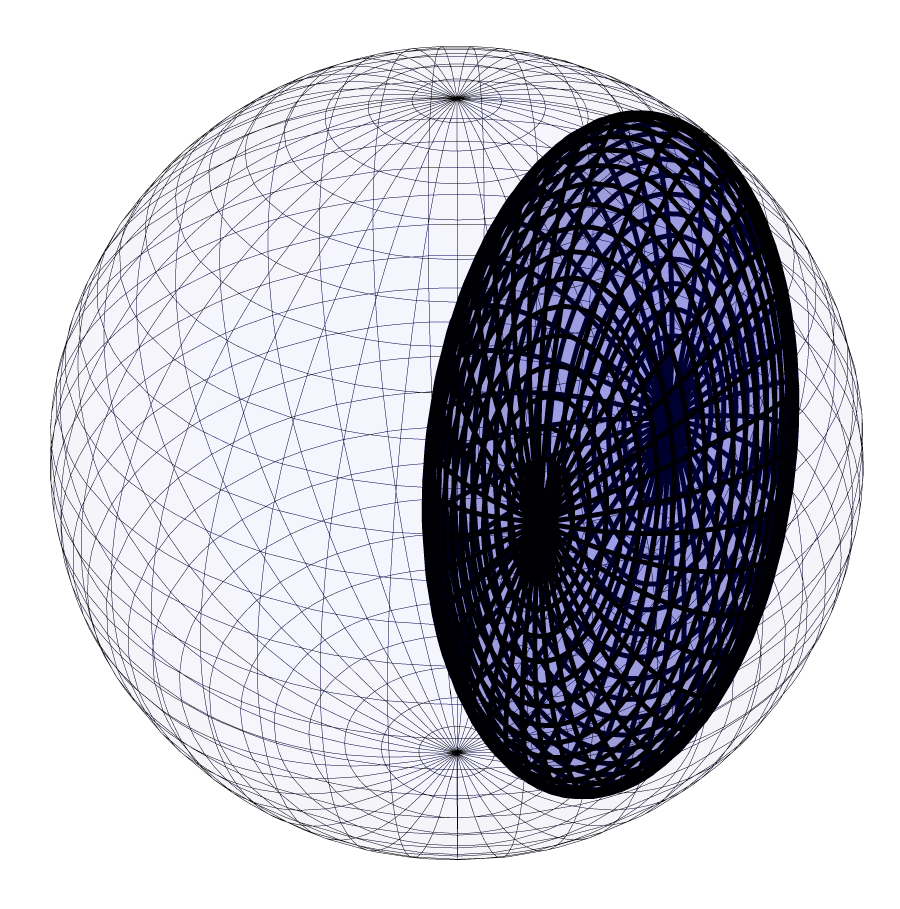}
		{\small
                \[
		\begin{gathered}
			\mathbf{s}_B=(0.878,\,0.444,\,0.390)\\
			\mathbf{c}_B=(0.415,\,-0.006,\,0.105)\\
			V_B=0.152
		\end{gathered}
		\]
        }
		\caption{}
		\label{fig:WWb_T1_LI_B}
	\end{subfigure}
	\hfill
	\begin{subfigure}[t]{0.3\textwidth}
		\centering
		\includegraphics[width=0.85\linewidth]{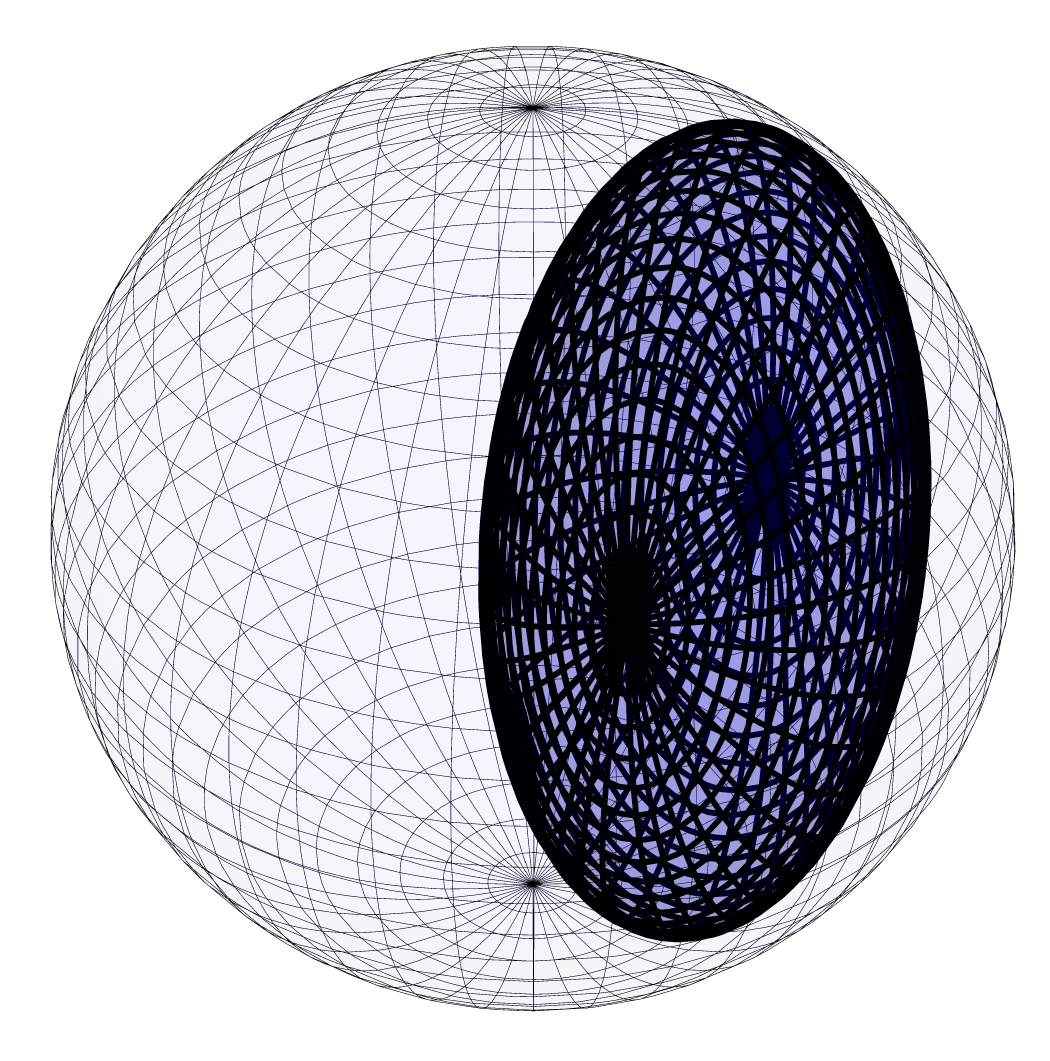}
		{\small
        \[
		\begin{gathered}
			\mathbf{s}_C=(0.895,\,0.453,\,0.406)\\ 
			\mathbf{c}_C=(0.387,\,0.006,\,0.083) \\
			V_C=0.165
		\end{gathered}
		\]
        }
		\caption{ 
		}
		\label{fig:WWb_T1_LI_C}
	\end{subfigure}
	\caption{QSEs $\mathcal{E}_A$, $\mathcal{E}_B$, and $\mathcal{E}_C$ of the two-qubit reduced states of the reconstructed three-qubit $\rm{W}\overline{\rm W}$ state for Trial 1 (12 August 2026), obtained using linear inversion. The reconstructed-state fidelity is $F_{\mathrm{1,\,LI}}^{|W\bar W\rangle}=0.9975$. Semiaxis lengths, center coordinates, and volumes are given below the respective ellipsoids.}
	\label{fig:WWb_T1_LI_QSE}
\end{figure}
\begin{figure}[H]
		\begin{subfigure}[t]{0.3\textwidth}
			\includegraphics[width=0.85\linewidth]{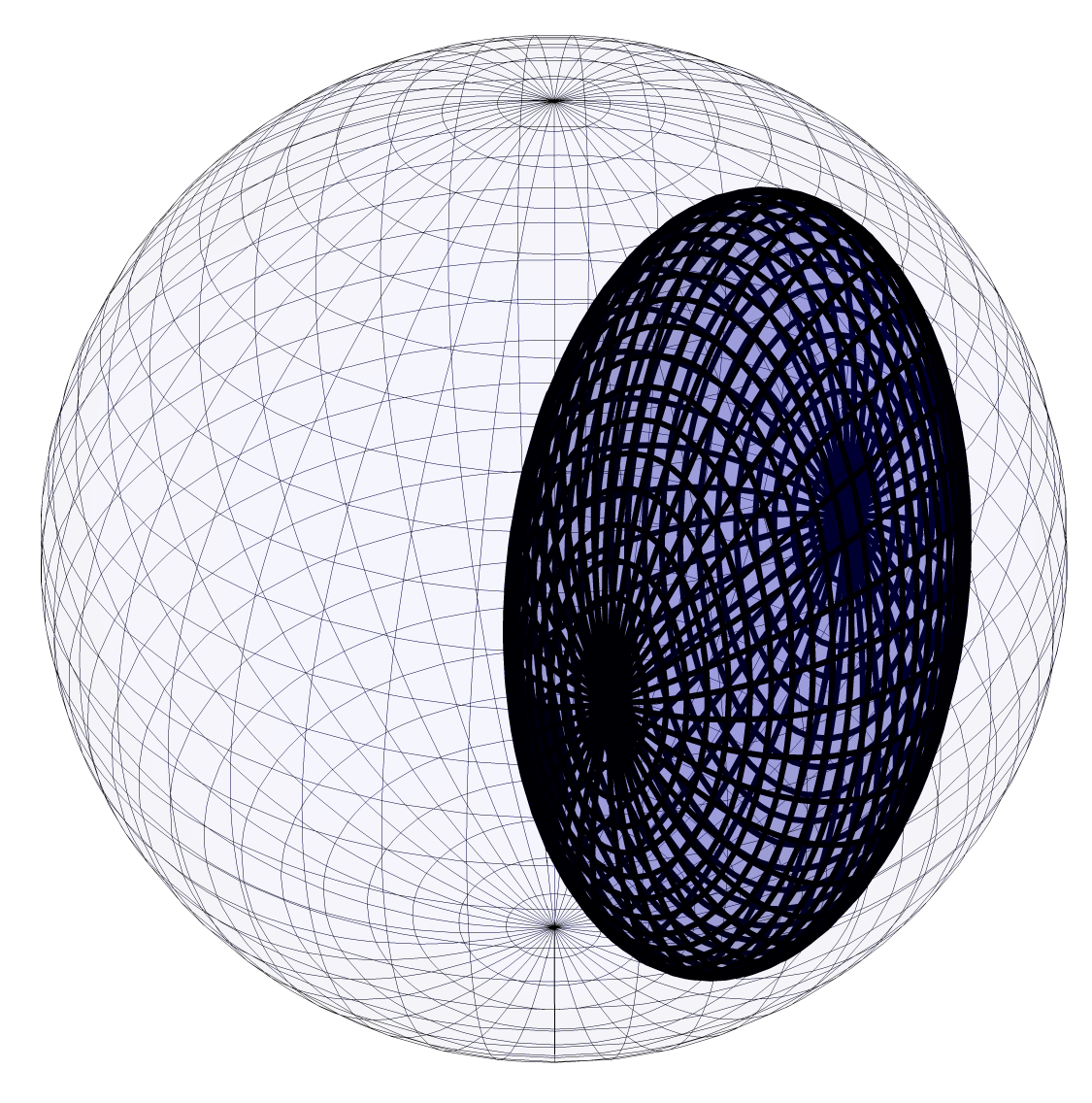}
		{\small
        \[
		\begin{gathered}
			\mathbf{s}_A=(0.89,\,0.448,\,0.399)\\
			\mathbf{c}_A=(0.4,\,-0.02,\,0.017)\\
			V_A=0.159
		\end{gathered}
		\]
        }
		\caption{}
		\label{fig:WWb_T1_MLE_A}
	\end{subfigure}
	\hfill
	\begin{subfigure}[t]{0.3\textwidth}
		\centering
		\includegraphics[width=0.85\linewidth]{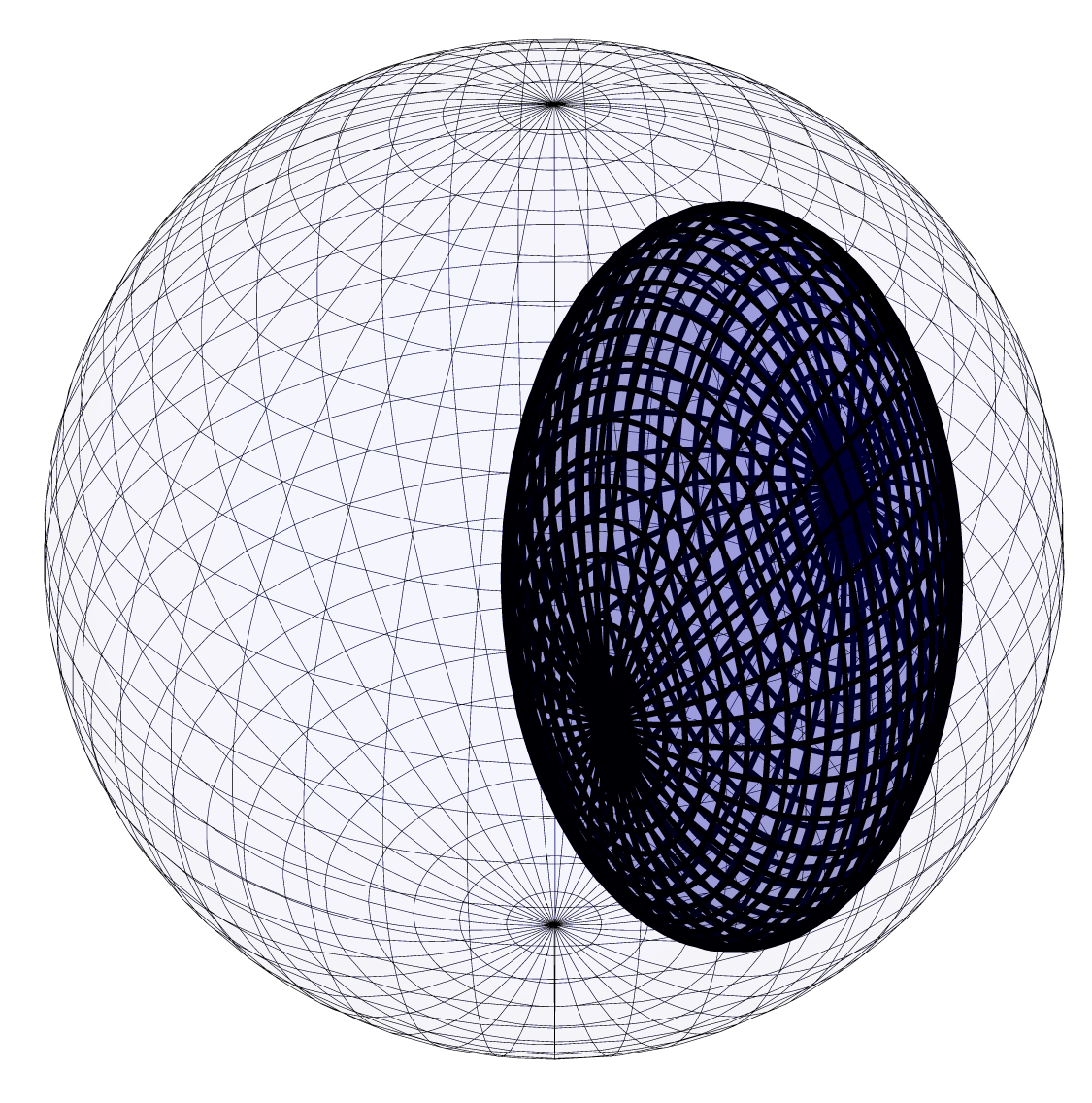}
		{\small
        \[
		\begin{gathered}
			\mathbf{s}_B=(0.894,\,0.45,\,0.403)\\
			\mathbf{c}_B=(0.396,\,-0.021,\,0.03)\\
			V_B=0.162
		\end{gathered}
		\]
        }
		\caption{}
		\label{fig:WWb_T1_MLE_B}
	\end{subfigure}
	\hfill
	\begin{subfigure}[t]{0.3\textwidth}
		\centering
		\includegraphics[width=0.85\linewidth]{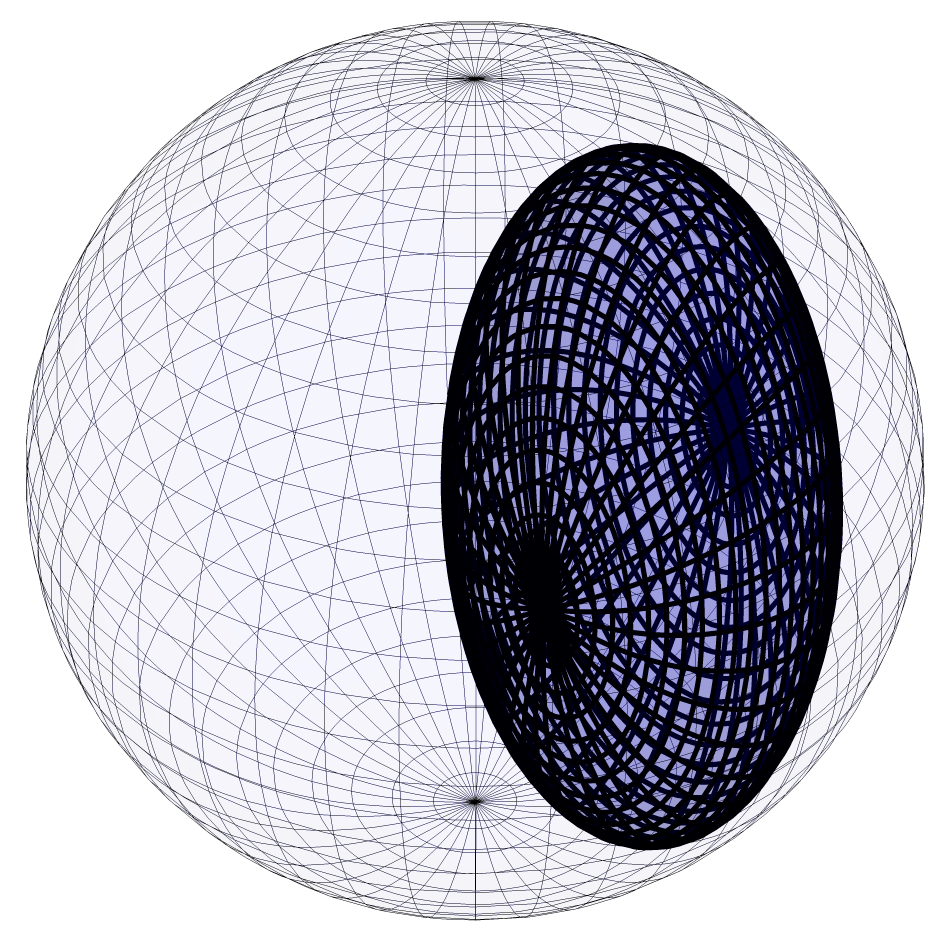}
		{\small
        \[
		\begin{gathered}
			\mathbf{s}_C=(0.892,\,0.446,\,0.398)\\ 
			\mathbf{c}_C=(0.402,\,0.02,\,0.005) \\
			V_C=0.159
		\end{gathered}
		\]}
		\caption{ 
		}
		\label{fig:WWb_T1_MLE_C}
	\end{subfigure}
	\caption{QSEs $\mathcal{E}_A$, $\mathcal{E}_B$, and $\mathcal{E}_C$ of the two-qubit reduced states of the reconstructed three-qubit $\rm{W}\overline{\rm W}$ state for Trial 1 (12 August 2026), obtained using MLE with $500$ bootstrap resamples. The reconstructed-state fidelity is $F_{\mathrm{1,\,MLE}}^{|W\bar W\rangle}=0.9962$. Semiaxis lengths, center coordinates, and volumes are given below the respective ellipsoids.}
	\label{fig:WWb_T1_MLE_QSE}
\end{figure}
\begin{figure}[H]
		\begin{subfigure}[t]{0.3\textwidth}
			\includegraphics[width=0.85\linewidth]{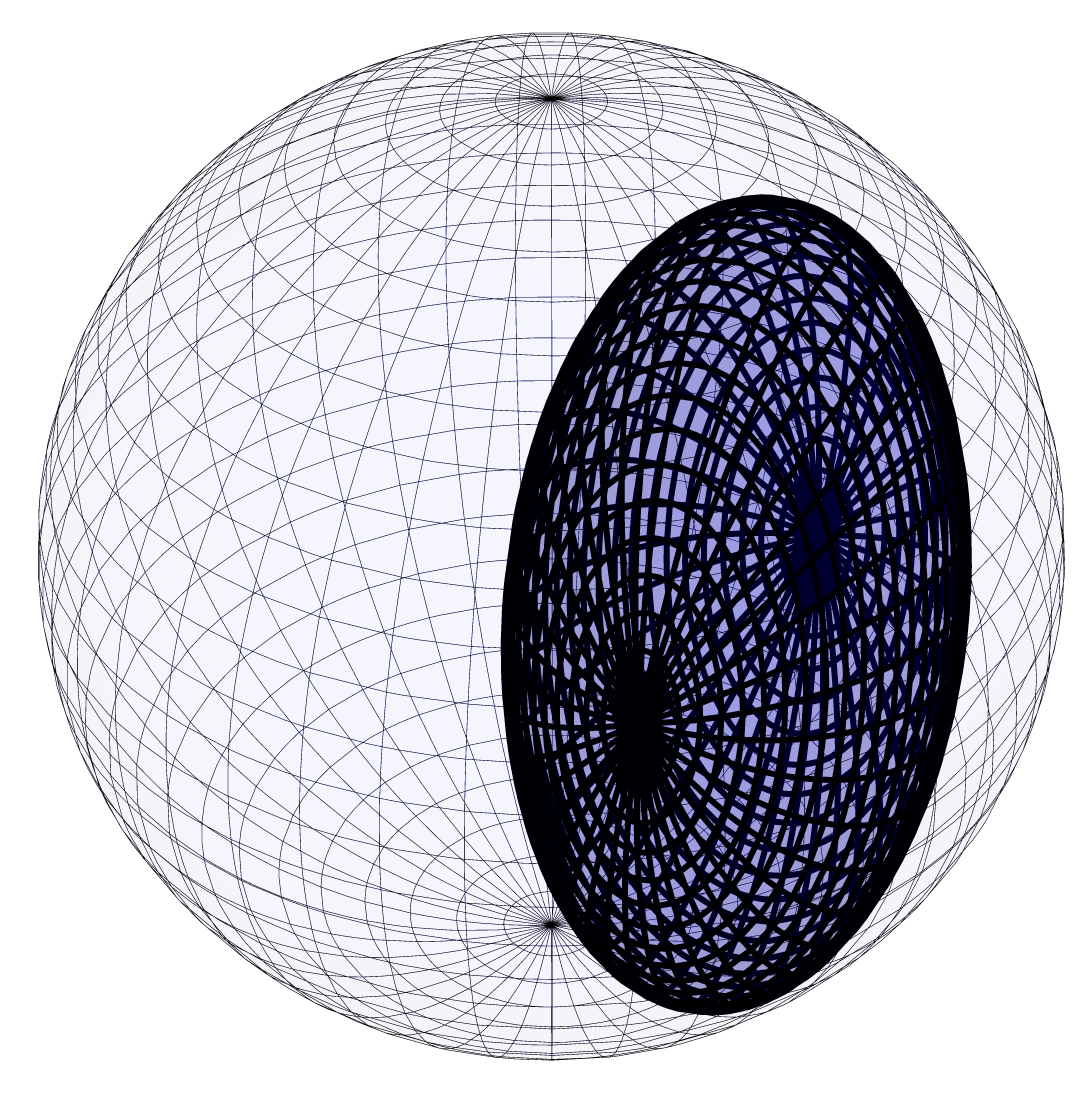}
		{\small
        \[
		\begin{gathered}
			\mathbf{s}_A=(0.892,\,0.448,\,0.4)\\
			\mathbf{c}_A=(0.401,\,-0.009,\,-0.042)\\
			V_A=0.16
		\end{gathered}
		\]
        }
		\caption{}
		\label{fig:WWb_T3_LI_A}
	\end{subfigure}
	\hfill
	\begin{subfigure}[t]{0.3\textwidth}
		\centering
		\includegraphics[width=0.85\linewidth]{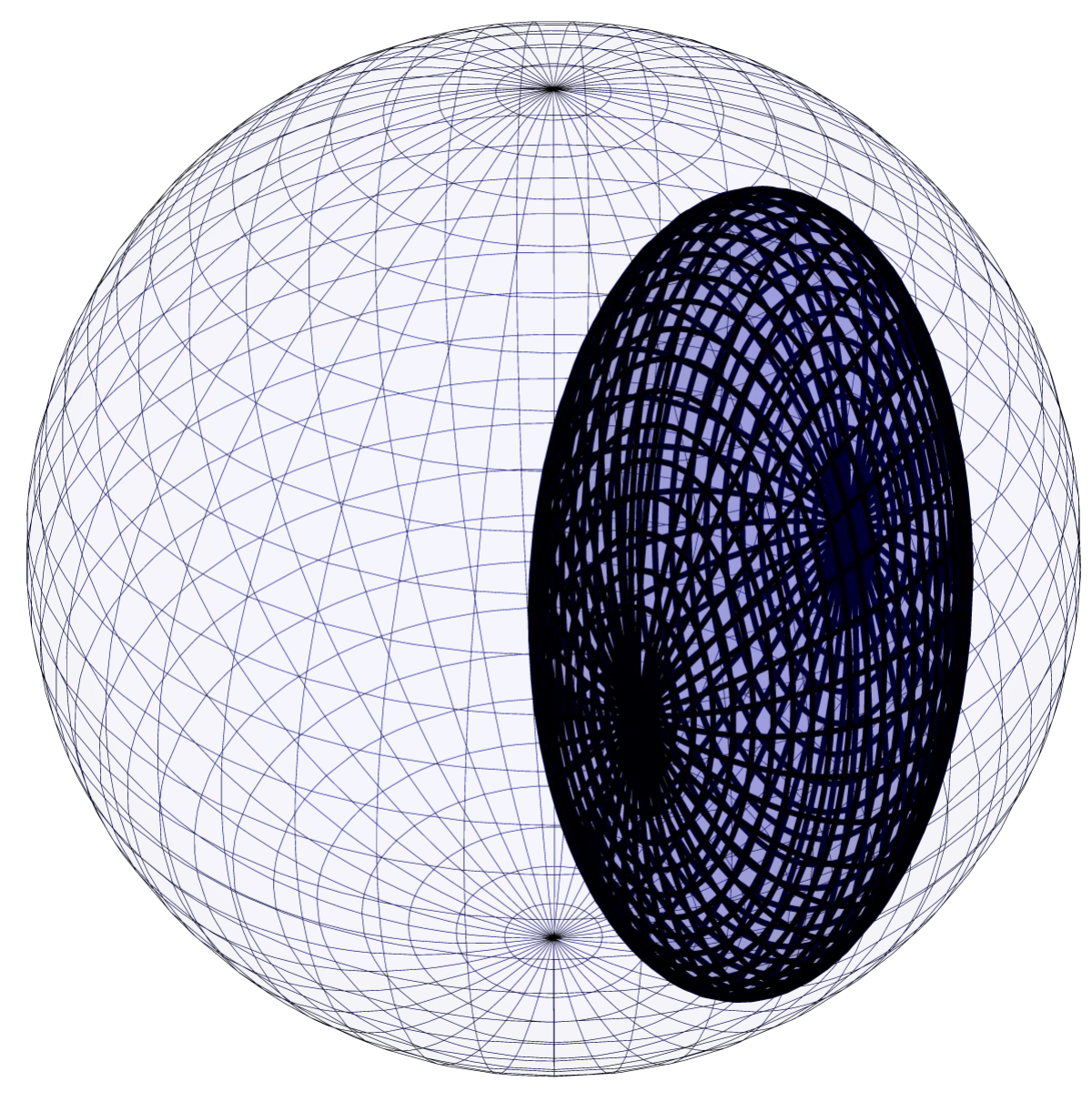}
        {\small
		\[
		\begin{gathered}
			\mathbf{s}_B=(0.893,\,0.451,\,0.403)\\
			\mathbf{c}_B=(0.399,\,-0.002,\,-0.011)\\
			V_B=0.162
		\end{gathered}
		\]
        }
		\caption{}
		\label{fig:WWb_T3_LI_B}
	\end{subfigure}
	\hfill
	\begin{subfigure}[t]{0.3\textwidth}
		\centering
		\includegraphics[width=0.85\linewidth]{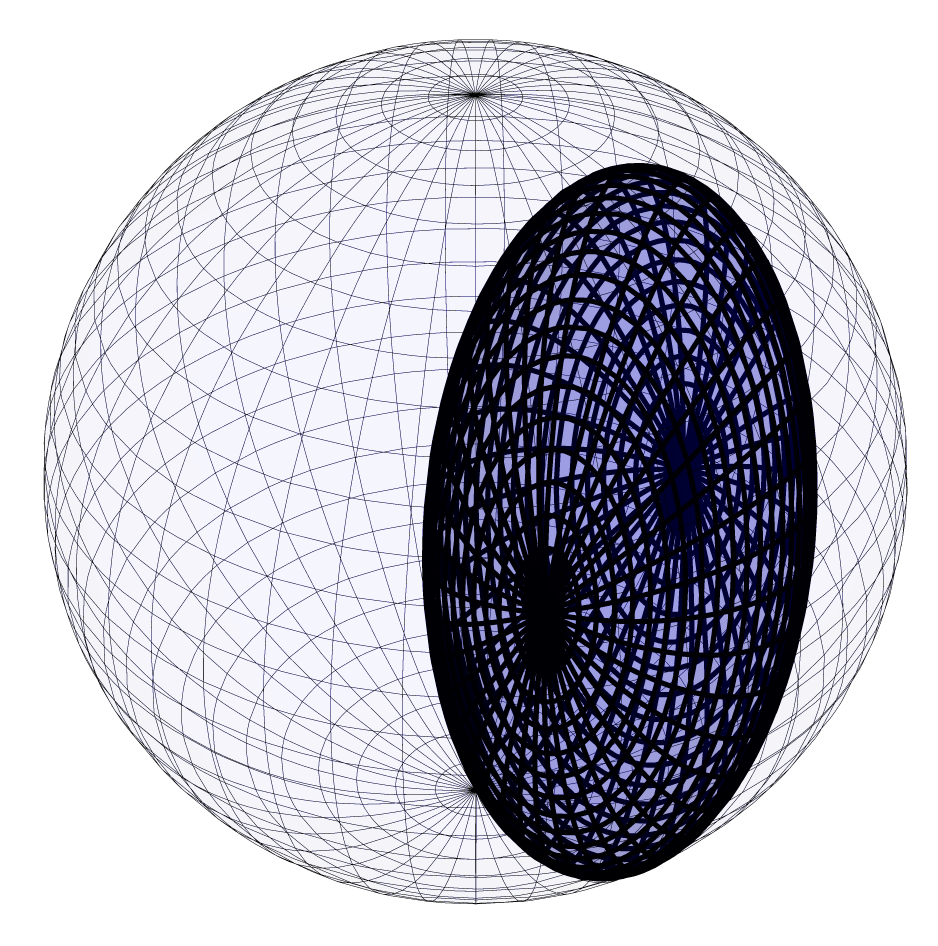}
		{\small
        \[
		\begin{gathered}
			\mathbf{s}_C=(0.907,\,0.456,\,0.414)\\ 
			\mathbf{c}_C=(0.367,\,0.008,\,-0.065) \\
			V_C=0.171
		\end{gathered}
		\]
        }
		\caption{ 
		}
		\label{fig:WWb_T3_LI_C}
	\end{subfigure}
	\caption{QSEs $\mathcal{E}_A$, $\mathcal{E}_B$, and $\mathcal{E}_C$ of the two-qubit reduced states of the reconstructed three-qubit $\rm{W}\overline{\rm W}$ state for Trial 2  (10 September 2026), obtained using linear inversion. The reconstructed-state fidelity is $F_{\mathrm{2,\,LI}}^{|W\bar W\rangle}=0.9981$. Semiaxis lengths, center coordinates, and volumes are given below the respective ellipsoids.}
	\label{fig:WWb_T3_LI_QSE}
\end{figure}
\begin{figure}[H]
		\begin{subfigure}[t]{0.3\textwidth}
			\includegraphics[width=0.85\linewidth]{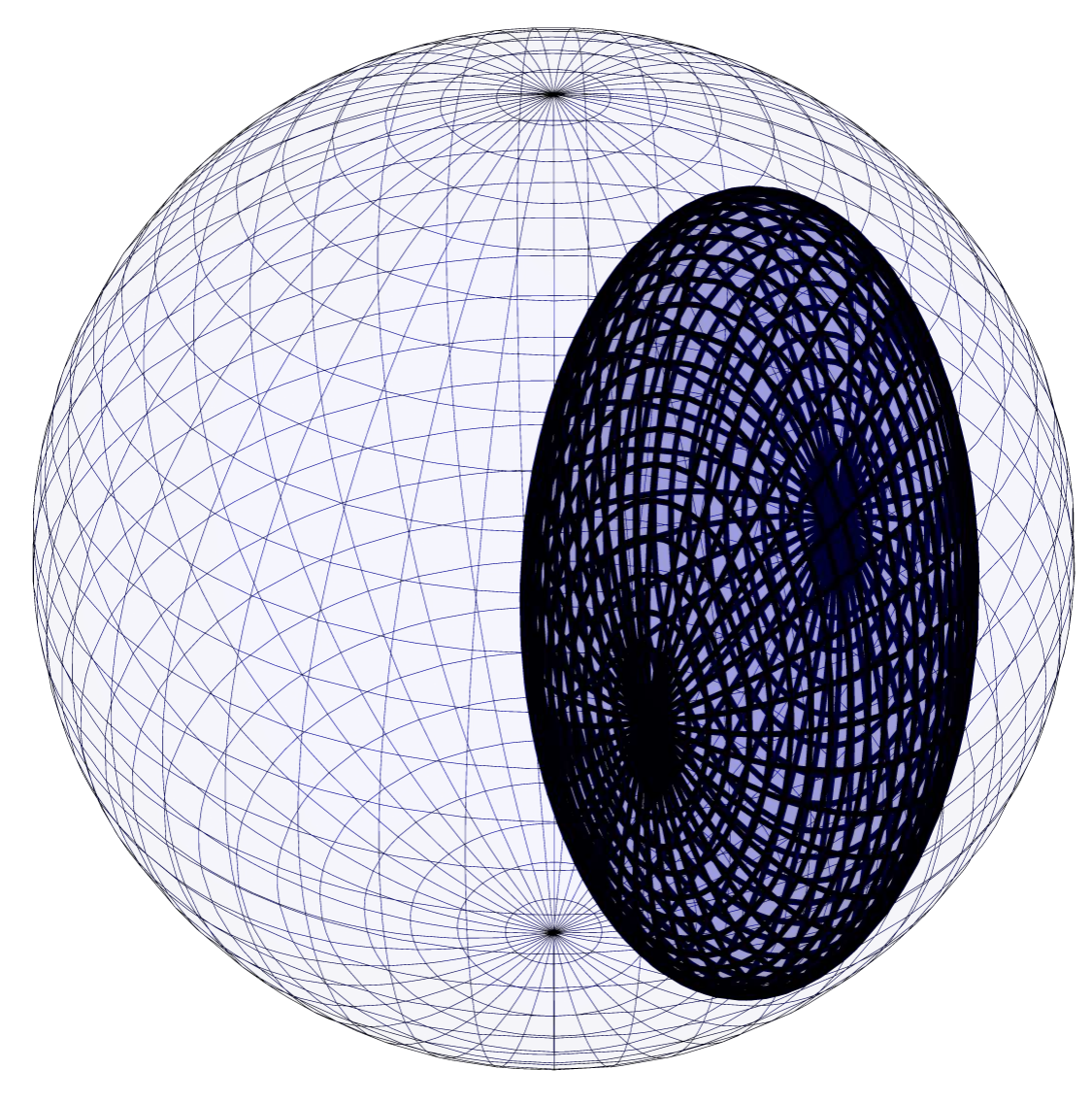}
            {\small
		\[
		\begin{gathered}
			\mathbf{s}_A=(0.888,\,0.437,\,0.388)\\
			\mathbf{c}_A=(0.413,\,0.007,\,-0.016)\\
			V_A=0.15
		\end{gathered}
		\]
        }
		\caption{}
		\label{fig:WWb_T3_MLE_A}
	\end{subfigure}
	\hfill
	\begin{subfigure}[t]{0.3\textwidth}
		\centering
		\includegraphics[width=0.85\linewidth]{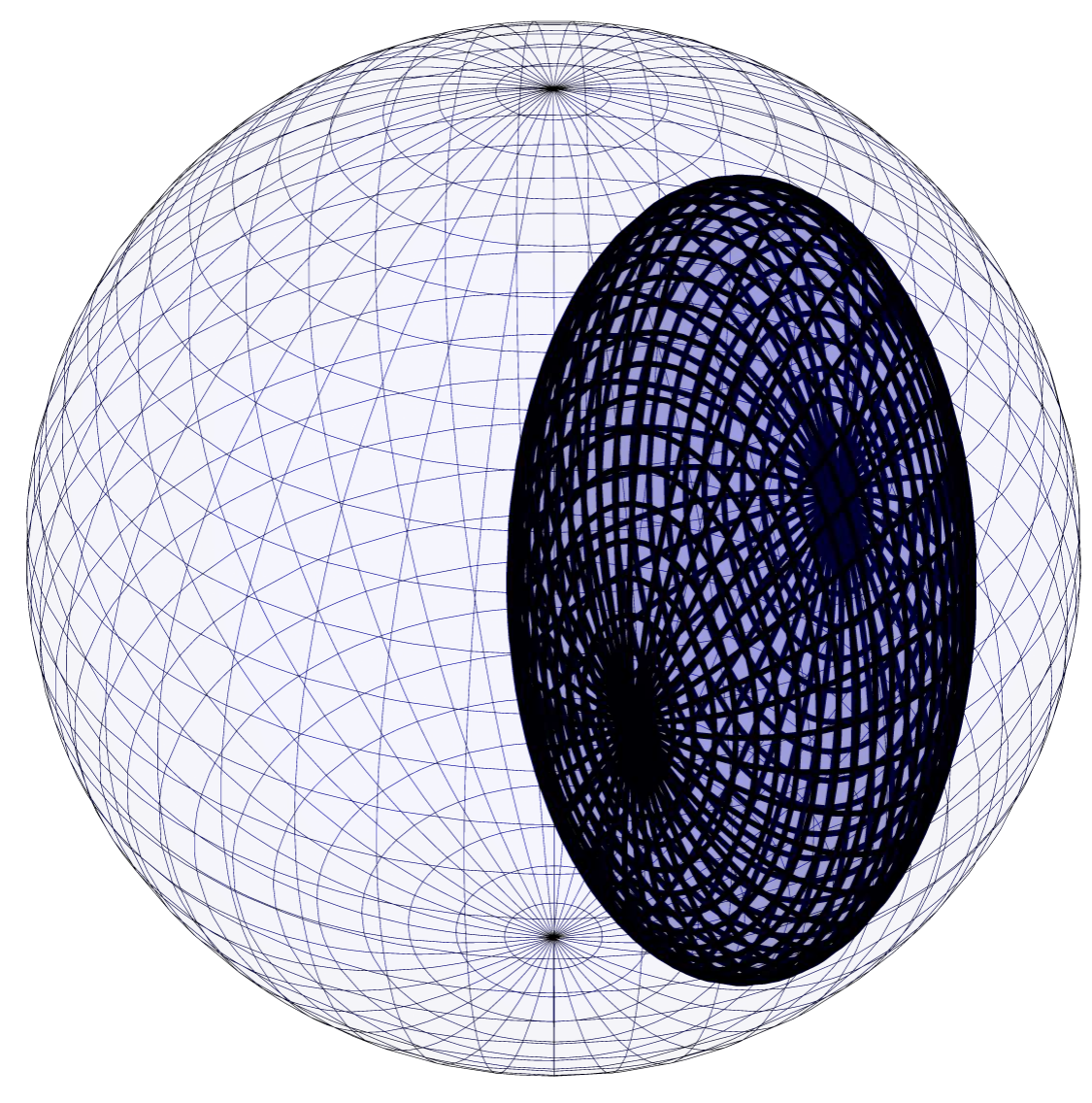}
		{\small
        \[
		\begin{gathered}
			\mathbf{s}_B=(0.898,\,0.442,\,0.397)\\
			\mathbf{c}_B=(0.395,\,0,\,0.009)\\
			V_B=0.157
		\end{gathered}
		\]
        }
		\caption{}
		\label{fig:WWb_T3_MLE_B}
	\end{subfigure}
	\hfill
	\begin{subfigure}[t]{0.3\textwidth}
		\centering
		\includegraphics[width=0.85\linewidth]{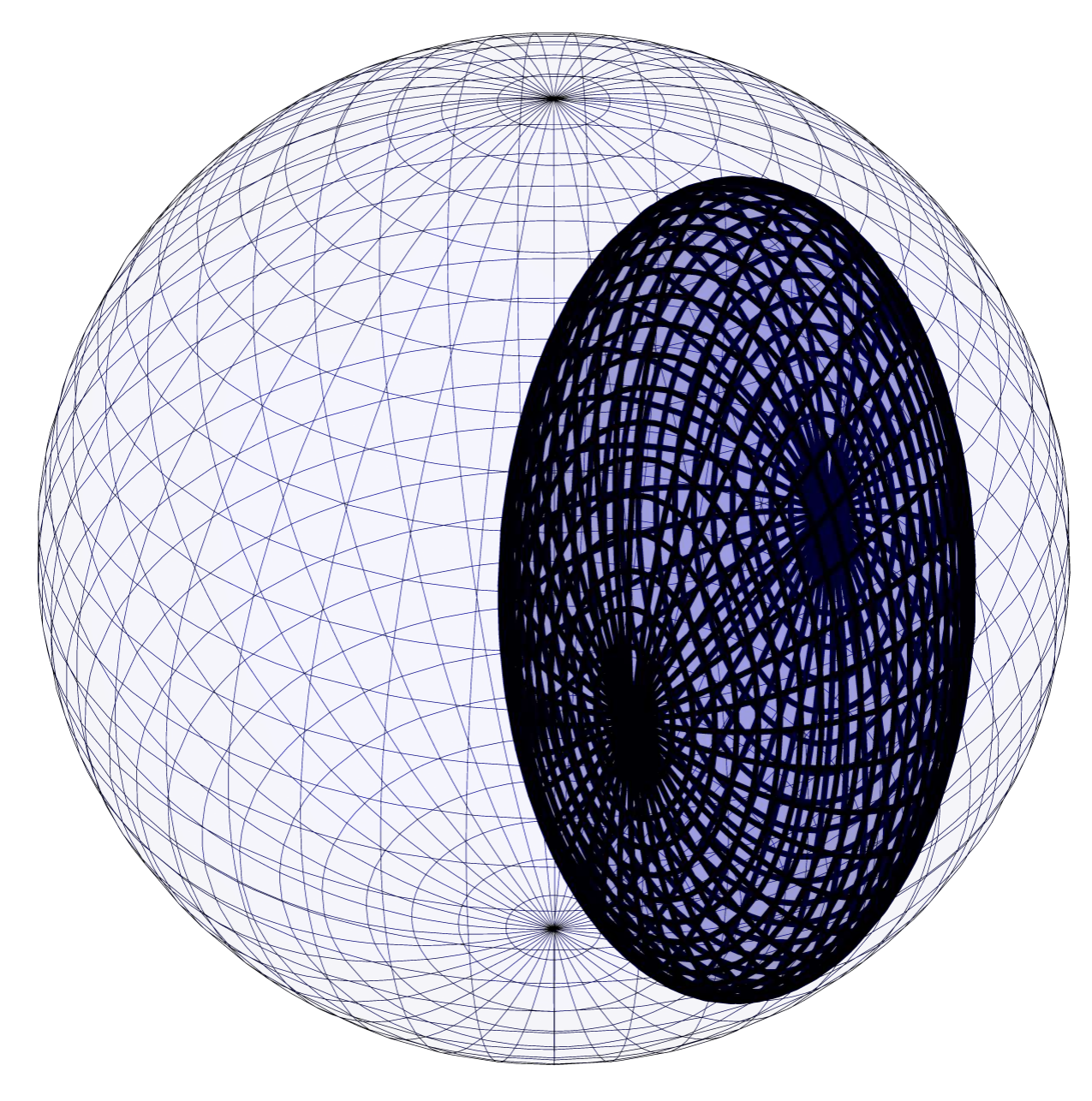}
        {\small
		\[
		\begin{gathered}
			\mathbf{s}_C=(0.897,\,0.44,\,0.395)\\ 
			\mathbf{c}_C=(0.396,\,0.013,\,-0.022) \\
			V_C=0.156
		\end{gathered}
		\]
        }
		\caption{ 
		}
		\label{fig:WWb_T3_MLE_C}
	\end{subfigure}
	\caption{QSEs $\mathcal{E}_A$, $\mathcal{E}_B$, and $\mathcal{E}_C$ of the two-qubit reduced states of the reconstructed three-qubit $\rm{W}\overline{\rm W}$ state for Trial 2 (10 September 2026), obtained by MLE with $500$ bootstrap resamples. The reconstructed-state fidelity is $F_{\mathrm{2,\,MLE}}^{|W\bar W\rangle}=0.9991$. Semiaxis lengths, center coordinates, and volumes are given below the respective ellipsoids.}
	\label{fig:WWb_T3_MLE_QSE}
\end{figure} 
To determine the parameters of the CSEs associated with the two-qubit reduced states \(\rho_{ij}^{W_{\rm expt}}\) and \(\rho_{ij}^{W\overline W_{\rm expt}}\) (see Eqs.~(\ref{Rw}) and (\ref{Rww})), we first obtain the real matrix representation \(\Lambda_{ij}^{\rm expt}\) (see Eq.~(\ref{realrep})) and then construct the corresponding \(4\times4\) real matrices (see Eq, ~(\ref{gamma})
\[
\Gamma_{ij}^{\rm expt}
=G(\Lambda_{ij}^{\rm expt})^{\mathsf T}G\Lambda_{ij}^{\rm expt},
\]
The centers, semiaxis lengths and volumes of the resulting CSEs, evaluated for both experimental trials and both reconstruction methods, are presented in Table VIII for $\vert W\rangle_{ABC}^{\mathrm expt}$. The corresponding results for $\vert{W}\overline{W}\rangle_{ABC}^{\mathrm{expt}}$ are given in Tables IX. In both cases, the reconstructed CSE parameters agree well with their theoretical values, shown in Figs.~\ref{CSEWTh} and \ref{CSEWsupTh}, respectively. 
\begin{table}[htbp]
\label{tab:csew148}
	\centering
	\caption{Parameters of CSEs for the two-qubit subsystems of $\vert W\rangle^{\rm expt}_{ABC}$, reconstructed using two-qubit tomography performed on 14 August 2026 (Trial 1) and 12 September 2026 (Trial 2).}
	\renewcommand{\arraystretch}{1.45}
	\setlength{\tabcolsep}{5pt}
	\small
	\begin{tabular*}{\textwidth}{@{\extracolsep{\fill}}|c|c|c|c|c|c|c|}
		\toprule
	$\rho_{ij}$ 
           & $\mu$ 
           & $\phi_0$ 
           & $s_{3}=\mu_{\rm max}/{\phi_0}$
           & $s_1=s_2=\sqrt{s_3}$ 
           & $C_{ij}=\sqrt{\mu_{\rm min}}$ 
           & $\tau=\mu_{\rm max}-\mu_{\rm min}$ \\
                      \midrule 
           $\rho^{\rm{Th}}_{ij}$ 
           & 0.444 
           & 0.888
           & 0.5 
           & 0.707   
           & 0.666 
           & 0  \\ 
           \hline\hline
           \multicolumn{7}{|c|}{LI reconstruction:\ \ \ \ \ $F(\vert W\rangle^{\rm expt}_{ABC})=0.9995$} \\
           \midrule
           $\rho^{\rm{LI}}_{AB}$   
           & 0.449, 0.428
           &0.881
           & 0.509
           & 0.713
           & 0.654
           & 0.021  \\ 
           \hline 
           $\rho^{\rm{LI}}_{BC}$   
           & 0.461, 0.44
           &0.889
           & 0.518
           & 0.719
           & 0.663 
           & 0.021 \\ 
           \hline 
           $\rho^{\rm{LI}}_{AC}$   
           & 0.452, 0.431
           & 0.881
           & 0.513
           & 0.716
           & 0.656 
           & 0.021  \\ 
           \midrule
           \multicolumn{7}{|c|}{MLE reconstruction: \ \  $F(\vert W\rangle^{\rm expt}_{ABC})=0.9948$} \\
           \midrule 
           $\rho^{\rm{MLE}}_{AB}$  
           & 0.456, 0.42
           & 0.886
           & 0.514
           & 0.717
           & 0.648 
           & 0.036 \\ 
           \hline
           $\rho^{\rm{MLE}}_{BC}$  
           & 0.462, 0.426
           & 0.883
           & 0.523
           & 0.724
           & 0.652 
           & 0.036  \\ 
           \hline 
           $\rho^{\rm{MLE}}_{AC}$  
           & 0.466, 0.43
           & 0.886
           & 0.526
           & 0.725
           & 0.656
           & 0.036 \\ 
           \hline\hline
\multicolumn{7}{|c|}{LI reconstruction: \ \ \ \ \  $F(\vert W\rangle^{\rm expt}_{ABC})=0.9983$} \\
            \midrule
            $\rho^{\rm{LI}}_{AB}$   
			& 0.444, 0.428 
            & 0.887
			& 0.500
			& 0.707
			& 0.654
			& 0.015 \\ 
			\hline 
			$\rho^{\rm{LI}}_{BC}$   
			& 0.451, 0.435
            & 0.879
			& 0.513
			& 0.716
			& 0.660 
			& 0.015 \\ 
			\hline 
			$\rho^{\rm{LI}}_{AC}$   
			& 0.459, 0.443
            & 0.887
			& 0.517
			& 0.719
			& 0.665 
			& 0.016  \\ 
			\midrule
           \multicolumn{7}{|c|}{MLE reconstruction: \ \ $F(\vert W\rangle^{\rm expt}_{ABC})=0.9945$} \\
            \midrule
            $\rho^{\rm{MLE}}_{AB}$  
			& 0.435, 0.424 
            & 0.873
			& 0.498
			& 0.706
			& 0.651 
			& 0.011 \\ 
			\hline
			$\rho^{\rm{MLE}}_{BC}$  
			& 0.462, 0.451 
            & 0.887
			& 0.521
			& 0.721
			& 0.672 
			& 0.011  \\ 
			\hline 
			$\rho^{\rm{MLE}}_{AC}$  
			& 0.449, 0.438 
            & 0.873  
			& 0.513
			& 0.716
			& 0.661
			& 0.011 \\ 
			\bottomrule
           \end{tabular*}
           \end{table}
\begin{table}[htbp]
\label{tab:csewsup128}
	\centering
	\caption{Parameters of CSEs for the two-qubit subsystems of $\vert W\overline W\rangle^{\rm expt}_{ABC}$, reconstructed using two-qubit tomography performed on 12 August 2026 (Trial 1) and 10 September 2026 (Trial 2).}
	\renewcommand{\arraystretch}{1.45}
	\setlength{\tabcolsep}{5pt}
	\small
	\begin{tabular*}{\textwidth}{@{\extracolsep{\fill}}|c|c|c|c|c|c|c|}
		\toprule
			$\rho_{ij}$ 
		& $\mu_{0,1}$ 
		& $\mu_{2,3}$
		& $s_{1}=\sqrt{\tfrac{\mu_1}{\mu_0}}$
		& $s_{2}=s_{3}=\sqrt{\tfrac{\mu_{2,3}}{\mu_{0,1}}}$ 
		& $C_{ij}=\sqrt{\mu_{\rm min}}$ 
		& $\tau=\mu_{\rm max}-\mu_{\rm min} $\\
		\midrule 
		$\rho^{\rm{Th}}_{ij}$ 
		& 0.444
		& 0.111
		& 1
		& 0.5   
		& 0.333
		& 0.333  \\ 
		\hline\hline
		\multicolumn{7}{|c|}{LI reconstruction: \ \ \ \ \  $F(\vert W\bar W\rangle_{ABC})=0.9975$} \\
		\midrule
	   $\rho^{\rm{LI}}_{AB}$   
	   & 0.432 
	   & 0.107 
	   & 1 
	   & 0.498 
	   & 0.327 
	   & 0.325  \\ 
		\hline 
		$\rho^{\rm{LI}}_{BC}$   
		& 0.436 
		& 0.111
		& 1 
		& 0.504 
		& 0.333 
		& 0.325 \\ 
		\hline 
		$\rho^{\rm{LI}}_{AC}$   
		& 0.454 
		& 0.129 
		& 1 
		& 0.533 
		& 0.359 
		& 0.325  \\ 
		\midrule
		\multicolumn{7}{|c|}{MLE reconstruction: \ \ $F(\vert W\bar W\rangle_{ABC})=0.9962$} \\
		\midrule
		$\rho^{\rm{MLE}}_{AB}$  
		& 0.436
		& 0.111 
		& 1 
		& 0.504 
		& 0.333 
		& 0.326  \\ 
		\hline
		$\rho^{\rm{MLE}}_{BC}$  
		& 0.44
		& 0.114 
		& 1 
		& 0.509 
		& 0.338 
		& 0.326 \\ 
		\hline 
		$\rho^{\rm{MLE}}_{AC}$  
		& 0.434 
		& 0.108 
		& 1 
		& 0.499
		& 0.328 
		& 0.326 \\ 
        \hline \hline 
        \multicolumn{7}{|c|}{LI reconstruction:\ \ \ \ \  $F(\vert W\overline {W}\rangle^{\rm expt}_{ABC})=0.9981$} \\
		\midrule
		$\rho^{\rm{LI}}_{AB}$   
		& 0.449 
		& 0.099 
		& 1 
		& 0.469 
		& 0.315
		& 0.35  \\ 
		\hline 
		$\rho^{\rm{LI}}_{BC}$   
		& 0.47
		& 0.12
		& 1 
		& 0.505 
		& 0.346 
		& 0.35 \\ 
		\hline 
		$\rho^{\rm{LI}}_{AC}$   
		& 0.468 
		& 0.118
		& 1 
		& 0.502
		& 0.343 
		& 0.35  \\ 
		\midrule
		\multicolumn{7}{|c|}{MLE reconstruction:\ \  $F(\vert W\overline W\rangle^{\rm expt}_{ABC})=0.9991$} \\
		\midrule
		$\rho^{\rm{MLE}}_{AB}$  
		& 0.444
		& 0.107 
		& 1 
		& 0.491 
		& 0.327 
		& 0.336  \\ 
		\hline
		$\rho^{\rm{MLE}}_{BC}$  
		& 0.456
		& 0.12
		& 1 
		& 0.513 
		& 0.346 
		& 0.336  \\ 
		\hline 
		$\rho^{\rm{MLE}}_{AC}$  
		& 0.444 
		& 0.107 
		& 1 
		& 0.491 
		& 0.327 
		& 0.336  \\ 
		\bottomrule
	\end{tabular*}
	\end{table}

We also examine the three-tangle~\cite{ckw} $\tau$ and pairwise concurrence~\cite{prlcon} $C_{ij}$, $ij= AB, BC, AC $ evaluated using the expressions involving the Lorentz-invariant eigenvalues of $\Gamma_{ij}$~\cite{lvusha24}. The corresponding results for both reconstructed states are presented in Tables VIII and IX. The experimentally obtained values of the three-tangle and pairwise concurrence agree closely with their theoretical values across both reconstruction methods, and experimental trials. 

The normalized volumes \(V^{\rm expt}_{j\vert i}\) and \(V^{\rm expt}_{k\vert i}\), with \(i,j,k=A,B,C\) mutually distinct, are evaluated for the QSEs associated with all three subsystems of the experimentally reconstructed W and $\rm{W}\overline{\rm W}$ states. The corresponding values, together with the volume-monogamy relations 
(see Eq. (\ref{vm2})), are presented in Tables X and XI. The results are consistent with the theoretical volume-monogamy relations (see Tables X and XI) for both states. 

Our results provide a proof-of-principle demonstration that the geometric characteristics of steering ellipsoids and the associated entanglement properties can be reliably extracted from experimentally reconstructed quantum states. The small deviations from the theoretical values may be attributed to experimental noise and finite statistical sampling.
	 \begin{table}[H]
\label{tab:monogamyw} 
	\centering
	\caption{Volume-monogamy relations for $\vert W\rangle^{\rm expt}_{ABC}$, reconstructed using two-qubit tomography performed on 14 August 2026 (Trial 1) and 12 September 2026 (Trial 2)}  
		\renewcommand{\arraystretch}{1.45}
	\setlength{\tabcolsep}{5pt}
	\small
		\begin{tabular*}{\textwidth}{@{\extracolsep{\fill}}|c|c|c|c|}
		\toprule
			{\bf Theoretical} 
			& $V_{j\vert i}=0.25$ 
			& $V_{k\vert i}=0.25$ 
			& $\sqrt{V_{j\vert i}}+\sqrt{V_{k\vert i}}=1$ \\ 
			\hline \hline 
            \multicolumn{4}{|c|} {LI reconstruction: \ \ \ \ \  $F\left(\vert  W\rangle^{\rm expt}_{ABC}\right)=0.9995$} \\ 
			\midrule 
			$\mathcal{E}_{B}, \mathcal{E}_{C}$ steered by A  
			& ${V}_{B\vert A}: 0.247$ 
			& ${V}_{C \vert A}: 0.251$ 
			& $\sqrt{{V}_{B\vert A}}+\sqrt{{V}_{C\vert A}}=0.998$ \\  
			\hline 
			$\mathcal{E}_{A}, \mathcal{E}_{C}$ steered by B   
			& $V_{A\vert B}: 0.243$ 
			& ${V}_{C\vert B}: 0.256$ 
			& $\sqrt{{V}_{A\vert B}}+
			\sqrt{{V}_{C\vert B}}=0.999$ \\  
			\hline 
			$\mathcal{E}_{A}, \mathcal{E}_{B}$ steered by C 
			& ${V}_{A\vert C}: 0.245$ 
			& ${V}_{B\vert C}: 0.254$ 
			& $\sqrt{{V}_{A\vert C}}+\sqrt{{V}_{B\vert C}}=0.999$ \\
			\hline 
\multicolumn{4}{|c|} {MLE reconstruction: \ \ $F\left(\left\vert  W\right\rangle^{\rm expt}_{ABC}\right)=0.9948$}\\ 
			\hline
			$\mathcal{E}_{B}, \mathcal{E}_{C}$ steered by A 
			& ${V}_{B\vert A}: 0.244$ 
			& ${V}_{C\vert A}: 0.255$ 
			& $\sqrt{{V}_{B\vert A}}+\sqrt{{V}_{C\vert A}}=0.999$ \\  
			\hline 
			$\mathcal{E}_{A}, \mathcal{E}_{C}$ steered by B   
			& $V_{A\vert B}: 0.246$ 
			& ${V}_{C\vert B}: 0.253$ 
			& $\sqrt{{V}_{A\vert B}}+
			\sqrt{{V}_{C\vert B}}=0.999$ \\  
			\hline 
			$\mathcal{E}_{A}, \mathcal{E}_{B}$ steered by C 
			& ${V}_{A\vert B}: 0.251$ 
			& ${V}_{B \vert C}: 0.247$ 
			& $\sqrt{{V}_{A\vert C}}+\sqrt{{V}_{B\vert C}}=0.998$ \\  
		\hline\hline 
        	\multicolumn{4}{|c|}{LI reconstruction: \ \ \ \ \ $F\left(\left\vert  W\right\rangle^{\rm expt}_{ABC}\right)=0.9983$} \\ 
			\hline
			$\mathcal{E}_{B}, \mathcal{E}_{C}$ steered by A  
			& ${V}_{B \vert A}: 0.241$ 
			&  ${V}_{C \vert A}: 0.258$ 
			& $\sqrt{{V}_{B \vert A}}+\sqrt{{V}_{C \vert A}}=0.999$ \\  
			\hline 
			$\mathcal{E}_{A}, \mathcal{E}_{C}$ steered by B   
			& $V_{A\vert B}: 0.245$ 
			& ${V}_{C\vert B}: 0.254$ 
			& $\sqrt{{V}_{A\vert B}}+
			\sqrt{{V}_{C \vert B}}=0.999$ \\  
			\hline 
			$\mathcal{E}_{A}, \mathcal{E}_{B}$ steered by C 
			& ${V}_{A\vert C}: 0.254$ 
			& ${V}_{B\vert C}: 0.246$ 
			& $\sqrt{{V}_{A\vert C}}+\sqrt{{V}_{B\vert C}}=0.999$ \\
			\hline 
			\multicolumn{4}{|c|}{MLE reconstruction: \ \ $F\left(\left\vert  W\right\rangle^{\rm expt}_{ABC}\right)=0.9945$}  \\ 
			\midrule 
			$\mathcal{E}_{B}, \mathcal{E}_{C}$ steered by A  
			& ${V}_{B\vert A}: 0.242$ 
			& ${V}_{C\vert A}: 0.257$ 
			& $\sqrt{{V}_{B\vert A}}+\sqrt{{V}_{C\vert A}}=0.999$ \\  
			\hline 
			$\mathcal{E}_{A}, \mathcal{E}_{C}$ steered by B   
			& $V_{A\vert B }: 0.235$ 
			& ${V}_{C\vert B}: 0.265$ 
			& $\sqrt{{V}_{A\vert B}}+
			\sqrt{{V}_{C \vert B}}=0.999$ \\  
			\hline 
			$\mathcal{E}_{A}, \mathcal{E}_{B}$ steered by C 
			& ${V}_{A \vert C}: 0.242$ 
			& ${V}_{B \vert C}: 0.256$ 
			& $\sqrt{{V}_{A\vert C}}+\sqrt{{V}_{B\vert C}}=0.998$ \\
			\hline 
			\end{tabular*}
	\end{table}
 \begin{table}[H]
\label{tab:monogamywsup}
	\centering
	\caption{ Volume-monogamy relations for $\vert W\overline W\rangle^{\rm expt}_{ABC}$ reconstructed using two-qubit tomography performed on 12 August 2026 (Trial 1) and 10 September 2026 (Trial 2)}  
		\renewcommand{\arraystretch}{1.45}
	\setlength{\tabcolsep}{5pt}
     \small
	\begin{tabular*}{\textwidth}{@{\extracolsep{\fill}}|c|c|c|c|}
			\toprule 
			{\bf Theoretical} 
			& ${V_{j|i}=0.16}$ 
			& ${V_{k|i}=0.16}$ 
			& ${\sqrt{V_{j|i}}+\sqrt{V_{k|i}}=0.8}$ \\ 
			\hline\hline
           \multicolumn{4}{|c|}{LI reconstruction: \ \ \ \ \ $F\left(\left\vert  W{\overline W}\right\rangle^{\rm expt}_{ABC}\right)=0.9975$} \\
			\hline
					$\mathcal{E}_{B}, \mathcal{E}_{C}$ steered by A  
			& ${V}_{B|A}: 0.147$ 
			& ${V}_{C|A}: 0.186$ 
			& $\sqrt{{V}_{B|A}}+\sqrt{{V}_{C|A}}=0.814$ \\  
			\hline 
			$\mathcal{E}_{A}, \mathcal{E}_{C}$ steered by B   
			& $V_{A|B}: 0.157$ 
			& ${V}_{C|B}: 0.164$ 
			& $\sqrt{{V}_{A\vert B}}+
			\sqrt{{V}_{C|B}}=0.801$ \\  
			\hline 
			$\mathcal{E}_{A}, \mathcal{E}_{B}$ steered by C 
			& ${V}_{A\vert C}: 0.183$ 
			& ${V}_{B\vert C}: 0.152$ 
			& $\sqrt{{V}_{A\vert C}}+\sqrt{{V}_{B\vert C}}=0.817$ \\
			\hline 
            \multicolumn{4}{|c|}{MLE reconstruction: \ \ $F\left(\left\vert  W{\overline W}\right\rangle^{\rm expt}_{ABC}\right)=0.9962$} \\
			\hline 
			$\mathcal{E}_{B}, \mathcal{E}_{C}$ steered by A 
			& ${V}_{B|A}: 0.162$ 
			& ${V}_{C|A}: 0.159$ 
			& $\sqrt{{V}_{B|A}}+\sqrt{{V}_{C|A}}=0.801$ \\  
			\hline 
		$\mathcal{E}_{A}, \mathcal{E}_{C}$ steered by B   
			& $v_{A|B}: 0.159$ 
			& ${V}_{C|B}: 0.166$ 
			& $\sqrt{{V}_{A|B}}+
			\sqrt{{V}_{C|B}}=0.806$ \\  
			\hline 
				$\mathcal{E}_{A}, \mathcal{E}_{B}$ steered by C 
			& ${V}_{A|C}: 0.157$ 
			& ${V}_{B|C}: 0.166$ 
			& $\sqrt{{V}_{A|C}}+\sqrt{{V}_{B|C}}=0.803$ \\  
			\hline\hline 
            \multicolumn{4}{|c|}{LI reconstruction:\ \ \ \ \ $F\left(\left\vert  W{\overline W}\right\rangle^{\rm expt}_{ABC}\right)=0.9981$} \\
			\hline
			$\mathcal{E}_{B}, \mathcal{E}_{C}$ steered by A  
			& ${V}_{B\vert A}: 0.139$ 
			& ${V}_{C\vert A}: 0.171$ 
			& $\sqrt{{V}_{B\vert A}}+\sqrt{{V}_{C\vert A}}=0.786$ \\  
			\hline 
			$\mathcal{E}_{A}, \mathcal{E}_{C}$ steered by B   
			& $V_{A\vert B}: 0.138$ 
			& ${V}_{C\vert B}: 0.172$ 
			& $\sqrt{{V}_{A\vert B}}+
			\sqrt{{V}_{C\vert B}}=0.786$ \\  
			\hline 
			$\mathcal{E}_{A}, \mathcal{E}_{B}$ steered by C 
			& ${V}_{A\vert }: 0.160$ 
			& ${V}_{B\vert C}: 0.163$ 
			& $\sqrt{{V}_{A\vert C}}+\sqrt{{V}_{B\vert C}}=0.804$ \\ 
			\hline 
			 	\multicolumn{4}{|c|}{MLE reconstruction: \ \ $F\left(\left\vert  W{\overline W}\right\rangle^{\rm expt}_{ABC}\right)=0.9991$} \\
			\hline
			$\mathcal{E}_{B}, \mathcal{E}_{C}$ steered by A  
			& ${V}_{B|A}: 0.157$ 
			& ${V}_{C|A}: 0.156$ 
			& $\sqrt{  {V}_{B|A}}+\sqrt{{V}_{C|A}}=0.791$ \\  
			\hline 
			$\mathcal{E}_{A}, \mathcal{E}_{C}$ steered by B   
			& $V_{A|B}: 0.151$ 
			& ${V}_{C|B}: 0.171$ 
			& $\sqrt{{V}_{A|C}}+
			\sqrt{ {V}_{B|A}}=0.802$ \\  
			\hline 
			$\mathcal{E}_{A}, \mathcal{E}_{B}$ steered by C 
			& ${V}_{A|C}: 0.149$ 
			& ${V}_{B|C}: 0.171$ 
			& $\sqrt{{V}_{A|C}}+\sqrt{{V}_{B|C}}=0.799$  \\
			\hline	
		\end{tabular*}%
	\end{table} 
    \section{Conclusion}
In conclusion, we have demonstrated a proof-of-principle reconstruction and geometric characterization of W state and  ${\rm W}\overline{\rm W}$, the equal superposition of three qubit W state and its obverse counterpart,  using experimentally obtained two-qubit reduced states on the superconducting-qubit IBM processor \texttt{ibmq\_kingston}. The two-qubit reduced states were obtained using a seven-measurement tomography protocol and reconstructed using both linear inversion (LI) and maximum-likelihood estimation (MLE).

The corresponding three-qubit pure states were subsequently reconstructed from their two-qubit reduced density matrices and characterized in terms of their quantum steering ellipsoids (QSEs) and canonical steering ellipsoids (CSEs). The experimentally obtained ellipsoids show good agreement with their theoretical counterparts, demonstrating that the geometric features of multipartite quantum states can be accessed through reduced-state tomography. The reconstructed three-qubit states also satisfy the volume-monogamy relations within the experimental uncertainties. Furthermore, the pairwise concurrence and three-tangle, evaluated using the Lorentz-invariant properties of the matrices associated with the CSEs, agree well with their theoretical values for both the W and $\rm{W}\overline{\rm W}$ states.

The comparison of the LI and MLE approaches further illustrates how the choice of state-reconstruction method is reflected in the resulting geometric parameters. Overall, these results establish the feasibility of using steering-ellipsoid geometry, including its SLOCC-invariant canonical representation, as a complementary framework for benchmarking quantum states on current quantum hardware.
\vspace{0.5cm}

\noindent{\large\textbf{Acknowledgement}}:
The authors acknowledge the use of IBM Quantum Service for this work. The views expressed are those of the authors and do not necessarily reflect those of IBM Quantum. 

\bibliographystyle{apsrev4-2}
\bibliography{referencesG}

\end{document}